\documentclass[aps,nofootinbib,notitlepage,superscriptaddress,twocolumn,10pt,prd,longbibliography]{revtex4-2}

\usepackage[T1]{fontenc}
\usepackage[utf8]{inputenc}
\usepackage{lmodern}
\usepackage[margin=2.25cm]{geometry}
\usepackage{amsmath,amssymb,bm,mathtools}
\usepackage{xcolor,enumitem}
\usepackage{pgfplots}
\pgfplotsset{compat=1.18}
\usepgfplotslibrary{groupplots}

\usepackage[colorlinks=true,linkcolor=blue!50!black,citecolor=blue!50!black,urlcolor=blue!50!black]{hyperref}
\hypersetup{pdftitle={Wave-optics lensing of gravitational waves by black holes in dark-matter environments}}
\definecolor{plotblue}{RGB}{42,112,196}
\definecolor{plotorange}{RGB}{222,112,46}
\definecolor{plotgreen}{RGB}{17,153,112}

\usepackage{graphicx}
\usepackage{booktabs}
\usepackage[dvipsnames]{xcolor}
\usepackage{mathrsfs}
\usepackage{comment}

\newcommand{\dd}{\mathrm{d}}
\newcommand{\ii}{\mathrm{i}}
\newcommand{\eu}{\mathrm{e}}
\newcommand{\Ueff}{U_{\rm eff}}
\newcommand{\nn}{\nonumber}

\newcommand{\lp}{\left(}
\newcommand{\rp}{\right)}
\newcommand{\llp}{\left[}
\newcommand{\rrp}{\right]}
\newcommand{\be}{\begin{equation}}
\newcommand{\ee}{\end{equation}}

\definecolor{redocolor}{RGB}{200,0,140}

\newcommand{\ud}{\mathrm{d}}
\newcommand{\Unewt}{U_{\mathrm{newt}}}

\newcommand{\reff}{r_{\mathrm{eff}}}
\newcommand{\rF}{r_{\mathrm F}}
\newcommand{\RE}{R_{\mathrm E}}

\begin{document}

\title{What a point lens cannot mimic: dark-matter environments of black holes \\in wave-optics lensing
}
\author{Alice Garoffolo}
\affiliation{Philippe Meyer Institute, Physics Department, Ecole Normale Sup\'erieure (ENS), Universit\'e PSL, 24 rue Lhomond, F-75231 Paris, France}
\author{Gianmassimo Tasinato}
\affiliation{Department of Physics, Swansea University, Swansea SA2 8PP, United Kingdom,} \affiliation{Dipartimento di Fisica e Astronomia, Universit\`a di Bologna, Via Irnerio 46, 40126 Bologna, Italy
\vskip0.1cm}

\begin{abstract} 
We study how wave-optics lensing of gravitational waves can reveal a dark-matter environment around a black hole. 
For a Hernquist halo and a truncated spike, we derive the change of the scattered wave in closed
form, in terms of generalized hypergeometric functions, at any frequency in the Fraunhofer limit. In the two-image regime, we also obtain a compact analytic formula for the full first-order signal. The environment mainly delays the bright image, while the fainter image, scattered near the black hole, probes the radial distribution of matter: as the wave resolves the environment, its amplitude interpolates between that of a point
lens of the total mass and that of the black hole alone. Resolving the environment does not guarantee its detection: in geometric optics, a point lens of different mass and impact parameter reproduces the relative magnification and delay of the images. Wave optics is the key: the frequency dependence of the fainter image across the transition breaks this degeneracy, unless a halo encloses both images, which at first order mimics a point lens of the black-hole mass at all frequencies. Forecasts with the full diffraction integral confirm this picture: for loud LISA and Einstein Telescope events with fixed intrinsic binary parameters and an impact parameter of 0.3 Einstein radii, a spike as large
as the Einstein radius is distinguished from the best-fitting point lens at a mass fraction of order 0.1, and a halo at 0.15--0.25.
\end{abstract}

\maketitle

\section{Introduction}
\label{sec:introduction}

Gravitational-wave (GW) astronomy is starting to probe not only the compact objects that emit and deflect the waves, but also the surrounding matter.
Black holes are not expected to be isolated, and their environments can leave an imprint on the waves: a binary that inspirals inside a dense environment loses energy to it and accumulates a dephasing that future detectors may measure~\cite{Eda:2013gg,Kavanagh:2020cfn,Cole:2022yzw}, and an environment such as an accretion disk also changes the tidal deformability of the black holes~\cite{Cannizzaro:2024fpz,DeLuca:2025bph}.
In this paper, we discuss two well-motivated examples of such environments: dark-matter halos and dark-matter spikes.
Black holes at the centre of galaxies, and possibly intermediate-mass ones, sit at the centre of dark-matter halos: extended distributions of dark matter whose density decreases with the distance from the centre, and which we describe with a Hernquist profile~\cite{Hernquist:1990be}.
If the black hole grows adiabatically inside such a halo, it pulls the surrounding dark matter inwards and forms a spike, a steep overdensity with density $\propto r^{-\gamma}$, $\gamma\simeq2.25$--$2.5$, extending to a fraction of the radius of influence of the black hole and depleted in its innermost part~\cite{Gondolo:1999ef,Bertone:2005xz,Sadeghian:2013laa}.
Spikes are expected to survive mostly around intermediate-mass black holes, which are less likely to have undergone major mergers~\cite{Merritt:2002vj,Bertone:2005xz,Eda:2013gg,Ullio:2001fb}.

Here we ask whether such environments can be seen when the black hole acts as a gravitational lens, since lensing depends not only on the total mass of a lens but also on how this mass is distributed. The way in which the lens imprints the distribution of its mass on the signal depends on the frequency of the wave. In geometric optics, the lensed signal is a superposition of images, which reach the observer with different magnifications and arrival times.
Unlike light, however, GWs are detected coherently and their wavelength can be comparable to the gravitational radius of the lens.
When the frequency of the wave is comparable to the inverse gravitational time scale of the lens, $w=4GM\omega\sim1$,  the geometric-optics description in terms of images becomes incomplete. The wave is diffracted by the lens, and the paths around the images also contribute to the signal. For the space-based detector LISA~\cite{LISA:2024hlh} and for the Einstein Telescope (ET)~\cite{ET:2025xjr}, this regime is reached by lenses of about $10^6$--$10^7\,M_\odot$ and of a few hundred $M_\odot$, respectively, i.e.\ by massive~\cite{Gao:2021sxw,Caliskan:2022hbu,Yuan:2025wyx} and intermediate-mass black holes~\cite{Vujeva:2026xfh,Meena:2023qdq}, the ones around which halos and spikes are expected.
The observable is then the amplification factor given by the diffraction integral, a sum over all the paths from the source to the observer through the plane of the lens, each weighted with its geometric and Shapiro delays. It is a complex function, whose amplitude and phase vary with frequency~\cite{Deguchi:1986zz,Nakamura:1997sw,Takahashi:2003ix,Nakamura:1999uwi}.

These variations can reveal the radial structure of a lens: two configurations that would be difficult to distinguish through image magnifications and delays alone can have distinguishable wave-optics signatures~\cite{Tambalo:2022wlm,Cremonese:2021ahz}.
This has made GW lensing in wave optics a promising probe of compact objects and of small-scale structure, from point masses, binaries and rotating stars~\cite{Feldbrugge:2020ycp,Bonga:2024orc} to dark-matter subhalos and minihalos~\cite{Jung:2017flg,Dai:2018enj,Lai:2018rto,Urrutia:2021qak,Choi:2021bkx,Caliskan:2023zqm,Savastano:2023spl,Cheung:2024ugg,Zhou:2022yeo,Brando:2024inp,GilChoi:2023ahp,Ando:2026eam} and ultralight dark matter~\cite{Singh:2025uvp,Tamta:2026uip}, barring degeneracies (more on this later).
Dark matter can also be probed through the combined effect of many small lenses~\cite{Feldbrugge:2020tti}: the substructures along the line of sight induce frequency-dependent fluctuations of the amplitude and phase of the waves~\cite{Takahashi:2005ug,Oguri:2020ldf,Mizuno:2022xxp,Kim:2025njb,Nakazono:2026vei}, whose statistics can be described as wave propagation in a disordered medium~\cite{Amoruso:2026txw}, and the weak secondary images of many compact lenses add up to a lens stochastic diffraction signal~\cite{Zumalacarregui:2024ocb,Choi:2026lsa}.
The event GW231123 has been proposed as a lensed and diffracted signal~\cite{Goyal:2025eqo,Chan:2025kyu,Cheung:2026pky}, an interpretation whose significance is debated~\cite{Shan:2025dcd,Chakraborty:2025pxt,Liu:2026kdc,Cuceu:2026har}.
Lensing by extended density profiles, and scattering in black-hole spacetimes with surrounding matter, have been studied before~\cite{Suyama:2005mx,Tambalo:2022wlm,Urrutia:2023mtk,Kouniatalis:2025itj,Hu:2026cjd,Blinov:2026bxj,Liu:2023xtb}. 
Closest to our work is Ref.~\cite{Choi:2026sjq}, which derives a density form factor by expanding to
first order in the full lens potential. The Born approximation around the free wave, its validity and the corrections beyond it have been studied in Refs.~\cite{Mizuno:2022xxp,Yarimoto:2024uew}, and an efficient weak-lensing approximation for general symmetric profiles has been proposed in Ref.~\cite{Wu:2025rvy}. We instead keep the point-lens phase of the total mass exactly, as in Ref.~\cite{Garoffolo:2026tqm}, and describe the environment only through the redistribution of that mass.

More specifically, the lens that we consider is a black hole of mass $M_{\rm BH}$ surrounded by an environment of mass $M_{\rm env}$, with total mass $M=M_{\rm BH}+M_{\rm env}$.
To isolate the effect of the distribution of the mass, we take as reference a point lens with the same total mass $M$, placed at the position of the black hole, and write the potential of the lens as that of this point lens plus the difference due to the fact that part of the mass is spread out in the environment.
The environment  enters the diffraction integral only through an extra phase, $\delta\Phi$: along each path, the difference between the delay produced by the actual distribution of matter and the delay that the same total mass would produce if it were all at the centre.
This extra phase measures only the redistribution of the mass.
It depends on the characteristic size of the environment, it is negative, since the reference point lens overestimates the mass enclosed by the paths that cross the environment, and, for the spike, it vanishes for the paths that pass outside its outer radius.
The same choice of reference potential was made in Ref.~\cite{Garoffolo:2026tqm} for a Schwarzschild black hole, where it was shown that a Born expansion around the free wave is not adequate for a field proportional to $1/r$, since successive Newtonian insertions generate large logarithms of the distances, and that expanding around the point lens resums them.

The environments that we consider are dilute: 
 they hold only a fraction of the mass of
the lens, and close to the centre, where their surface density can exceed the
critical density for lensing, the deflection is dominated by the black hole. 
In particular, the lens keeps the two images of the reference point lens: a primary image, on the side of the source, and a fainter secondary image, on the opposite side and closer to the black hole
(see Fig.~\ref{fig:two_images}).
The environment changes the phase and the amplitude with which each of them reaches the observer, and, since the two paths pass at different distances from the black hole, the two images see the environment differently.

All the numerical results of this paper are obtained with the full diffraction integral, at all orders in the mass of the environment (for efficient numerical methods see, e.g., Refs.~\cite{Feldbrugge:2019fjs,Villarrubia-Rojo:2024xcj,Ephremidze:2026era}).
To interpret them, though, we expand the integral to first order in the aforementioned
extra phase. We evaluate it in the Fraunhofer approximation, in an
appropriate regime  keeping  both the primary image and the wave scattered near the lens, which forms the secondary image (see~\cite{Garoffolo:2026tqm} for a discussion on these limits).
When the two images are well separated, $wy^2\gg1$ and $y^2\gg w$, with $y$ the impact parameter in units of the Einstein radius, this gives a closed {\it two-image} formula, which makes the physics of the problem transparent.
The delay of the primary image multiplies the whole signal, and is therefore a shift of its arrival time. What is left is the difference between how the two images see the environment; this
quantity oscillates in frequency with the period set by the time delay between the two images of the reference point lens, independently of the environment.
The formula also shows how the two images, which cross the environment at
different distances from the black hole, see it differently. 
A path that passes well inside the environment collects an extra phase proportional to the logarithm of the size of the environment: it is the Shapiro phase of the mass that the reference point lens places at the centre but that in fact lies outside the path. 
For the secondary image, this mass deficit is seen by the scattered wave according to its resolution.
At low frequency the wave cannot resolve the environment, and sees the black hole and the environment as a single point mass $M$ (for the low-frequency expansion of the amplification factor of a general profile, see Ref.~\cite{Tanaka:2026bql}); at high frequency it resolves the inner region, and sees the black hole alone, of mass $M-M_{\rm env}$.
Across the transition, which falls at $w\sim1$ when the size of the environment is comparable to the distance of the secondary image from the black hole, the amplitude of the secondary image changes with frequency by a fraction of order $M_{\rm env}/M$.

These signatures, however, do not by themselves mean that lensing can detect the environment.
The reference point lens is a tool of the calculation, but in a real observation the mass of the lens and the position of the source are not known. A \emph{different} point lens, with a mass and an impact parameter other than those of the reference, also changes the lensed signal, and it can mimic, partly or entirely, the effect of the environment.
The relevant question we ask is therefore not how large the imprint of an environment is, but \emph{which part of it cannot be mimicked by a change of the parameters of a point lens}.
The two-image formula answers the question  in two limits.
In geometric optics the environment changes only the relative delay and the relative magnification of the two images: these are the only two quantities that geometric optics measures, and a point lens of different mass and impact parameter reproduces both exactly, so that any information that distinguishes the environment must come from wave optics.
In wave optics, what a point lens cannot reproduce is the change with frequency of the secondary image across $w$ of order unity, since for a point lens the relative amplitude of the two images does not depend on frequency.
This picture anticipates the trends of the forecast: environments much smaller than the images act as point masses, environments much larger than them are absorbed by a point lens of smaller mass, and the best cases are those of intermediate size, which the two images see differently.

We then assess the prospects of LISA and ET, for massive black-hole binaries at $z_s=2$ and stellar-mass binaries at $z_s=0.1$, lensed by black holes whose mass places the signal in the wave-optics regime.
We compute Fisher-matrix forecasts with the full diffraction integral, for a model with seven parameters: the amplitude, the phase and the arrival time of the signal, the mass of the lens and the impact parameter, and the dimensionless mass fraction $m$ and the size $L$ of the environment, in units of the Einstein radius.
We consider two levels of knowledge. In the idealized case in which everything but
the environment is known, including the absolute arrival time of the signal, the
data measure mainly the delay of the primary image,
 and therefore not $m$ and $L$ separately but the combination $mL^p$ on which this delay depends~\footnote{The exponent $p$ quantifies how sensitive the signal is to
changes in the size of the environment relative to changes
in its mass fraction, and depends on the density profile
and the lensing configuration.}, with
  $p>0$.
In this case the environment is detected over most of the grid of sizes, mass fractions and impact parameters that we consider: the loudest sources measure a halo of one per cent of the mass of the lens at every size, and a spike as large as the Einstein radius or larger, while a spike much smaller than the Einstein radius acts as a point mass: it is measured only for $L\simeq0.3$ and $m\gtrsim0.1$, and never for $L=0.1$.
The two-image formula predicts the exponent $p$ from the dependence of the delay of the primary image on the size of the environment. This estimate agrees with the one found from the Fisher matrix where the approximations behind it hold.
When all the parameters are free, a point lens of different mass and position absorbs most of the effect of the environment: the errors grow by factors of $1.5$ to $3\times10^4$, depending on the environment and on its size, and the environment is detected mostly when it constitutes a large fraction of the total mass, $m\gtrsim0.1$, and best for a spike of about the Einstein radius.
A mismatch analysis, which compares the signal with that of the best-fitting point lens of any mass and impact parameter, confirms this fact: at $y=0.3$ and $1$, a spike of one to a few Einstein radii with a mass fraction $\gtrsim0.1$--$0.15$, and a halo with a mass fraction $\gtrsim0.15$--$0.3$, can be told apart from the best point lens.
The analytic results explain these trends.

Our results show that GW lensing can measure the 
environment of a black hole in some cases: with all parameters free, for
heavy environments of size comparable to the Einstein radius, through the frequency
dependence of the secondary image around $w$
of order unity.

The paper is organized as follows.
Section~\ref{sec:framework} sets up the diffraction integral, the point lens and the first-order expansion around it, and evaluates it in the geometric-optics, Fraunhofer and two-image limits for a generic environment.
Section~\ref{sec:environments} applies these results to a halo and a dark-matter spike.
Section~\ref{sec:fisher} presents the Fisher-matrix forecasts and the mismatch analysis, and we conclude in Section~\ref{sec:conclusions}.
 Appendix~\ref{app:isotropic} relates the areal and isotropic radii and derives the weak-field potential,  
Appendix~\ref{app:fraun} derives the Fraunhofer results for the two environments,
and Appendix~\ref{app:forecast} gives numerical checks of the Fisher forecast.

\section{Wave propagation and the diffraction integral}
\label{sec:framework}

This section sets up, for a generic spherical environment, the tools we use in the rest of the paper.  First, we split the potential of the lens into that of a point mass with the \emph{total} mass of the system, which we treat exactly, and an extra potential $\delta U$ that describes how this mass is redistributed. Second, we write the amplification factor as the diffraction integral,  in which every path across the lens plane carries the delay of the point lens plus an extra delay $\delta\Phi$ due to the environment. The same integral, at first order in $\delta\Phi$ or to all orders, underlies both the analytic results of Sec.~\ref{sec:environments} and the forecast of Sec.~\ref{sec:fisher}. Third, we evaluate the first-order term in three limits: geometric optics, the Fraunhofer limit, and two well-separated images. Each isolates one piece of the physics: how each image is delayed, how the secondary image changes, and which combination of the two survives an unknown arrival time. This last combination is what is going to decide, in the forecasts of  Sec.~\ref{sec:fisher}, which part of the environmental signal can be told apart from a point lens.

We work with $c=1$, and we use a massless, minimally coupled scalar to track the propagation of the gravitational-wave amplitude.
Effects specific to spin two---including polarization transport, helicity mixing and polarization-dependent deflection---are not captured by this scalar model~\cite{Dolan:2007ut,Dolan:2008kf,Cusin:2019rmt,Andersson:2020gsj,Dalang:2021qhu,Oancea:2022szu}.
 This is a good approximation in our setup, since we work at small deflection
angles and in the eikonal regime of the scattering, where
  these effects are suppressed and the scalar describes each polarization~\cite{CarrilloGonzalez:2025gqm}.

For a static spherical configuration, we take the spatially isotropic form of the line element,
\begin{equation}
 \ud s^2=-A(r)\,\ud t^2+D(r)\bigl(\ud r^2+r^2\ud\Omega^2\bigr),
 \label{eq:metric}
\end{equation}
with the asymptotic normalization
\begin{equation}
 A(r),D(r)\longrightarrow 1\qquad (r\longrightarrow\infty).
 \label{eq:metric_asymptotic}
\end{equation}
Writing a monochromatic solution to $\Box\phi=0$ as $\phi(t,\bm r)=e^{-\ii\omega t}[A(r)D(r)]^{-1/4}\chi(\bm r)$ eliminates the radial first-derivative term~\cite{Carrillo-Gonzalez:2026}.
The remaining function obeys the flat-space Helmholtz equation with an effective scattering potential,
\begin{equation}
 (\nabla^2+\omega^2)\chi=4\omega^2\Ueff(r)\chi,
 \label{eq:helmholtz}
\end{equation}
where
\begin{align}
 4\Ueff(r)&=1-\frac{D}{A}
 +\frac{1}{\omega^2}\left(\frac{h'}{2}+\frac{h^2}{4}+\frac{h}{r}\right),\nonumber\\
 h(r)&=\frac12\frac{\ud}{\ud r}\ln[ A(r)D(r)],
 \qquad {}'\equiv\frac{\ud}{\ud r}.
 \label{eq:Ueff}
\end{align}
In the weak-field limit the leading term of $\Ueff$ is the Newtonian potential.

As lens, we consider a black hole of mass $M_{\rm BH}$ surrounded by an environment of mass $M_{\rm env}$, and we write
\be
	M=M_{\rm BH}+M_{\rm env} \,,
	\label{eq:total_mass}
\ee
for the total mass.
We separate the effective potential as
\begin{equation}
 \Ueff=\Unewt+\delta U,\qquad \Unewt(r)=-\frac{GM}{r},
 \label{eq:Ueff_split}
\end{equation}
so that $\Unewt$ is the potential of a point lens with the total mass of the system, and $\delta U$ describes how the actual distribution of the mass differs from it.
This redistribution of the mass, at fixed total mass, is at the heart of our discussion.

The environments that we consider are non-relativistic and dilute, $GM_{\rm env}\ll L_{\rm env}$, with $L_{\rm env}$ the size of the environment ($a_0$ for the halo and $r_{\rm sp}$ for the spike of Sec.~\ref{sec:environments}), and we work at first order in $G$. At this order the effective potential of Eq.~\eqref{eq:Ueff} is the Newtonian potential of the black hole and of the environment,
\begin{eqnarray}
U_{\rm eff}(r)&=&U(r)+O(G^2),
\nonumber
\\
U(r)&=&-\frac{G\,m(r)}{r}-4\pi G\int_r^\infty dr'\,r'\rho(r'),
\label{eq:Uweak}
\end{eqnarray}
where $\rho$ is the density of the environment and $m(r)$ the mass enclosed within $r$, black hole included.  The frequency-independent derivative terms of Eq.~\eqref{eq:Ueff} cancel at this order, and the areal and isotropic radii coincide inside quantities that are already of first order in $G$ (see the formulas in Appendix~\ref{app:isotropic}).  The second term in Eq.~\eqref{eq:Uweak} is the potential of the shells outside $r$. They exert no force inside them, but they do change the propagation time of a wave. Outside the environment $m(r)=M$, the shell term vanishes, and $U=U_{\rm newt}$. Using the exterior mass deficit, $M-m(r)=4\pi\int_r^\infty dr'\,r'^2\rho(r')$, the extra potential $\delta U$ of Eq.~\eqref{eq:Ueff_split} takes an especially instructive form,
\begin{equation}
\delta U(r)=\frac{4\pi G}{r}\int_r^\infty dr'\,r'\,(r'-r)\,\rho(r').
\label{eq:dUgeneral}
\end{equation}
Every shell at $r'>r$ contributes positively to this difference: the point lens places that material at the centre, whereas the actual environment spreads it over a range of radii. In particular, $\delta U(r)\geq0$ for a non-negative density: relative to a point lens of equal total mass, the true environment produces a smaller gravitational delay along paths inside it. Equation~\eqref{eq:dUgeneral} is all we need to know about  the environment: in Sec.~\ref{sec:environments} we insert in it the density of the dark matter halo and of the spike
profiles that we consider.

\subsection{Geometry and dimensionless quantities}
\label{subsec:geometry}

We  describe the geometry of the system and introduce the dimensionless quantities used throughout. Three transverse length scales organize the problem: the Fresnel length $r_{\rm F}$, the Einstein radius $R_{\rm E}$, and the resolution $1/k$ of the wave scattered by the lens. In the following sections the size of the environment is compared with each of them: with $R_{\rm E}$ to decide which images cross it, with $r_{\rm F}$ to decide over which region the direct wave averages it, and with $1/k$ to decide whether the scattered wave resolves it.

\begin{figure}[t]
 \centering
 \includegraphics[width=\columnwidth]{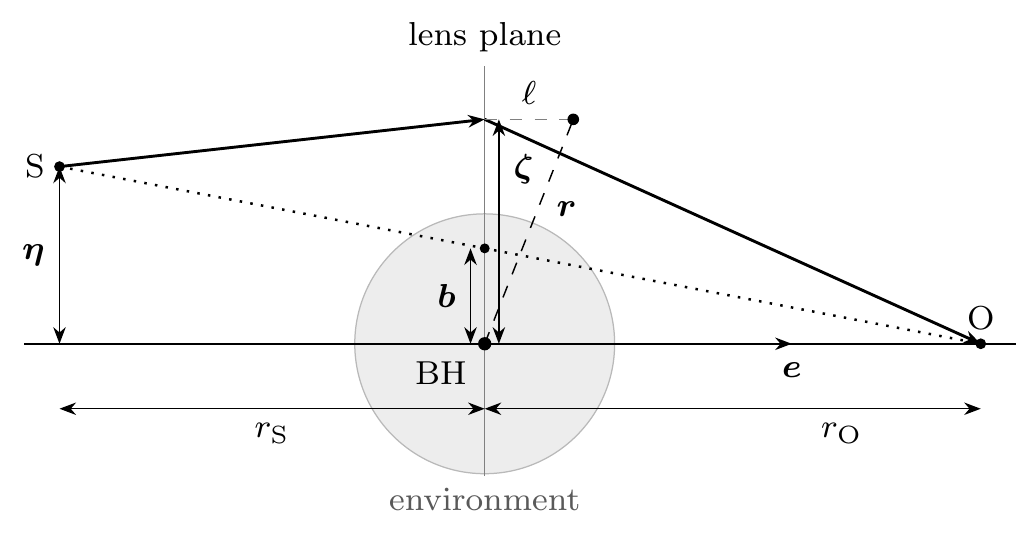}
 \caption{Geometry. The lens (BH) and the observer $O$ lie on the optical axis, with unit vector $\bm e$; the source $S$ is displaced from it by $\bm\eta$. The unlensed path (dotted) crosses the lens plane at $\bm b$. A path through the lens plane at $\bm\zeta$ (solid) is used in the diffraction integral; a point near the lens is $\bm r=\ell\bm e+\bm\zeta$. The shaded region indicates the environment; the drawing is not to scale.}
 \label{fig:geometry}
\end{figure}

We place source and observer at distances $r_{\rm S}$ and $r_{\rm O}$ from the lens, and define the reduced distance
\begin{equation}
 \reff\equiv\frac{r_{\rm O}r_{\rm S}}{r_{\rm O}+r_{\rm S}}.
 \label{eq:reff}
\end{equation}
This quantity defines the Fresnel distance
\be
	\rF\equiv\sqrt{\frac{\reff}{\omega}}\,,
	\label{eq:fresnel_length}
\ee
representing the transverse distance over which the phase of the unlensed wave changes by order one.
We choose coordinates in which the lens and the observer lie on the same line, the optical axis, with unit vector $\bm e$, and decompose a position around the lens into its components along the optical axis and in the lens plane,
\begin{equation}
 \bm r=\ell\,\bm e+\bm\zeta,\qquad \bm\zeta\cdot\bm e=0.
 \label{eq:r_decomposition}
\end{equation}
The source is displaced from the optical axis by a transverse vector $\bm\eta$, and we call $\bm b\equiv\bm\eta  (\reff /r_{\rm S})$ its position projected onto the lens plane, i.e.\ the point where the straight source--observer line crosses it, with $b=|\bm b|\ll\reff$.
We  also refer to $b$ as the impact parameter.
The geometry is sketched in Fig.~\ref{fig:geometry}.

The typical scale of image formation of a point lens is the Einstein radius,
\begin{equation}
 \RE\equiv\sqrt{4GM\reff},
 \label{eq:einstein_radius}
\end{equation}
and we measure transverse positions in its units,
\begin{equation}
 \bm x\equiv\frac{\bm\zeta}{\RE},\qquad
 \bm y\equiv\frac{\bm b}{\RE},
 \label{eq:x_y}
\end{equation}
with $x=|\bm x|$ and $y=|\bm y|$.
The number of Fresnel zones inside the Einstein radius,
\begin{equation}
 w\equiv4GM\omega=\frac{\RE^2}{\rF^2},
 \label{eq:w}
\end{equation}
determines the role of coherence in lensing.
When $w\gg1$, many Fresnel zones fit inside the Einstein radius: the contributions of neighbouring zones interfere destructively and wash out diffraction, except around the stationary paths, which admit a ray-optics interpretation.
When $w\lesssim1$, the Fresnel zone extends across the Einstein ring, and interference and diffraction are important.
The combination $wy^2=b^2/\rF^2$ compares the impact parameter with the Fresnel length.
Finally, the wavenumber
\begin{equation}
 k\equiv\frac{wy}{\RE}=\frac{\omega b}{\reff}
 \label{eq:k}
\end{equation}
is the transverse momentum transferred to a wave deflected from the lens towards the observer, and $1/k$ is the transverse resolution of the scattered wave.
Since $b\ll\reff$, all deflection angles are small, and we neglect corrections suppressed by $1/(\omega\reff)$.

\subsection{The diffraction integral}
\label{subsec:diffraction}

When source and observer are far from the lens, and the lens is thin compared with these distances, Eq.~\eqref{eq:helmholtz} can be solved in the eikonal ($\omega b \gg 1 $) and small-angle approximation (for corrections beyond the eikonal approximation, see Refs.~\cite{Bruyere:2026gnt,Bruyere:2026xzb}).
Since the local wavenumber in Eq.~\eqref{eq:helmholtz} is $\omega\sqrt{1-4\Ueff}\simeq\omega(1-2\Ueff)$, a path that crosses the lens plane at $\bm\zeta$ accumulates, in addition to the geometric phase of its length, the phase $-2\omega\int\ud\ell\,\Ueff$.
The wave reaches the observer along all such paths, and the amplification factor, the ratio between the lensed and the unlensed wave at the observer, is the diffraction integral~\cite{Takahashi:2003ix,Nakamura:1999uwi}, which in our dimensionless variables  reads
\begin{equation}
	F_w (\bm y) \simeq\frac{w}{2\pi\ii}
	\int\ud^2x\,e^{\ii w \Phi(\bm x,\bm y)+\ii w \delta\Phi( \bm x)} \,,
 \label{eq:F}
\end{equation}
where
\begin{align}
     \Phi(\bm x, \bm y) &= \frac{|\bm x-\bm y|^2}{2} -\ln\frac{x}{y} \,,\label{eq:Phi} \\
     \delta\Phi(\bm x) &=-\frac{1}{2GM}\int_{-\infty}^{\infty}\ud\ell\,\delta U\!\left(\sqrt{\RE^2x^2+\ell^2}\right). \label{eq:deltaPhi}
\end{align}
Thus the diffraction integral in Eq.~\eqref{eq:F} is the sum over all paths crossing the lens plane once, each weighted by a phase which is the sum of these two contributions.
In particular, $\Phi(\bm x, \bm y)$ is the time delay of a path in the field of the point lens of mass $M$: it contains the geometric path difference, the first term in Eq.~\eqref{eq:Phi}, and the Shapiro delay of the point lens, $-(1/2GM)\int\ud\ell\,\Unewt=-\ln x+{\rm const}$.
On the other hand, $\delta\Phi(\bm x)$ is the change of the time delay due to the environment, which redistributes the mass over an extended region, rather than concentrating it at the centre.
Note that the constant in the point-lens delay can be chosen arbitrarily, because it is common to all paths and can thus be reabsorbed in the normalization.
In Eq.~\eqref{eq:Phi} we fix it by writing the logarithm as $\ln(x/y)$, which gives the standard form of the point-lens amplification factor, Eq.~\eqref{eq:F0_kummer} below.

For a spherical environment the extra delay has a transparent form in terms of the \emph{projected} mass. Let $m_{\rm p}(x)$ be the mass of the black hole and of the environment inside the cylinder of radius $\zeta=R_{\rm E}x$ around the optical axis, so that $m_{\rm p}\to M$ at large $x$. Inserting Eq.~\eqref{eq:dUgeneral} in Eq.~\eqref{eq:deltaPhi} gives
\begin{eqnarray}
\frac{d\,\delta\Phi}{dx}&=&\frac{1}{x}\left[1-\frac{m_{\rm p}(x)}{M}\right],
\nonumber\\
\delta\Phi(x)&=&-\int_x^{\infty}\frac{dx'}{x'}\left[1-\frac{m_{\rm p}(x')}{M}\right].
\label{eq:dPhiproj}
\end{eqnarray}
The extra delay is therefore fixed by a single function, the fraction of the mass that lies outside the cylinder through $x$, and it is negative and increasing in $x$ for any non-negative density. Where this fraction is constant, $\delta\Phi$ is a logarithm: inside an extended environment, $1-m_{\rm p}/M\simeq M_{\rm env}/M$ and $\delta\Phi\simeq-(M_{\rm env}/M)\ln[L_{\rm env}/(\RE x)]$, the logarithm of the mass deficit; outside a truncated environment, $m_{\rm p}=M$ and $\delta\Phi=0$.

In deriving Eq.~\eqref{eq:F} we have treated $4\omega^2\Ueff$ as proportional to $\omega^2$, so that the phase accumulated along each path is proportional to $\omega$.
The derivative terms of Eq.~\eqref{eq:Ueff} are instead independent of frequency.
Such terms do not decouple at low frequency: they can change the zero-frequency limit of the amplification factor, and invalidate the diffraction integral at sufficiently low frequency, as shown in Ref.~\cite{Garoffolo:2026hyx}.
For the environments that we consider they are of order $G^2$ (their contributions cancel at first order in $G$, see Appendix~\ref{app:isotropic}), and we neglect them together with the other post-Minkowskian corrections $G^n$ for $n\ge2$, which are considered in Ref.~\cite{Garoffolo:2026tqm}.

\subsection{The point lens}
\label{subsec:point_lens}

For a point lens, the amplification factor is known analytically and, in a suitable limit, it contains the two objects that organize all later results: the direct wave and the scattered wave, which become the primary and the secondary image in geometric optics. Their relative magnification and delay are all that geometric optics can measure about the lens.

Without environment, $\delta\Phi=0$, the integral of Eq.~\eqref{eq:F} is the point lens amplification factor
\begin{equation}
 F^{(0)}_w(\bm y) \equiv\frac{w}{2\pi\ii}
 \int\ud^2x\,e^{\ii w\Phi(\bm x, \bm y)}.
 \label{eq:F0}
\end{equation}
The integral over the angle of $\bm x$ gives a Bessel function, and the remaining radial integral gives the familiar result~\cite{Takahashi:2003ix,Nakamura:1999uwi}
\begin{align}
 	F^{(0)}_w(y) ={}& e^{\frac{\pi w}{4}}\Gamma\left(1-\frac{\ii w}{2}\right)  \left(\frac{wy^2}{2}\right)^\frac{\ii w}{2}\nonumber\\
 	&\times {}_1F_1\left(\frac{\ii w}{2};1;\frac{\ii wy^2}{2}\right),
 \label{eq:F0_kummer}
\end{align}
where $\Gamma$ denotes Euler's gamma function and ${}_1F_1$ is the confluent hypergeometric (Kummer) function.
Eq.~\eqref{eq:F0_kummer} depends only on $y = |\bm y|$ because of the axisymmetry of the lens model.

A simple decomposition of the point-lens response is available when $wy^2\gg1+w^2$, leading to a physically transparent understanding of the system.
With the asymptotic expansion of ${}_1F_1$~\cite{DLMF},
\begin{align}
 {}_1F_1\! &\left(\frac{\ii w}{2};1;\frac{\ii wy^2}{2}\right) \simeq \nonumber \\
 &\simeq \frac{(-\ii wy^2/2)^{-\ii w/2}}
 {\Gamma(1-\ii w/2)} \left[1-\frac{\ii w}{2y^2}+O\Bigl(\frac{1+w^2}{y^4}\Bigr)\right]\nonumber\\
 &~~+\frac{e^{\ii wy^2/2}(\ii wy^2/2)^{\ii w/2-1}}{\Gamma(\ii w/2)} \left[1+O\!\left(\frac{1+w^2}{wy^2}\right)\right].
 \label{eq:kummer_asymptotic}
\end{align}
Substituting into Eq.~\eqref{eq:F0_kummer} leads to
\begin{equation}
 F^{(0)}_w(y)
 \simeq 1-\frac{\ii w}{2y^2}+B_w(y)+O\Bigl(\frac{1+w^2}{y^4}\Bigr),
 \label{eq:F0_direct_scattered}
\end{equation}
where
\begin{equation}
 B_w(y) \equiv\frac{1}{y^2}\,e^{\ii wy^2/2}
 \left(\frac{wy^2}{2}\right)^{\ii w}
 \frac{\Gamma(1-\ii w/2)}{\Gamma(1+\ii w/2)}.
 \label{eq:B}
\end{equation}

The distinction between the terms in Eq.~\eqref{eq:F0_direct_scattered} is most transparent in their phases.
With the choice of normalization made in Eq.~\eqref{eq:Phi}, the amplification factor is measured relative to the unlensed wave.
Consequently the nonoscillatory contribution has the travel time of the unperturbed source--observer path: it is the \emph{direct} component.
By contrast, the factor $e^{\ii wy^2/2}$ in $B_w(y)$ contributes the additional time $2GMy^2$: it corresponds to propagation via the lens.
We  refer to $B_w(y)$ as the \emph{scattered} component.
For real $w$, its modulus satisfies $|B_w(y)|=1/y^2$ and exhibits the characteristic scaling of Coulomb scattering.
For $w\lesssim1$, where
the two images are blurred, the terminology ``direct'' and ``scattered'' still refers to well-defined pieces of the asymptotic wave amplitude, but neither piece should be identified with a separately observable ray.

\subsubsection{Geometric optics for the point lens}
\label{subsec:point_lens_GO}

Let us discuss the geometric-optics limit of the point lens, which identifies the direct and scattered components with the two images and fixes the notation, $x_\pm$, $\mu_\pm$ and $T(y)$, used in the rest of the paper. 
Equations~\eqref{eq:F0_direct_scattered} and~\eqref{eq:B} have a clear interpretation in terms of the stationary points of the integral of Eq.~\eqref{eq:F0}.
For $w\gg1$ the phase $w\Phi$ oscillates rapidly, and only the neighbourhoods of its stationary points contribute.
The stationarity condition, $\nabla_{\bm x}\Phi=0$, is $\bm x-\bm y-\bm x/x^2=0$: the stationary points lie on the line through the lens along $\bm y$.
Denoting by $x$ the signed coordinate along $\bm y$, they satisfy the lens equation~\cite{Schneider:1992bmb}
\begin{equation}
 x^2-yx-1=0,\qquad
 x_\pm=\frac{y\pm\sqrt{y^2+4}}{2}\,,
 \label{eq:lens_equation}
\end{equation}
with the convention that the image $x_+>0$ lies on the same side as the source, the image $x_-<0$ on the opposite side.
The Hessian of $\Phi$ has eigenvalues $1\pm1/x^2$ in the radial and tangential directions, so that the magnifications are $\mu_\pm=(1-x_\pm^{-4})^{-1}$, i.e.
\begin{equation}
 |\mu_\pm|=\frac{y^2+2}{2y\sqrt{y^2+4}}\pm\frac12.
 \label{eq:magnifications}
\end{equation}
The primary image is a minimum of $\Phi$ and the secondary a saddle point.
The stationary-phase evaluation of Eq.~\eqref{eq:F0} then gives
\begin{equation}
 F^{(0)}_w (y)\simeq|\mu_+|^{1/2}e^{\ii w\Phi(\bm x_+,\bm y)}
 +|\mu_-|^{1/2}e^{\ii w\Phi(\bm x_-,\bm y)-\ii\pi/2},
 \label{eq:F0_GO}
\end{equation}
where the phase $-\pi/2$ records the saddle character of the secondary image.
The difference of the phases of the two images defines their relative time delay,
\begin{align}
	T(y) &\equiv \Phi(\bm x_-, \bm y )-\Phi(\bm x_+, \bm y)\nonumber\\
	&=\frac{y\sqrt{y^2+4}}{2}+\ln\frac{\sqrt{y^2+4}+y}{\sqrt{y^2+4}-y},
	\label{eq:time_delay}
\end{align}
in units of $4GM$.
Normalizing Eq.~\eqref{eq:F0_GO} to the arrival time and amplitude of the primary image, we get
\begin{equation}
 	F^{(0)}_w (y) \simeq 1 + \frac{|\mu_-|^{1/2}}{ |\mu_+|^{1/2}}e^{\ii w T(y)-\ii\pi/2}.
 	\label{eq:F0_GO_normalized}
\end{equation}
For $y\gg1$, 
\be
	x_+ \simeq y \,, \qquad x_- \simeq -\frac{1}{y} \,.
	\label{eq:lens_equation_large_y}
\ee
and the relative magnification and time delay
\be
	 \frac{|\mu_-|^{1/2}}{ |\mu_+|^{1/2}} \simeq \frac{1}{y^2} \,, \qquad T(y) \simeq y^2/2+\ln y^2+1 \,.
\ee 
For $w\gg1$, Stirling's formula gives
\be
	\frac{\Gamma(1-\ii w/2)}{\Gamma(1+\ii w/2)}\simeq e^{-\ii w\ln(w/2)+\ii w-\ii\pi/2} \,,
	\label{eq:stirling}
\ee
and Eq.~\eqref{eq:B} becomes
\be
	B_w(y)\simeq \frac{1}{y^2}\,e^{\ii w(y^2/2+\ln y^2+1)-\ii\pi/2} \,,
	\label{eq:B_GO}
\ee
which is the second term of Eq.~\eqref{eq:F0_GO_normalized}.
The scattered component $B_w(y)$ is therefore the wave-optics continuation of the secondary image: its modulus is the same at any $w$, while its phase differs from the geometric-optics one through the ratio of Gamma functions.

\begin{figure}[t]
 \centering
 \includegraphics[width=\columnwidth]{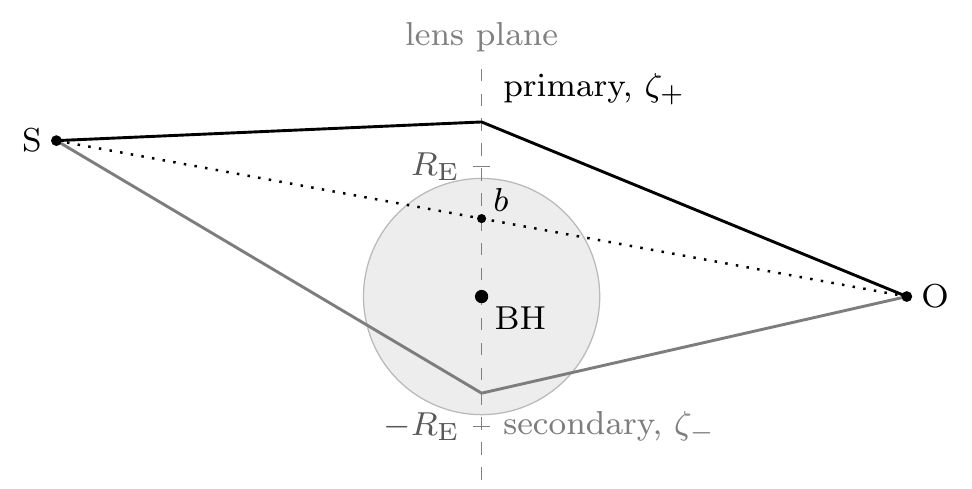}
 \caption{Geometric-optics interpretation of the two stationary contributions. The bright path intersects the lens plane at $\zeta_+>0$, while the faint path crosses on the other side, $\zeta_-<0$. The paths are drawn as straight segments joined at the lens plane only to indicate their transverse positions; their true trajectories are bent continuously.}
 \label{fig:two_images}
\end{figure}

At perfect alignment the image locus is an Einstein
 ring of radius $\RE$.
For $y\gg1$, the brighter image crosses the lens plane near $\zeta_+\simeq b$, whereas the faint image lies on the opposite side at $|\zeta_-|\simeq\RE/y$, with $\zeta_\pm=\RE x_\pm$.
Figure~\ref{fig:two_images} illustrates these trajectories.

\subsection{Born approximation of the diffraction integral}
\label{subsec:born}
Although all of our numerical results will be obtained integrating the full diffraction integral of Eq.~\eqref{eq:F}, it is useful to study its behavior in several limiting situations, as it will allow us to gain physical understanding of the results.  Thus, we now expand the diffraction integral to first order in the extra delay. This turns the problem into the linear response of the point lens to $\delta\Phi$, Eq.~\eqref{eq:F1}, which for a spherical environment reduces to the one-dimensional Fresnel result, Eq.~\eqref{eq:F1_radial}. We then evaluate it in three limits, each of which isolates a different part of the physics and is used later. 

To do so, we assume that the additional delay induced by the environment mass redistribution is small compared with that of the point lens, and, more precisely, that the phase it induces is small, $w|\delta\Phi|\ll1$, over the region that contributes to the integral.
We then keep $w\Phi$ in the exponent of Eq.~\eqref{eq:F} and expand the exponential of $w\,\delta\Phi$,
\begin{equation}
 F_w(\bm y)=\frac{w}{2\pi\ii}\int\ud^2x\,e^{\ii w\Phi(\bm x, \bm y)}
 \Bigl[1+\ii w\,\delta\Phi-\frac{w^2\delta\Phi^2}{2}+\dots\Bigr].
 \label{eq:born_series}
\end{equation}
Each term in this expansion defines a term of the Born series of the diffraction integral, $F_w=F^{(0)}_w+F^{(1)}_w+\cdots$, with $F^{(0)}_w$ of Eq.~\eqref{eq:F0}.
The first Born term is
\begin{equation}
 F^{(1)}_w(\bm y)=\frac{w}{2\pi\ii}
 \int\ud^2 x\,e^{\ii w\Phi(\bm x, \bm y)}\,
 \ii w\,\delta\Phi(\bm x),
 \label{eq:F1}
\end{equation}
in which each path contributes with the weight $\ii w\,\delta\Phi$.
Since the Shapiro delay of the total mass is kept in $\Phi$, the large logarithm $-w\ln x$ is never expanded: what is expanded is only the delay due to the redistribution of the mass.
From now on we consider lenses that are axisymmetric, namely $\delta\Phi(\bm x) = \delta\Phi(x)$.
In this case the integral over the angle of $\bm x$ in Eq.~\eqref{eq:F1} gives a Bessel function, and
\begin{align}
	F^{(1)}_w(y)= w^2\, y^{\ii w}\, e^{\ii w y^2/2} \, {\cal I}^{\delta \Phi}_w(y),
	\label{eq:F1_radial}
\end{align}
with
\be
	{\cal I}^{\delta \Phi}_w(y) \equiv \int_0^{+\infty} \ud x \, x^{1 - \ii w}\, e^{\ii w x^2/2}\, J_{0} (w x y)  \, \delta\Phi(x),
	\label{eq:I}
\ee
where $J_0$ is the Bessel function of order zero; $F^{(1)}_w$ only depends on the modulus of $\bm y$.
Eq.~\eqref{eq:F1_radial} is the Born result and it contains the response of both the direct and the scattered wave components, and it is valid for any $y$; in particular, it can be used near alignment, $y\lesssim1$, where it is misleading to speak of two individually resolved rays.
When $w\lesssim1$, the phase of Eq.~\eqref{eq:F} is dominated by its quadratic term, $w|\bm x-\bm y|^2/2$, which changes by order one over a distance $\rF$ from $\bm b$, i.e.\ $|\bm x-\bm y|\sim1/\sqrt w$: transverse positions more than about $\rF$ from $\bm b$ cancel by destructive interference.
We can think of $F^{(1)}_w/F^{(0)}_w$ as a Fresnel-weighted average of $\ii w\,\delta\Phi$ over the region sampled by the wave, and structures finer than this transverse coherence length cannot be localized by it.
Keeping $\delta\Phi$ only linearly requires its contribution to the full waveform to remain perturbative; if the accumulated phase is large, one should instead keep $\exp[\ii w\,\delta\Phi]$ inside the diffraction integral, Eq.~\eqref{eq:F}.

This is the same type  of resummation, or
dressing technique, used  in~\cite{Garoffolo:2026tqm}, where the Born series was built around the Coulomb wave of the point lens rather than around the free wave: the $1/r$ tail of the potential, whose phase grows logarithmically with distance, is treated exactly, and only the short-range part of the potential is expanded.
A Born expansion of the diffraction integral around the free wave would instead expand $e^{-\ii w\ln x}$, producing at each order powers of the logarithm.
 In the eikonal limit, expanding the exponential of Eq.~\eqref{eq:F} in $\delta\Phi$ while keeping $\Phi$ gives the Born series around the Newtonian wave of the point lens, as shown in Sec.~II\,D of~\cite{Garoffolo:2026tqm}; Eq.~\eqref{eq:F1}  is its
 first term. Unlike the closed forms of~\cite{Garoffolo:2026tqm}, which were obtained for single power-law potentials, it holds for any profile.

\subsubsection{Geometric optics limit for the environment in Born approximation}
\label{subsec:born_GO}

In geometric optics the first Born term tells us how the environment delays each image. It also shows why geometric optics alone cannot separate an environment from a point lens: as we are going to discuss, the environment only multiplies each image by a phase, and a point lens of different mass and position reproduces any such change. 
For $w\gg1$, evaluating Eq.~\eqref{eq:F1} by stationary phase, as for Eq.~\eqref{eq:F0_GO}, gives
\begin{align}
 F^{(1)}_w (y)&\simeq \ii w\,\delta\Phi^+|\mu_+|^{1/2} e^{\ii w\Phi(\bm x_+,\bm y)}\nonumber\\
 &\quad+\ii w\,\delta\Phi^-|\mu_-|^{1/2} e^{\ii w\Phi(\bm x_-, \bm y)-\ii\pi/2}\,,
 \label{eq:F1_GO}
\end{align}
where we have defined
\be
	\delta \Phi^\pm \equiv \delta \Phi (x_\pm), \label{eq:deltaPhi_images}
\ee
namely the environmental phase shift evaluated at the two image positions.
At this order in the Born series, the environment therefore acts by multiplying each of the two point-lens contributions by its local phase increment $\ii w\,\delta\Phi^\pm$.
For each component to be described accurately, the change of its phase must remain small, $w\,|\delta\Phi^\pm|\ll1$ as well as the amplitude of the first Born term has to remain a small correction to the point lens, namely
\begin{equation}
 |\mu_\pm|^{1/2}\,w\,|\delta\Phi^\pm|\ll1\,.
 \label{eq:born_validity}
\end{equation}
The statement made at the beginning of this subsection can now be made explicit. Normalized to the primary image, Eq.~\eqref{eq:F0_GO_normalized}, the point lens is described in geometric optics by two numbers, the relative magnification $|\mu_-/\mu_+|$, a function of $y$ alone, and the delay $4GM\,T(y)$; the absolute magnification and arrival time are degenerate with the distance and the coalescence time of the source. At first order, Eq.~\eqref{eq:F1_GO} changes only the second: the common phase $w\,\delta\Phi^+$ is absorbed by the arrival time, and the relative phase becomes $w\,[T(y)+\delta\Phi^- -\delta\Phi^+]$. This is reproduced exactly by a point lens at the same $y$ with mass $M(1+\epsilon)$, $\epsilon=(\delta\Phi^--\delta\Phi^+)/T(y)$. At the next order in $1/w$ the environment also changes the magnifications, through the curvature of $\delta\Phi$ at the images, and this is reproduced by a change of $y$. Two numbers are measured and two parameters are available, and the map between them is invertible: in geometric optics no environment that doesn't change the number of images can be told apart from a point lens.
Anticipating our results, this is the origin of 
some of the correlations we  find in Sec.~\ref{sec:fisher}.

\subsubsection{Fraunhofer limit}
\label{subsec:born_fraunhofer}

Dropping the wavefront curvature near the lens isolates the scattered wave, and hence the change of the secondary image. This is the limit in which the effect of the environment can be computed in closed form at any $w$, and in which its resolution by the scattered wave, through the scale $1/k$, becomes explicit.

This is the Fraunhofer regime, and it can be obtained by expanding the geometric part of $w\Phi$ as
\begin{equation}
\frac{w|\bm x-\bm y|^2}{2} 
\simeq  \frac{wy^2}{2}-w\,\bm y\cdot\bm x,
 \label{eq:geometric_phase_expansion}
\end{equation}
namely we drop the quadratic term $\propto w x^2 / 2$, which is small for $x\ll1/\sqrt w$, i.e.\ for $\zeta\ll\rF$.
This treats incident and outgoing wavefronts as locally planar.
In this approximation, the first Born term of Eq.~\eqref{eq:F1_radial} becomes
\begin{align}
	F^{(1)}_{w , {\rm Fraun}} (y) \simeq \, w^2\, y^{\ii w}\, e^{\ii w y^2/2} \, {\cal I}^{\delta \Phi}_{w , {\rm Fraun}} (y),
	\label{eq:F1_fraunhofer}
\end{align}
with
\be
	{\cal I}^{\delta \Phi}_{w , {\rm Fraun}} (y) \equiv  \int_0^{+\infty} \ud x \, x^{1 - \ii w} \, J_{0} (w x y)  \, \delta\Phi(x).
	\label{eq:I_fraunhofer}
\ee
Note that ${\cal I}^{\delta \Phi}_{w , {\rm Fraun}}$ is a Fourier--Bessel transform of the extra phase, dressed by the Shapiro factor $x^{-\ii w}$ of the point lens.
Since $wxy=k\zeta$, with $k$ of Eq.~\eqref{eq:k} and $\zeta=\RE x$, the Bessel function selects the transverse wavenumber $k$ of the extra phase.
Structures of $\delta\Phi$ on transverse scales much smaller than $1/k$ are not resolved and act together as a single, more compact perturbation, while the extra phase on scales much larger than $1/k$ averages out, except where it varies rapidly, e.g.\ near the lens.
Therefore, for an environment of size much smaller than $1/k$ the scattered wave sees only its total mass, which is already included in the point lens, whereas for an environment of size much larger than $1/k$ it resolves the redistribution of the mass.

The Fraunhofer approximation is important because it isolates the change, due to the environment, of the secondary image, i.e.\ of the scattered component of the wave.
We show this fact in two ways.
First, the Fraunhofer limit of the point lens is exactly its scattered wave: dropping the quadratic term in Eq.~\eqref{eq:F0}, the radial integral gives $F^{(0)}_{w,{\rm Fraun}}(y)=B_w(y)$, with $B_w(y)$ of Eq.~\eqref{eq:B}.
Second, without the quadratic term the stationarity condition of the phase becomes $yx+1=0$, which selects $x=-1/y$, the position of the secondary image for $y\gg1$, Eq.~\eqref{eq:lens_equation_large_y}.
Physically, the primary image belongs to the nearly forward-propagating field and is not included in a finite-angle scattering amplitude.
One can reach the same conclusion by sending both endpoints to infinity at fixed deflection angle. The impact parameter $b$ then diverges, placing the primary path beyond the extent of the environment.

Thus a quantity that  plays a key role in the discussion is the fractional change of the secondary image due to the environment,
\begin{align}
	{\cal R}_w (y) &\equiv \frac{F^{(1)}_{w , {\rm Fraun}} (y)}{B_w(y)}\nonumber\\
	&=2^{\ii w}\, (wy)^{2 - \ii w}\,  \frac{\Gamma (1 + \ii w /2)}{\Gamma(1- \ii w /2)}\, {\cal I}^{\delta \Phi}_{w , {\rm Fraun}} (y).
	\label{eq:R}
\end{align}
Its real part is the fractional change of the amplitude of the secondary image, and its imaginary part the change of its phase.
 For the halo and the spike, ${\cal I}^{\delta\Phi}_{w,{\rm Fraun}}$ is obtained in closed form in Sec.~\ref{sec:environments}, from a single radial integral of $\delta U$ (Appendix~\ref{app:fraun}). 

\begin{figure*}[t]
\centering
\includegraphics[width=\textwidth]{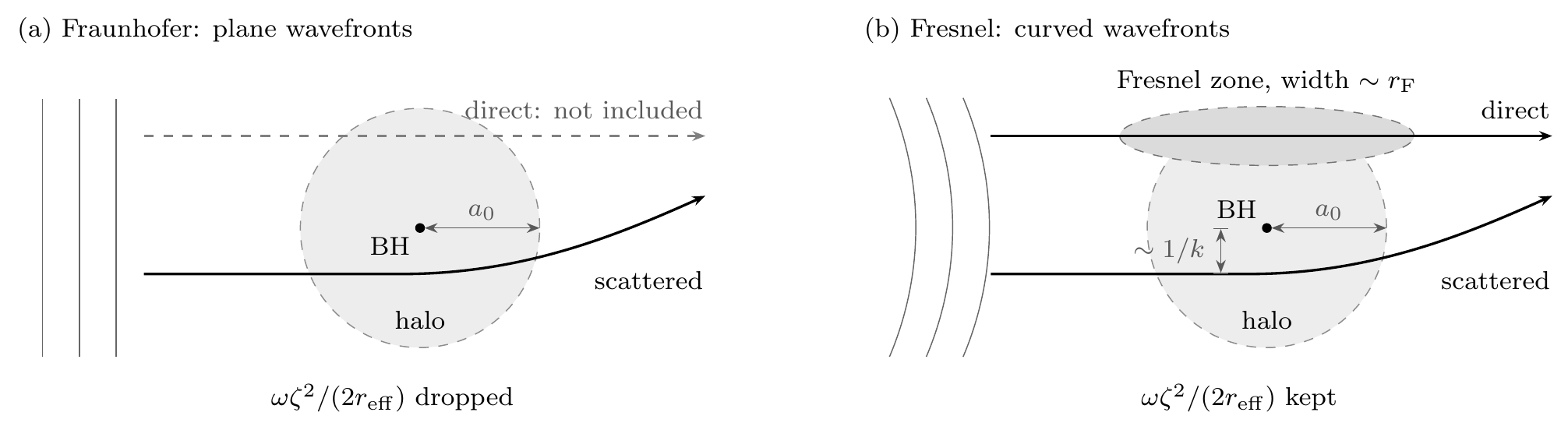}
\caption{Complementary approximations for the GW lensing caused by an extended environment. Both panels depict the same extended mass distribution; the curved and straight trajectories are conceptual indications of the dominant contributions to lensing. (a) In the Fraunhofer approximation the quadratic propagation phase is omitted. The resulting environmental correction captures the scattered branch, but not the response of the direct branch. (b) Retaining wavefront curvature in the Fresnel calculation restores the direct contribution, associated with a coherence region around the unlensed path, in addition to the scattered one. The relevant Fresnel transverse scale $r_{\rm F}$ is different from the scattered-wave scale $1/k$.}
\label{fig:fraunhofer_vs_fresnel}
\end{figure*}

The Fraunhofer approximation therefore tells us how the secondary image changes.
To know how the primary image changes as well, one has to keep the quadratic term, i.e.\ to use the full first Born term, the Fresnel result of Eq.~\eqref{eq:F1_radial}.
Figure~\ref{fig:fraunhofer_vs_fresnel} illustrates the two approximations.

\subsubsection{Two-image limit}
\label{subsec:born_two_image}

When the two images of the point lens are well separated, $wy^2\gg1$, and the secondary image passes inside the Fresnel scale~\cite{Jow:2022pux}, $y^2\gg w$, the geometric-optics and Fraunhofer limits combine into a closed form for the full first-order result.
 This is the central result of the section. It shows that the change of the primary image is a pure delay, which the unknown arrival time absorbs, and that the observable effect of the environment is the \emph{difference} between how the two images see it. This difference is the quantity that the forecast of Sec.~\ref{sec:fisher} tests. 
The extra phase along the path of the primary image, $\delta\Phi^+$ of Eq.~\eqref{eq:deltaPhi_images}, is a constant.
Adding and subtracting it in the integrand of Eq.~\eqref{eq:F1}, and using Eq.~\eqref{eq:F0}, we write the first Born term, exactly, as
\begin{align}
	F^{(1)}_w(y)={}&\ii w\,\delta\Phi^+\,F^{(0)}_w(y)
	\nonumber\\
	&+\frac{w}{2\pi\ii}\int\ud^2x\,e^{\ii w\Phi(\bm x,\bm y)}\,\ii w\bigl[\delta\Phi(x)-\delta\Phi^+\bigr].
	\label{eq:F1_split}
\end{align}
The first term is the point lens result multiplied by the extra delay along the path of the primary image.
The second term contains the rest, and it is the only contribution that we approximate.
Its integrand vanishes at the primary image, $\bm x=\bm x_+$, so that this region contributes only at relative order $1/(wy^2)$, and the integral comes from the region around the lens, where the secondary image lies.
There, the quadratic term of the geometric time delay (i.e. $wx^2/2 \supset \Phi (\bm x, \bm y)$ as in Eq.~\eqref{eq:geometric_phase_expansion}), is such that $wx^2/2\simeq w/(2y^2)$, and it can be dropped if $y^2\gg w$.
In other words, once the primary image has been removed, what is left is the secondary image, which is precisely what the Fraunhofer approximation describes.
Without the quadratic term the second term is the difference of two Fraunhofer integrals, Eq.~\eqref{eq:F1_fraunhofer}: the one of $\delta\Phi(x)$ is ${\cal R}_w(y)B_w(y)$, Eq.~\eqref{eq:R}, the change of the secondary image, and the one of the constant $\delta\Phi^+$ is $\ii w\,\delta\Phi^+B_w(y)$.
Dividing by the point lens result, we find the ratio
\begin{equation}
\frac{F^{(1)}_w(y)}{F^{(0)}_w(y)}\simeq\ii w\,\delta\Phi^+
+\frac{B_w(y)\bigl[{\cal R}_w(y)-\ii w\,\delta\Phi^+\bigr]}{F^{(0)}_w(y)},
\label{eq:F1_two_image}
\end{equation}
with $F^{(0)}_w$ of Eq.~\eqref{eq:F0_kummer}, or $1-\ii w/(2y^2)+B_w(y)$ for $wy^2\gg1$.
Its corrections are of relative order $1/(wy^2)$ and $w/y^2$; the former include a frequency-independent change of the magnification of the primary image, which the unknown amplitude of the signal absorbs.

Equation~\eqref{eq:F1_two_image} has a simple structure.
The first term factors out the correction to the primary image: it is the point-lens result multiplied by the extra delay along the path of the primary image.
It is linear in $\ii w$, since at first order in the Born expansion a delay $\delta t$ appears as $1+\ii w\,\delta t$ rather than $e^{\ii w\,\delta t}$, and it can be reabsorbed in a shift of the arrival time of the whole signal.
What is left, the second term, is the difference between how the environment modifies the two images: in the square bracket, ${\cal R}_w$ is the correction to the secondary image, the Fraunhofer result, and $-\ii w\,\delta\Phi^+$ removes from it the correction to the primary, which the first term has already applied to the whole signal, including the secondary image.
The second term oscillates like $B_w(y)$.
Its period in $w$ is set by the time delay of the two images of the point lens, $2\pi/T(y)$ with $T(y)$ of Eq.~\eqref{eq:time_delay}, and its amplitude by the difference between the environmental corrections to the two images: it depends on how differently the two images see the environment.
For the same reason, a change of the relative delay of the two images does not change the period of the oscillations at this order: it appears in the bracket as a term growing linearly in $w$.

\subsection{Summary of the tools}
The analysis of the following parts rests on five results of this section, which we summarize:
\begin{itemize}
    \item[(i)] The extra potential $\delta U$ measures only the redistribution of the mass, so the large point-lens delay is never expanded.
    \item[(ii)] The first Born term, Eq.~\eqref{eq:F1_radial}, is a one-dimensional integral of the extra phase for any spherical environment, and the full diffraction integral, Eq.~\eqref{eq:F}, differs from it only by $e^{\ii w\delta\Phi}-1$ in place of $\ii w\,\delta\Phi$; we use both in Sec.~\ref{sec:fisher}. 
    \item[(iii)] In geometric optics the environment changes the arrival time and the magnification of each image, and a point lens of different mass and position reproduces the change of their relative delay and of the ratio of their magnifications exactly: what distinguishes an environment is a wave-optics effect. 
    \item[(iv)] The Fraunhofer limit gives the change of the secondary image, ${\cal R}_w(y)$ of Eq.~\eqref{eq:R}, in closed form, and its dependence on $k$ tells when the scattered wave resolves the environment. \item[(v)] In the two-image limit, Eq.~\eqref{eq:F1_two_image}, the primary image is only delayed, and the environment is seen through the difference of its effect on the two images, which oscillates with the period $2\pi/T(y)$ of the point lens. 
\end{itemize}
\section{Environments}
\label{sec:environments}

We now apply the results of Sec.~\ref{sec:framework} to two specific types of  dark-matter environments around a black hole.
The first is a diffuse halo, with a smooth radial profile and a single characteristic radius; the second is a spike, with a steeper profile bounded by an inner depleted region and an outer radius.
For each of them, the steps to obtain the lensed signal are the same.
 We insert the density in Eq.~\eqref{eq:dUgeneral} to obtain the extra potential, and from it the extra phase $\delta\Phi(x)$  which gives the Fresnel result, and the change of the primary image.
We then provide the Fraunhofer transform ${\cal I}^{\delta\Phi}_{w,{\rm Fraun}}(y)$ of Eq.~\eqref{eq:I_fraunhofer} in closed form, and with it the change of the secondary image, ${\cal R}_w(y)$ of Eq.~\eqref{eq:R}.
Finally, we combine the two results in the two-image limit, Eq.~\eqref{eq:F1_two_image}.
(The technical derivation of the Fraunhofer transforms is given in Appendix~\ref{app:fraun}.) Importantly,
our results are mostly analytical, and lead to a transparent
 understanding of the physics involved. 

\subsection{Dark-matter halo}
\label{subsec:halo}

We take a black hole of mass $M_{\rm BH}$ embedded in a halo of mass $M_h$ and characteristic radius $a_0$, with total mass $M=M_{\rm BH}+M_h$.
To describe the spacetime we adopt the Einstein-cluster solution of Ref.~\cite{Cardoso:2021wlq}, also used in Refs.~\cite{Guo:2026qfb,Kouniatalis:2025itj,Xavier:2023exm}.
In Ref.~\cite{Cardoso:2021wlq} the same solution was used to compute the tidal Love numbers of the black hole, together with its quasinormal modes and the emission of gravitational waves by a compact object orbiting it.
Its effective matter source has zero radial pressure and tangential stresses associated with particles on circular orbits.
The profile provides a concrete relativistic completion of a centrally concentrated, approximately Hernquist halo.
Our results, however, only require its weak-field Newtonian limit. The geometrical
quantities we use are defined in Appendix \ref{app:isotropic}.

The metric has the form of Eq.~\eqref{eq:arealmetric} with
\begin{align}
f(R)={}&\lp1-\frac{2GM_{\rm BH}}{R}\rp\eu^{\Upsilon(R)},\nn \\
g(R)={}&1-\frac{2GM_{\rm BH}}{R}\nn\\
&-\frac{2GM_hR}{(a_0+R)^2}\lp1-\frac{2GM_{\rm BH}}{R}\rp^2,
\label{eq:halo_metric}
\end{align}
where
\be
\Upsilon(R)=\sqrt{\frac{GM_h}{\xi}}\llp2\arctan\lp\frac{R+a_0-GM_h}{\sqrt{GM_h\xi}}\rp-\pi\rrp ,
\ee
with $\xi=2a_0-GM_h+4GM_{\rm BH}$.

We assume a dilute, extended halo, $GM_h\ll a_0$ and $GM_{\rm BH}\ll a_0$, so that at the same time $GM\ll a_0$.
In the Newtonian limit, at leading order in $GM_h/a_0$ and $GM_{\rm BH}/R$, Eq.~\eqref{eq:halo_metric} describes a black hole surrounded by a halo with the Hernquist density profile~\cite{Hernquist:1990be},
\be
\rho_{\rm H}(r)=\frac{M_ha_0}{2\pi r(r+a_0)^3},
\label{eq:hernquist}
\ee
in which $a_0$ sets where the density crosses over between its inner and outer power laws.
The effective potential is then the Newtonian potential of the black hole and the halo, Eq.~\eqref{eq:Uweak}, and inserting Eq.~\eqref{eq:hernquist} in Eq.~\eqref{eq:dUgeneral} we obtain the extra potential of the halo,
\begin{equation}
    \delta U_{\rm halo}(r) =\frac{GM_ha_0}{r(r+a_0)} =\frac{GM_h}{r}-\frac{GM_h}{r+a_0}\,.
\label{eq:deltaU_halo}
\end{equation}
The decomposition in the second equality clarifies its physical interpretation.
The first term, $GM_h/r$, removes the halo mass that the point lens of total mass $M$ places at the centre; the second, $-GM_h/(r+a_0)$, restores the extended gravitational field of the halo.
At $r\gg a_0$ the extra potential decays as $GM_ha_0/r^2$, whereas at $GM_{\rm BH}\ll r\ll a_0$ it approaches $GM_h/r$, so that the local Coulomb field is that of the central black hole, of mass $M-M_h$.

\subsubsection{Extra phase and the diffraction integral}
\label{subsec:halo_phase}
The extra phase of the halo, Eq.~\eqref{eq:deltaPhi}, is
\begin{align}
\delta\Phi_{\rm halo}(x)={}&-\frac{1}{2GM}\int_{-\infty}^{\infty}\dd\ell\,\frac{GM_ha_0}{r(r+a_0)} \nn\\ &\nn \\
={}&-\frac{M_h}{M}\times
\begin{cases}
~\dfrac{\operatorname{arccosh}(L/x)}{\sqrt{1-(x/L)^2}} & x<L,\\[1.2ex]
~1 & x=L,\\[0.5ex]
~\dfrac{\arccos(L/x)}{\sqrt{(x/L)^2-1}} & x>L,
\end{cases}
\label{eq:deltaPhi_halo}
\end{align}
where $r=\sqrt{\RE^2x^2+\ell^2}$, and we have defined the size of the halo in units of the Einstein radius,
\be
L\equiv\frac{a_0}{\RE}\,.
\label{eq:alpha}
\ee
In the two limits
\begin{equation}
\delta\Phi_{\rm halo}(x)\simeq-\frac{M_h}{M}\times
\begin{cases}
\ln(2L/x), & x\ll L,\\[0.5ex]
\pi L/(2x), & x\gg L.
\end{cases}
\label{eq:deltaPhi_halo_limits}
\end{equation}
Inside the halo the phase is a logarithm of the size of the halo: it is the Shapiro phase of the mass that the point lens places at the centre, but that actually lies outside the path, accumulated between $x$ and $L$.
Outside the halo it decays the way expected by an inverse-square potential.
The extra phase of Eq.~\eqref{eq:deltaPhi_halo} enters the diffraction integral of Eq.~\eqref{eq:F}, whose radial integral we evaluate numerically; since $\delta\Phi_{\rm halo}$ is analytic for ${\rm Re}\,x>0$, contour rotation in the complex $x$ plane is an efficient implementation.

\begin{figure}[t]
 \centering
 \includegraphics[width=\columnwidth]{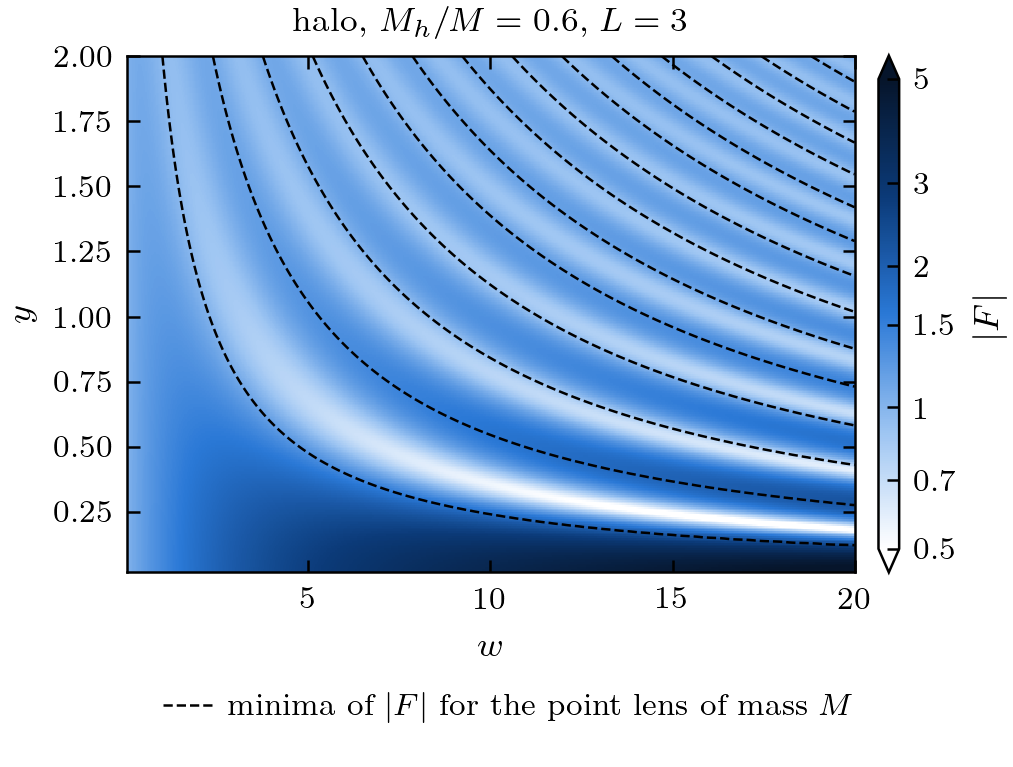}
 \caption{Modulus of the amplification factor, $|F_w(y)|$, of a black hole with a halo, $M_h/M=0.6$ and $L=a_0/R_E=3$, computed with the full diffraction integral, Eq.~\eqref{eq:F}, as a function of $w$ and $y$. Dashed lines: minima of $|F^{(0)}_w(y)|$ in $w$ for the point lens of the same total mass $M$. Colours outside the range $0.5\le|F|\le5$ are saturated.}
 \label{fig:diffraction_halo}
\end{figure}

Figure~\ref{fig:diffraction_halo} shows the modulus of the amplification factor of a black hole with a halo, computed with the full diffraction integral, Eq.~\eqref{eq:F}, for $M_h/M=0.6$ and $L=3$, as a function of $w$ and $y$.
The white fringes are the frequencies at which the two images interfere destructively, and the dashed lines mark those of the point lens of the same total mass.
The halo moves the fringes to higher $w$: at $y=1$, the first fringe moves from $w=2.28$ to $3.21$, and the fourth from $11.34$ to $16.27$.
The shift of the phase between the images, $w$ times the change of the time delay, grows with frequency, and so does the distance between the fringes of the halo and those of the point lens.

Table~\ref{tab:halo_sizes} gives illustrative values of the masses and of the size of the halo for different physical cases, together with the Einstein radius at $\reff=1\,$Gpc and the size of the halo in units of it, $L$.
In both cases $L$ ranges from a few times $10^{-2}$ to about one, so that the halo can be smaller than, comparable to, or larger than the separation of the two images.

\begin{table*}
\centering
\small
\begin{tabular}{l c c c c c c}
\toprule
Case & $M_{\rm BH}/M_\odot$ & $M_h/M_\odot$ & $M/M_\odot$ & $a_0$ & $\RE$ & $L$ \\
\midrule
Massive black hole with a halo & $10^6$ & $10^5$ & $1.1\times10^6$ & $1$--$10\,$pc & $14\,$pc & $0.07$--$0.7$ \\
Intermediate-mass black hole with a  halo & $10^3$ & $10^2$ & $1.1\times10^3$ & $0.01$--$1\,$pc & $0.46\,$pc & $0.02$--$2$ \\
\bottomrule
\end{tabular}
\caption{Illustrative masses and halo sizes, with $M_h=0.1\,M_{\rm BH}$ and $a_0$ chosen around the Einstein radius, Eq.~\eqref{eq:einstein_radius}, at $\reff=1\,$Gpc, and $L=a_0/\RE$, Eq.~\eqref{eq:alpha}. The Einstein radius scales as $(M\reff)^{1/2}$. The first case corresponds to the LISA lenses of Table~\ref{tab:sources}, the second to the ET lenses.}
\label{tab:halo_sizes}
\end{table*}

\subsubsection{Fraunhofer limit}
\label{subsec:halo_fraunhofer}

The Fraunhofer transform of the extra phase, Eq.~\eqref{eq:I_fraunhofer}, can be computed in closed form from the radial integral of its potential (Appendix~\ref{app:fraun}).
It depends on $w$ and on
\begin{equation}
\beta\equiv ka_0=wyL,
\label{eq:beta}
\end{equation}
which compares the halo radius with the transverse resolution $1/k$ of the scattered wave: for $\beta\ll1$ this wave cannot resolve the radial structure of the halo, whereas for $\beta\gg1$ it resolves the inner mass deficit.
We find
\begin{align}
&{\cal R}^{\rm halo}_w ={}-\frac{M_h}{M}\Biggl[\frac{\beta^2}{\ii w}\,{}_2F_3\lp1,1;\tfrac32,1+\tfrac{\ii w}{2},1+\tfrac{\ii w}{2};-\tfrac{\beta^2}{4}\rp\nn\\
&+\frac{\pi w\,\Gamma(\ii w-1)\,\beta^{2-\ii w}}{2\sinh(\pi w/2)}\,{}_1F_2\lp1-\tfrac{\ii w}{2};1,\tfrac{3-\ii w}{2};-\tfrac{\beta^2}{4}\rp  \nn\\
&+\frac{\pi\beta\,\Gamma\lp1+\tfrac{\ii w}{2}\rp\Gamma\lp\tfrac{1-\ii w}{2}\rp}{2\,\Gamma\lp1-\tfrac{\ii w}{2}\rp\Gamma\lp\tfrac{1+\ii w}{2}\rp}\,{}_1F_2\lp\tfrac12;\tfrac{1+\ii w}{2},\tfrac{1+\ii w}{2};-\tfrac{\beta^2}{4}\rp \Biggr].
\label{eq:R_halo}
\end{align}

Once the mass fraction is factored out, it depends only on $w$ and $\beta$.
Its real part gives the fractional change of the amplitude of the secondary image, and its imaginary part the change of its phase. 

Two limits clarify its meaning:

\paragraph{The wave does not resolve the halo.}
For $\beta\ll1$ the halo acts as a $1/r^2$ potential, and only the last term in the square bracket contributes at leading order,
\begin{align}
{\cal R}^{\rm halo}_w(y)\simeq{}&-\frac{M_h}{M}\,\frac{\pi\beta}{2}\,\frac{\Gamma\lp1+\frac{\ii w}2\rp}{\Gamma\lp1-\frac{\ii w}2\rp}\,\frac{\Gamma\lp\frac{1-\ii w}{2}\rp}{\Gamma\lp\frac{1+\ii w}{2}\rp},
\label{eq:R_halo_unresolved}
\end{align}
which is the small-angle result of Ref.~\cite{Garoffolo:2026tqm} for the $1/r^2$ channel.
The correction vanishes as $\beta\to0$: the point lens of mass $M$ is recovered.

\paragraph{The wave resolves the halo.}
For $\beta\gg1$ the wave resolves the interior of the halo, and
\begin{align}
    {\cal R}^{\rm halo}_w(y)\simeq-\frac{M_h}{M}\Bigl\{1+\ii w\Bigl[\ln\beta-{\rm Re}\,\psi\lp1+\frac{\ii w}{2}\rp\Bigr]\Bigr\} ,
    \label{eq:R_halo_resolved}
\end{align}
where $\psi$ is the digamma function.  
Within the Fraunhofer limit, which requires $y^2\gg w$, Eq.~\eqref{eq:R_halo_resolved} holds for
$\beta\gg\max(1,w)$ at any $w$: it does not assume $w\gg1$. For $0.1\le w\le3$ it
differs from Eq.~\eqref{eq:R_halo} by less than $0.05\,M_h/M$ for $\beta\ge10\max(1,w)$. 
Since the square bracket in Eq.~\eqref{eq:R_halo_resolved} is real, the two terms in the braces have a direct meaning.
The real part, $-M_h/M$, is a reduction of the amplitude of the secondary image: deep inside the halo $\delta U_{\rm halo}\to GM_h/r$, which removes the halo mass from the point lens, and the amplitude of the secondary is that of a point lens of mass $M-M_h$.
The imaginary part is a phase shift, and it contains a logarithm of the size of the halo.
The point lens carries the Shapiro delay of the total mass $M$, which is the correct enclosed mass outside the halo but overestimates it inside.
The logarithm corrects for this: it is the phase of the mass missing inside the halo, accumulated between the scale $1/k$ probed by the scattered wave and $a_0$, beyond which the point lens is exact.
It has the same origin, and the same coefficient $-w\,M_h/M$, as the logarithm of the extra phase inside the halo, Eq.~\eqref{eq:deltaPhi_halo_limits}, with $1/k$ in place of the transverse position of the path.
Around the free wave this term arises only from the second Born term, with one insertion of the Newtonian potential and one of the halo, while with the point-lens delay kept in the diffraction integral it appears already at first order in $M_h$.

\begin{figure}
\centering
\includegraphics[width=\columnwidth]{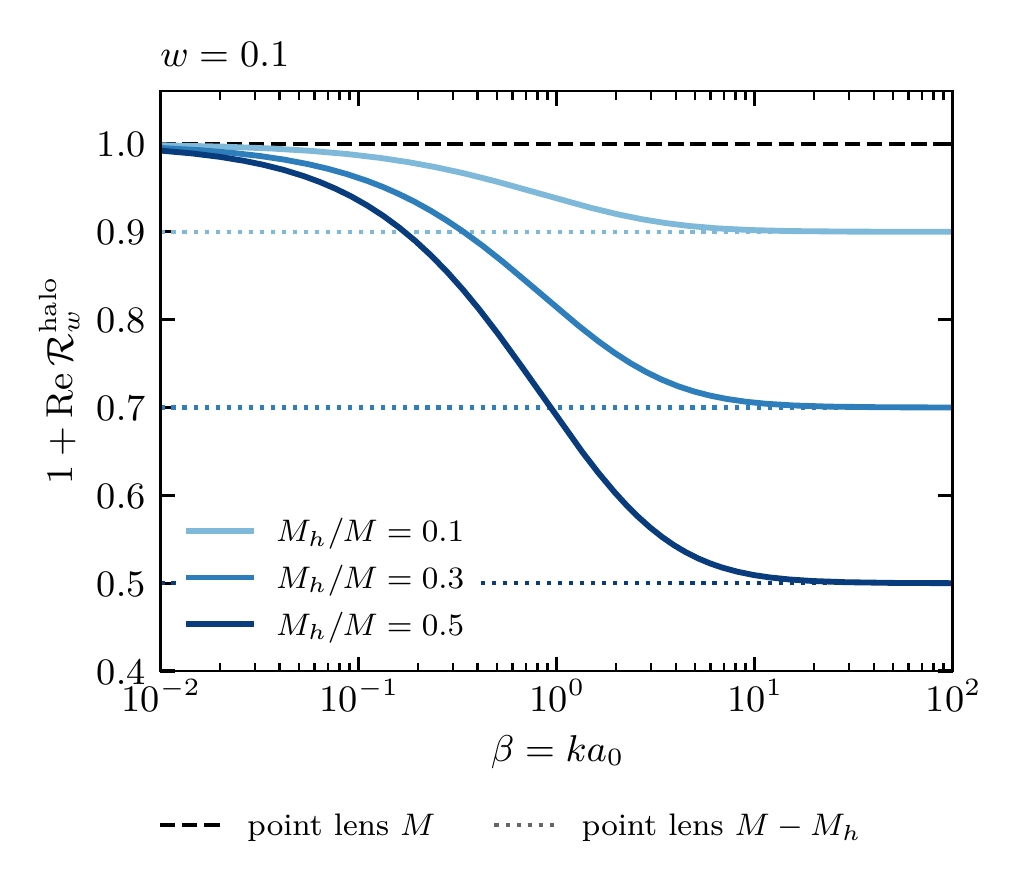}
\caption{Amplitude of the secondary image of a black hole with a halo, $1+{\rm Re}\,{\cal R}^{\rm halo}_w$, relative to the secondary image $B_w(y)$ of the point lens of mass $M$, Eq.~\eqref{eq:B}, as a function of $\beta=ka_0$, at $w=0.1$, for $M_h/M=0.1$, $0.3$ and $0.5$, from Eq.~\eqref{eq:R_halo}. The dashed line is the point lens of mass $M$, and the dotted lines the point lenses of mass $M-M_h$, at $1-M_h/M$.}
\label{fig:haloR}
\end{figure}

Figure~\ref{fig:haloR} shows this behavior. At $\beta\ll1$ the correction to the secondary image tends to zero, and the point lens with total mass $M$ is recovered.
At $\beta\gg1$ its amplitude approaches that of a point lens with mass $M-M_h$.
Thus increasing $\beta$ interpolates between two effective enclosed masses.

\subsubsection{Two-image limit}
\label{subsec:halo_two_image}

For $wy^2\gg1$ and $y^2\gg w$, Eq.~\eqref{eq:F1_two_image} with $\delta\Phi^+=\delta\Phi_{\rm halo}(x_+)$ and ${\cal R}^{\rm halo}_w$ of Eq.~\eqref{eq:R_halo} gives
\begin{align}
\frac{F^{(1)}_w(y)}{F^{(0)}_w(y)}\simeq{}&\ii w\,\delta\Phi^+_{\rm halo}
+\frac{B_w(y)\bigl[{\cal R}^{\rm halo}_w(y)-\ii w\,\delta\Phi^+_{\rm halo}\bigr]}{F^{(0)}_w(y)},
\label{eq:F1_two_image_halo}
\end{align}
which requires no numerical integral.

\begin{figure*}
\centering
\includegraphics[width=\textwidth]{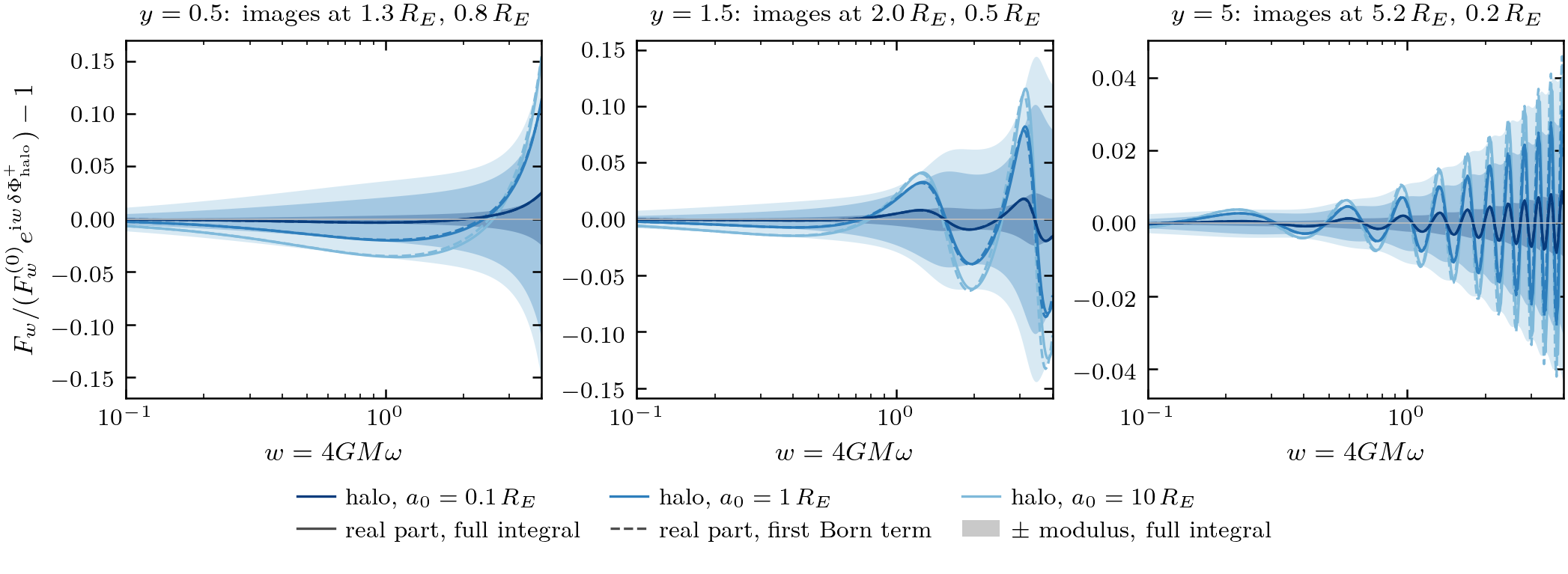}
\caption{Signal of a black hole with a halo relative to the point lens, with the delay of the primary image removed, $F_w/(F^{(0)}_w e^{\ii w\,\delta\Phi^+_{\rm halo}})-1$, as a function of $w$, for $M_h/M=0.1$ and $a_0=0.1$, $1$ and $10\,\RE$ (dark to light blue), at $y=0.5$, $1.5$ and $5$: real part (solid lines) and $\pm$ its modulus (shaded), with $F_w$ the full diffraction integral, Eq.~\eqref{eq:F}. Dashed lines: real part of its first-order expansion, $F^{(1)}_w/F^{(0)}_w-\ii w\,\delta\Phi^+_{\rm halo}$, Eq.~\eqref{eq:F1_two_image_halo}, with $F^{(1)}_w$ the Fresnel result, Eq.~\eqref{eq:F1_radial}. The positions of the two images of the point lens are indicated above each panel.
}
\label{fig:haloImages}
\end{figure*}

When the primary path passes inside the halo, $b\ll a_0$, both images carry a logarithm of the size of the halo: $w\,\delta\Phi^+_{\rm halo}\simeq-w(M_h/M)\ln(2L/x_+)$ for the primary, Eq.~\eqref{eq:deltaPhi_halo_limits}, and $-w(M_h/M)\ln\beta$ in ${\cal R}^{\rm halo}_w$ for the secondary, Eq.~\eqref{eq:R_halo_resolved}.
The two have the same coefficient, $-w\,M_h/M$: each is the Shapiro phase of the mass that the point lens places at the centre but that actually lies outside the path, accumulated per logarithmic interval of scale, and it depends only on that mass.
They differ only in the inner scale at which they start, the position of the primary path for the primary image and $1/k$ for the secondary.
In the bracket of Eq.~\eqref{eq:F1_two_image_halo} only their difference enters, $\ln\beta-\ln(2L/x_+)=\ln(wyx_+/2)\simeq\ln(wy^2/2)$, since $x_+=y\,[1+\mathcal O(1/y^2)]$.
Then
\begin{align}
&\frac{F^{(1)}_w(y)}{F^{(0)}_w(y)} \simeq{}  \ii w\, \delta\Phi^+_{\rm halo} + \nonumber\\
 &~~~ - \frac{M_h}{M} \frac{B_w(y)}{F^{(0)}_w(y)} \llp 1 + \ii w \lp \ln \frac{wy^2}{2} - {\rm Re} \, \psi \lp 1 + \tfrac{\ii w}{2}  \rp \rp \rrp ,
\label{eq:F1_two_image_halo_inside}
\end{align}
and the size of the halo has dropped out, up to corrections of order $(y/L)^2\ln(L/y)$ and $\ln\beta/\beta^2$. The bracket has a simple meaning. Its term $-M_h/M$ is the change of the amplitude of the secondary image when the mass of the point lens is lowered to $M-M_h$ at fixed $b$, and the logarithms are the change of its phase under the same rescaling: the change of $B_w(y)$ under $\delta\ln M=-M_h/M$ and $\delta\ln y=+M_h/(2M)$, i.e.\ at the same physical offset $b$. Together with the common delay of the first term, absorbed by the arrival time, the whole first-order signal is that of a point lens of mass $M-M_h$, the black hole alone, at the same $b$, at every $w$ and not only in geometric optics. A halo that encloses both images is therefore degenerate with the parameters of the point lens even in wave optics; information on its mass and size comes only from configurations in which the two images see it differently, $a_0\lesssim b$. This anticipates the results of Sec.~\ref{sec:fisher}.

\begin{table}
\centering
\small
\begin{tabular}{c c c c}
\toprule
$y$ &  $T(y)$ & $2\pi/T(y)$  & $wy^2$ \\
\midrule
$0.5$  & $1.01$ & $6.2$  & $0.025$--$1$\\
$1.5$ & $3.26$ & $1.93$  & $0.23$--$9$ \\
$5$ & $16.8$ & $0.375$    & $2.5$--$100$  \\
\bottomrule
\end{tabular}
\caption{For the three panels of Fig.~\ref{fig:haloImages}: range of $wy^2$ for $0.1\leq w\leq4$, time delay between the two images of the point lens in units of $4GM$, Eq.~\eqref{eq:time_delay}, and the period in $w$ of the oscillations that it predicts. At $y=0.5$ the first period ends outside the range shown.}
\label{tab:haloPeriods}
\end{table}

The logarithms also signal a limitation of the first-order result.
For the change of the secondary image to be perturbatively small in the resolved regime, the condition is
\begin{equation}
    \frac{M_h}{M}\,w\left|\ln\beta-{\rm Re}\,\psi\lp1+\frac{\ii w}{2}\rp \right|\ll1,
\label{eq:halo_log_control}
\end{equation}
and similarly $w|\delta\Phi^+_{\rm halo}|\ll1$ for the primary image.
Thus $M_h/M\ll1$ alone is insufficient when the phase has accumulated over many scales.
If these conditions fail, the unexpanded extra phase should be kept inside the diffraction integral, Eq.~\eqref{eq:F}.
A large common phase, however, is not necessarily a large \emph{observable} effect, because a delay shared by both images can be absorbed into the arrival time: what matters for identifying the halo and distinguishing it from a lens 
is the relative phase of the two images, in which, as shown above, the size of the halo drops out when both images are inside it.
In geometric optics, $w\gg1$, ${\rm Re}\,\psi(1+\ii w/2)\simeq\ln(w/2)$, and the braces in Eq.~\eqref{eq:R_halo_resolved} become $1+\ii w\ln(2yL)$: a frequency-independent change of the amplitude of the secondary image, by the fraction $-M_h/M$, and a phase shift linear in $w$, i.e.\ a time delay.

\begin{figure*}[t]
\centering
\includegraphics[width=0.94\textwidth]{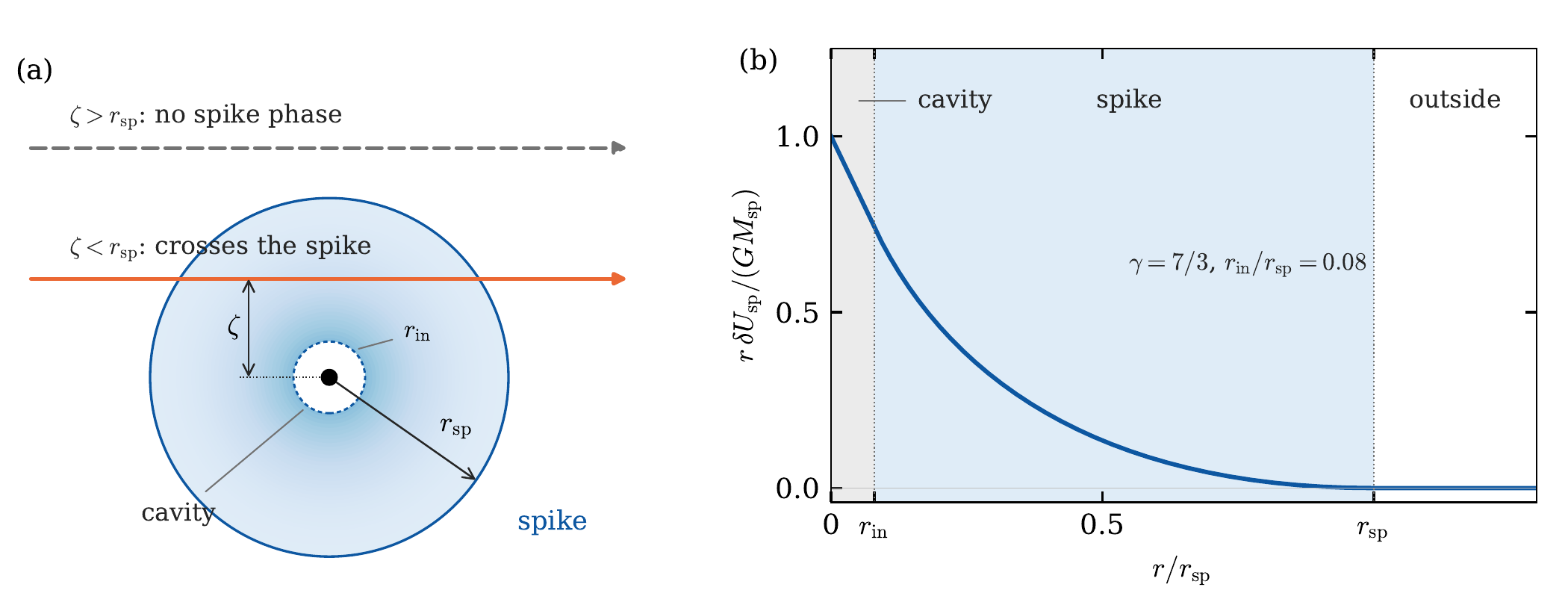}
\caption{Geometry and effective potential of the truncated dark-matter spike. (a) A central black hole is surrounded by a matter-free cavity and a finite spike. The straight transverse paths illustrate why a line of sight passing beyond the outer edge acquires no extra phase from the spike, whereas a path crossing the matter region can acquire one; they are not a ray approximation to the full Fresnel integral. The cavity is exaggerated for visibility. (b) Positive potential difference from the total-mass point lens, plotted as $r\,\delta U_{\rm sp}/(GM_{\rm sp})$ for $\gamma=7/3$ and $r_{\rm in}/r_{\rm sp}=0.08$ to show the transitions clearly. The function vanishes for $r\ge r_{\rm sp}$.}
\label{fig:spike_geom}
\end{figure*}

We compute the full diffraction integral, Eq.~\eqref{eq:F}, and plot in Fig.~\ref{fig:haloImages} the combination $F_w/(F^{(0)}_w e^{\ii w\,\delta\Phi^+_{\rm halo}})-1$: the signal relative to the point lens, with the delay of the primary image removed.
In the Born approximation this combination is $F^{(1)}_w/F^{(0)}_w-\ii w\,\delta\Phi^+_{\rm halo}$, which for $wy^2\gg1$ and $y^2\gg w$ is the oscillating part of the two-image formula, Eq.~\eqref{eq:F1_two_image_halo}, namely its second term.
The solid lines are the real part of the full result and the shaded regions plus/minus  its modulus, for three sizes of the environment; the dashed lines are the real part of the Born result, with $F^{(1)}_w$ computed with the Fresnel result, Eq.~\eqref{eq:F1_radial}.
The two agree closely in all panels: at $M_h/M=0.1$ the first Born term describes the oscillating part well, and what it misses is mainly the higher orders of the delay of the primary image, which we have divided out.

The plot has two main features: the period and the amplitude of the oscillations. 
First, the period of oscillation is the same for all the colored lines in the middle- and right-panels: it is the same for all the environments. This is because it is mainly set by $B_w(y)$ as per Eq.~\eqref{eq:F1_two_image_halo}, i.e. relative time delay between the two images of the point lens. The different panels are for different values of $y$, which set the period, $\Delta w=2\pi/T(y)$, as reported in Table~\ref{tab:haloPeriods}. Note that the period is constant in $w$, so that on the logarithmic axis of the figure the oscillations appear closer together at larger $w$. 

Second, the amplitude of the oscillations grows the more differently the two images see the environment. The halo mass inside the path of an image acts as part of the central lens, while the mass outside it is missing with respect to the point lens of mass $M$; what matters is therefore how much of the halo lies between the two paths. In the right panel the two images cross the lens plane at $5.2\RE$ and $0.2\RE$.
For the darkest line, $a_0=0.1\RE$, the halo is smaller than both image positions: most of its mass lies inside both paths, both images see nearly the point lens of mass $M$, and the deviation is small.
For the intermediate line, $a_0=\RE$, a large part of the halo lies between the two paths: the secondary image crosses the core of the halo, while the primary passes mostly outside it\footnote{$95\%$ and $24\%$ of the mass of the halo lie outside the two paths: by Eq.~\eqref{eq:dPhiproj}, the fraction of the mass of the halo outside the cylinder through $x$ is $(M/M_h)\,x\,d\delta\Phi_{\rm halo}/dx$, which we evaluate with Eq.~\eqref{eq:deltaPhi_halo} at $|x_-|=0.19$ and $x_+=5.19$.}. The two images see the environment very differently, and the oscillations are larger.
For the lightest line, $a_0=10\RE$, both paths lie well inside the halo: both images see the black hole alone, of mass $M-M_h$, instead of the point lens of mass $M$. Their difference no longer depends on $a_0$, Eq.~\eqref{eq:F1_two_image_halo_inside}, and the amplitude stops growing with the size of the halo.
Comparing the middle and right panels, the two images are farther apart at $y=5$ than at $y=1.5$, about $5.4\RE$ against $2.5\RE$, so more of the halo lies between them. The oscillations are nevertheless smaller at $y=5$, because the secondary image is much weaker, $|B_w(y)|\simeq1/y^2$ for $y\gg1$, and the interference between the two images is fainter.

Eq.~\eqref{eq:F1_two_image_halo} holds when $wy^2\gg1$ and $y^2\gg w$. Table~\ref{tab:haloPeriods} also reports the range of $wy^2$ at the value of $y$ of each panel, for $0.1\leq w\leq4$, the range of the horizontal axis: $wy^2<1$ in the left panel, $0.23<wy^2<9$ in the middle one, and $wy^2>2.5$ in the right one.
Only in the right panel do the approximations leading to Eq.~\eqref{eq:F1_two_image_halo} hold over the whole figure.
There the period of the oscillations agrees with $2\pi/T(y)=0.375$ to $2\%$: successive maxima of the real part are $0.36$--$0.38$ apart, for all three sizes of the halo.
In the middle panel the two images are only marginally separated, and $y^2\gg w$ fails at the larger $w$: the period is still close to the predicted one, $1.86$--$1.89$ against $1.93$, but the envelope is not smooth, because of wave effects not included in Eq.~\eqref{eq:F1_two_image_halo}.
In the left panel $wy^2<1$ everywhere, and the two images are not separated.
There $F^{(1)}_w/F^{(0)}_w$ is the phase $\ii w\,\delta\Phi_{\rm halo}(x)$ averaged with the weight $e^{\ii w\Phi(\bm x,\bm y)}$ over all transverse positions $\bm x$ (Sec.~\ref{subsec:born}).
This weight selects a region of size $\rF=\RE/\sqrt w\geq \RE/2$ around the line of sight, which here contains the lens and both image positions, so that the phase is not evaluated at any single image.
The plotted quantity then grows smoothly with $w$ and with $a_0$, without oscillations.

\subsection{Dark-matter spike}
\label{subsec:spike}

We now turn from an extended Hernquist halo to a more localized concentration of dark matter around a black hole.
The essential new feature is that a spike has both an inner depletion radius and a finite outer boundary.
These scales determine which of the point-lens images can acquire an extra phase, and when diffraction can probe material that the direct path misses.
See Fig.~\ref{fig:spike_geom}.

Consider a black hole of mass $M_{\rm BH}$ surrounded by a spherical spike of mass $M_{\rm sp}$, with total mass $M=M_{\rm BH}+M_{\rm sp}$.
Following the idealized model motivated by Ref.~\cite{Gondolo:1999ef}, we adopt the density
\be
\rho_{\rm sp}(R)=\rho_0\lp\frac{R}{R_{\rm sp}}\rp^{-\gamma}\Theta(R-R_{\rm in})\,\Theta(R_{\rm sp}-R),
\label{eq:rho_spike}
\ee
with $\gamma<3$.
The inner radius $R_{\rm in}$ represents a region where dark matter is depleted, for example by capture near the black hole.
The outer scale $R_{\rm sp}$ marks the edge of the component that we explicitly model.
We set the density to zero beyond that edge; a larger host halo could be added subsequently, but is not part of the present calculation for simplicity.
This sharp truncation makes the extra potential vanish outside $R_{\rm sp}$, an important distinction from the halo.
The mass of the spike is
\begin{align}
M_{\rm sp}={}&\int_{R_{\rm in}}^{R_{\rm sp}}\dd R\,4\pi R^2\rho_{\rm sp}(R) \nonumber \\
={}&\frac{4\pi\rho_0R_{\rm sp}^3}{3-\gamma}\llp1-\lp\frac{R_{\rm in}}{R_{\rm sp}}\rp^{3-\gamma}\rrp,
\label{eq:M_spike}
\end{align}
which fixes $\rho_0$ once $M_{\rm sp}$, $R_{\rm in}$, $R_{\rm sp}$ and $\gamma$ are specified.
We use the benchmark $\gamma=7/3$, the slope of a spike grown adiabatically from an NFW cusp~\cite{Gondolo:1999ef,Ullio:2001fb}.

Table~\ref{tab:spike_sizes} gives indicative sizes of the spike.
For a spike formed by the adiabatic growth of the black hole, $R_{\rm sp}$ is about $0.2$ times the radius of influence of the black hole, $GM_{\rm BH}$ divided by the square of the velocity dispersion of the surrounding stars~\cite{Gondolo:1999ef,Bertone:2005xz}.
Around a massive black hole, with the velocity dispersion given by the relation between the mass of the black hole and the velocity dispersion of its host~\cite{Kormendy:2013dxa}, this gives $R_{\rm sp}\simeq0.3$--$1\,$pc and $L\simeq0.02$, nearly independently of the mass of the black hole.
Around an intermediate-mass black hole the spike can be larger in units of the Einstein radius: for the benchmark spike of Ref.~\cite{Kavanagh:2020cfn}, with $\gamma=7/3$ and a density of $226\,M_\odot/{\rm pc}^3$ at $R_{\rm sp}$, a black hole of $10^3M_\odot$ has $R_{\rm sp}=0.54\,$pc, which gives $L\simeq1.2$, and a spike of about $680\,M_\odot$ within $R_{\rm sp}$, i.e.\ $m\simeq0.4$; with the Einstein radius of the total mass, $L\simeq0.96$.

\begin{table}
\centering
\small
\begin{tabular}{l c c c c}
\toprule
Black hole & $M_{\rm BH}/M_\odot$ & $R_{\rm sp}$ & $\RE$ & $L$ \\
\midrule
Massive & $10^6$ & $0.29\,$pc & $14\,$pc & $0.021$ \\
Massive & $10^7$ & $1.0\,$pc & $44\,$pc & $0.024$ \\
Intermediate-mass & $10^3$ & $0.54\,$pc & $0.44\,$pc & $1.2$ \\
\bottomrule
\end{tabular}
\caption{Indicative sizes of the spike, with the Einstein radius, Eq.~\eqref{eq:einstein_radius}, at $\reff=1\,$Gpc for the mass of the black hole, and $L=R_{\rm sp}/\RE$. For massive black holes $R_{\rm sp}$ is $0.2$ times the radius of influence~\cite{Gondolo:1999ef,Bertone:2005xz}, with the velocity dispersion of Ref.~\cite{Kormendy:2013dxa}; for the intermediate-mass black hole it is the benchmark spike of Ref.~\cite{Kavanagh:2020cfn}. The first two cases correspond to the LISA lenses of Table~\ref{tab:sources}, the third to the ET lenses.}
\label{tab:spike_sizes}
\end{table}

The spike is a weak, non-relativistic source, and at first order in $G$ its extra potential follows from Eq.~\eqref{eq:dUgeneral}. Outside the spike the enclosed mass is the total mass $M$, and the extra potential vanishes: an observer outside the outer boundary sees the Newtonian field of the same total mass as the point lens. At this order the areal and isotropic radii coincide (see Appendix~\ref{app:isotropic}), and we write $r_{\rm in}$ and $r_{\rm sp}$ for the two radii of the spike.

With the density of Eq.~\eqref{eq:rho_spike}, for $\gamma\neq2$, the integral of Eq.~\eqref{eq:dUgeneral} can be done in each region, and using Eq.~\eqref{eq:M_spike} we find
\be
\delta U_{\rm sp}(r)=\begin{cases}\delta U^{(1)}_{\rm sp}(r), & r<r_{\rm in}, \\ \delta U^{(2)}_{\rm sp}(r), & r_{\rm in}<r<r_{\rm sp}, \\ 0, & r>r_{\rm sp},\end{cases}
\label{eq:deltaU_spike}
\ee
with
\begin{align}
	\delta U^{(1)}_{\rm sp}={}&\frac{GM_{\rm sp}}{r} \llp 1 - \frac{r}{r_{\rm sp}} \frac{3-\gamma}{2-\gamma}\,\frac{1-(r_{\rm in}/r_{\rm sp})^{2-\gamma}}{1-(r_{\rm in}/r_{\rm sp})^{3-\gamma}} \rrp\,,
    \nonumber \\
 \delta U^{(2)}_{\rm sp}={}&\frac{GM_{\rm sp}}{r}\,\frac{\Bigl[1-\frac{3-\gamma}{2-\gamma}\,\frac{r}{r_{\rm sp}}+\frac{1}{2-\gamma}\Bigl(\frac{r}{r_{\rm sp}}\Bigr)^{3-\gamma}\Bigr] }{1-(r_{\rm in}/r_{\rm sp})^{3-\gamma}}.
\label{eq:deltaU_spike_regions}
\end{align}
Three distinct regions are clearly distinguishable.
Inside the cavity, $\delta U_{\rm sp}=GM_{\rm sp}/r+\mathrm{constant}$: the first term undoes the spike mass concentrated at the centre of the point lens, while the constant records the potential of shells outside the path.
Within the matter distribution the correction contains the additional power $r^{2-\gamma}$, i.e.\ $r^{-1/3}$ for $\gamma=7/3$.
Outside the spike the correction vanishes exactly, at the order used here.
Hence a primary image whose path remains outside $r_{\rm sp}$ has no extra phase from this component, although the complete wave can still carry a scattered or diffracted correction.

Figure~\ref{fig:spike_geom} illustrates the cavity and the compact support of the perturbation.
The right panel shows $r\,\delta U_{\rm sp}/(GM_{\rm sp})$ for an illustrative choice of parameters: it tends to unity deep inside, decreases across the spike, and vanishes smoothly at its outer edge.
The cavity is enlarged in the drawing to make its geometry visible; the numerical results below use the much smaller ratio $r_{\rm in}/r_{\rm sp}=10^{-3}$.

\subsubsection{Extra phase and the diffraction integral}
\label{subsec:spike_phase}

The extra phase of the spike, Eq.~\eqref{eq:deltaPhi}, is the integral of its potential along the straight line at transverse distance $\zeta=\RE x$ from the lens,
\begin{align}
\delta\Phi_{\rm sp}(x)={}&-\frac{1}{2GM}\int_{-\infty}^{\infty}\dd\ell\,\delta U_{\rm sp}\Bigl(\sqrt{\zeta^2+\ell^2}\Bigr)\nn\\
={}&-\frac{1}{GM}\int_0^{\infty}\dd\ell\,\delta U_{\rm sp}\Bigl(\sqrt{\zeta^2+\ell^2}\Bigr),
\label{eq:deltaPhi_spike_def}
\end{align}
where we used that the integrand is even in $\ell$.
Since $\delta U_{\rm sp}$ is piecewise in $r$, Eq.~\eqref{eq:deltaU_spike}, the integral splits into the intervals of $\ell$ in which the line lies in each region.
Along the line the radius is $r=\sqrt{\zeta^2+\ell^2}\geq\zeta$, so the line reaches the spike only if $\zeta<r_{\rm sp}$, and the cavity only if $\zeta<r_{\rm in}$.
It enters them at $|\ell|=\ell_{\rm sp}$ and $|\ell|=\ell_{\rm in}$, respectively, with
\be
\ell_{\rm in}\equiv\sqrt{r_{\rm in}^2-\zeta^2},\qquad
\ell_{\rm sp}\equiv\sqrt{r_{\rm sp}^2-\zeta^2}.
\label{eq:ell_in_sp}
\ee
For $\zeta<r_{\rm in}$ the half-line $\ell>0$ first crosses the cavity, $0<\ell<\ell_{\rm in}$, and then the spike, $\ell_{\rm in}<\ell<\ell_{\rm sp}$; for $r_{\rm in}<\zeta<r_{\rm sp}$ it crosses only the spike, $0<\ell<\ell_{\rm sp}$; for $\zeta>r_{\rm sp}$ it never enters the spike, and the phase vanishes.
We find
\begin{equation}
\delta\Phi_{\rm sp}=-\frac{M_{\rm sp}}{M}
\begin{cases}
\Lambda^{(1)}_{\ell_{\rm in}}(\zeta)+\Lambda^{(2)}_{\ell_{\rm sp}}(\zeta)-\Lambda^{(2)}_{\ell_{\rm in}}(\zeta), & \zeta<r_{\rm in},\\
\Lambda^{(2)}_{\ell_{\rm sp}}(\zeta), & \mathllap{r_{\rm in}<{}}\zeta<r_{\rm sp},\\
0, & \zeta>r_{\rm sp}.
\end{cases}
\label{eq:deltaPhi_spike}
\end{equation}
with\footnote{
These functions are defined as
\be
\Lambda^{(i)}_\ell(\zeta)\equiv\frac{1}{GM_{\rm sp}}\int_0^\ell\dd\ell'\,\delta U^{(i)}_{\rm sp}\Bigl(\sqrt{\zeta^2+\ell'^2}\Bigr),\quad i=1,2,
\label{eq:Lambda_def}
\ee
where the spike potentials are in Eq.~\eqref{eq:deltaU_spike_regions}. 
}
\begin{align}
    \Lambda^{(1)}_\ell(\zeta)={}& \ln \lp \frac{\ell}{\zeta} + \sqrt{1 + \frac{\ell^2}{\zeta^2}} \rp + \nn \\
    &-\frac{3-\gamma}{2-\gamma}\,\frac{\ell}{r_{\rm sp}} \frac{1-(r_{\rm in}/r_{\rm sp})^{2-\gamma}}{1-(r_{\rm in}/r_{\rm sp})^{3-\gamma}}, \nn \\ \nn \\
    \Lambda^{(2)}_\ell(\zeta)={}&\frac{1}{1-(r_{\rm in}/r_{\rm sp})^{3-\gamma}}\Bigl[ \ln \lp \frac{\ell}{\zeta} + \sqrt{1 + \frac{\ell^2}{\zeta^2}} \rp \nn \\
&-\frac{3-\gamma}{2-\gamma}\,\frac{\ell}{r_{\rm sp}}+\frac{1}{2-\gamma}\,\frac{\ell}{r_{\rm sp}}\Bigl(\frac{\zeta}{r_{\rm sp}}\Bigr)^{2-\gamma} \nn \\
&\times{}_2F_1\Bigl(\frac12,\frac\gamma2-1;\frac32;-\frac{\ell^2}{\zeta^2}\Bigr)\Bigr]\,,
\label{eq:Lambda_spike}
\end{align}
where it is understood that $ \ell = \ell (\zeta)$.
The logarithm comes from the $1/r$ part of the potential of Eq.~\eqref{eq:deltaU_spike_regions}, while the linear and hypergeometric terms integrate the constant and $r^{2-\gamma}$ contributions.
As for the halo, the log is the Shapiro phase of the mass that the point lens places at the centre, but that lies outside the path, now accumulated up to $r_{\rm sp}$.
The phase is a continuous function of the transverse position, also at the inner and outer edges.
Its vanishing for $\zeta>r_{\rm sp}$ is an immediate consequence of the compact support of the perturbation, not of a geometric-optics approximation.
It enters the diffraction integral, Eq.~\eqref{eq:F}; since $\delta\Phi_{\rm sp}=0$ for $\zeta>r_{\rm sp}$, the difference from the point lens, $F_w-F^{(0)}_w$, is an integral over the disc $x<r_{\rm sp}/\RE$ only.
Deep inside the spike, for $r_{\rm in}\ll\zeta\ll r_{\rm sp}$, Eq.~\eqref{eq:Lambda_spike} gives
\begin{equation}
\delta\Phi_{\rm sp}(\zeta)\simeq-\frac{M_{\rm sp}}{M}\left[\ln\frac{2r_{\rm sp}}{\zeta}-\frac{4-\gamma}{3-\gamma}\right],
\label{eq:dPhi_spike_inside}
\end{equation}
with corrections of order $(\zeta/r_{\rm sp})^{3-\gamma}$. As for the halo, Eq.~\eqref{eq:deltaPhi_halo_limits}, the phase is the logarithm of the size of the environment; the constant, which vanishes for the halo, is the only trace of the profile.

\begin{figure}[t]
 \centering
 \includegraphics[width=\columnwidth]{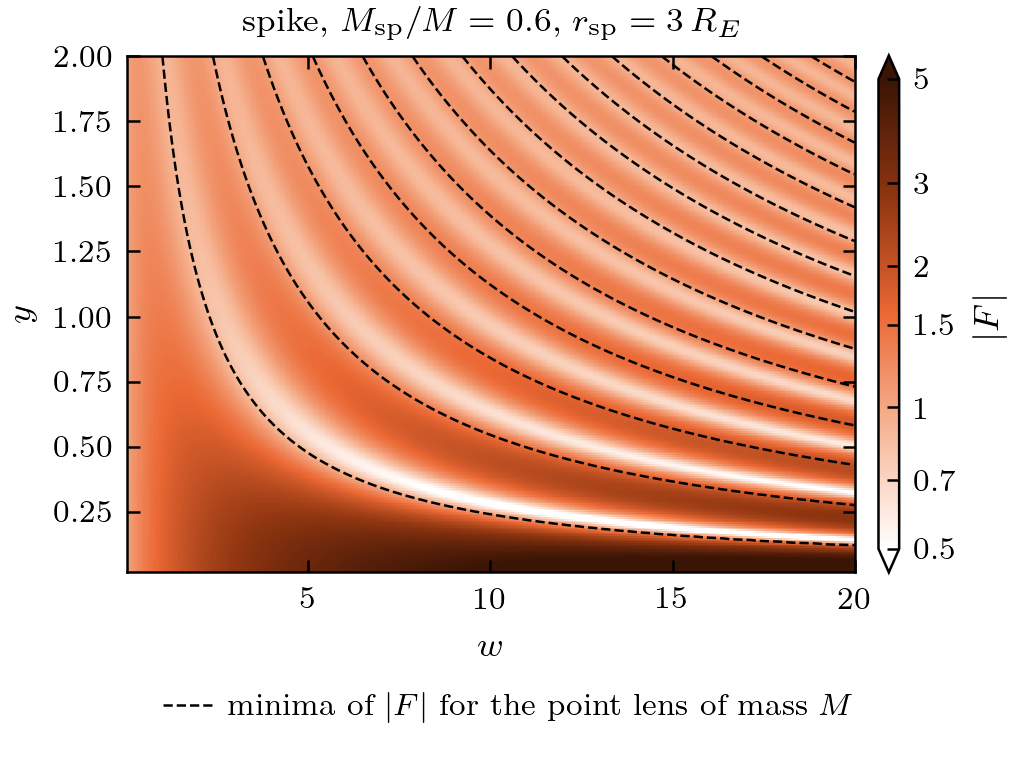}
 \caption{Same as Fig.~\ref{fig:diffraction_halo} for a black hole with a spike, $M_{\rm sp}/M=0.6$, $r_{\rm sp}=3\RE$, $\gamma=7/3$ and $r_{\rm in}=10^{-3}r_{\rm sp}$.}
 \label{fig:diffraction_spike}
\end{figure}

Figure~\ref{fig:diffraction_spike} shows the modulus of the amplification factor of a black hole with a spike, computed with the full diffraction integral, Eq.~\eqref{eq:F}, for the same mass fraction and size as the halo of Fig.~\ref{fig:diffraction_halo}, $M_{\rm sp}/M=0.6$ and $r_{\rm sp}=3\RE$, as a function of $w$ and $y$.
As for the halo, the dashed lines mark the dark fringes of the point lens of the same total mass.
The spike also moves the fringes to higher $w$, but less than the halo: at $y=1$, the first fringe moves from $w=2.28$ to $2.65$, against $3.21$ for the halo, and the fourth from $11.34$ to $13.14$, against $16.27$.

\subsubsection{Fraunhofer limit}
\label{subsec:spike_fraunhofer}

Because $\delta U_{\rm sp}$ has compact support, it is convenient to write the Fraunhofer transform of Eq.~\eqref{eq:I_fraunhofer} as a radial integral over the potential itself (Appendix~\ref{app:fraun}).
Since the potential of Eq.~\eqref{eq:deltaU_spike_regions} is a sum of powers of $r$ in each region, the transform reduces to the functions

\begin{align}
    \mathcal Q_m(v)\equiv{}&\frac{v^{m+2-\ii w}}{(m+2-\ii w)\,\Gamma(2-\ii w)} \nn \\
    &\times{}_2F_3\Bigl(\begin{matrix}1-\frac{\ii w}{2},\,\frac{m+2-\ii w}{2} \\[0.5ex] 1,\,\frac{3-\ii w}{2},\,\frac{m+4-\ii w}{2}\end{matrix};-\frac{v^2}{4}\Bigr),
    \label{eq:Q_m}
\end{align}
evaluated at $v=kr_{\rm in}$ and $v=kr_{\rm sp}$, with $m=0$ for the $1/r$ terms, $m=1$ for the constant terms, and $m=3-\gamma$ for the $r^{2-\gamma}$ term.
With $[\mathcal Q_m]\equiv\mathcal Q_m(kr_{\rm sp})-\mathcal Q_m(kr_{\rm in})$, the change of the secondary image, Eq.~\eqref{eq:R}, is

\begin{align}
{\cal R}^{\rm sp}_w={}&-\frac{M_{\rm sp}}{M}\,\Gamma\Bigl(1+\frac{\ii w}{2}\Bigr)\Gamma\Bigl(1-\frac{\ii w}{2}\Bigr)\Bigl\{\mathcal Q_0(kr_{\rm in})\nn\\
&-\frac{3-\gamma}{2-\gamma}\,\frac{\mathcal Q_1(kr_{\rm in})}{kr_{\rm sp}}\,\frac{1-(r_{\rm in}/r_{\rm sp})^{2-\gamma}}{1-(r_{\rm in}/r_{\rm sp})^{3-\gamma}}\nn \\
&+\frac{1}{1-(r_{\rm in}/r_{\rm sp})^{3-\gamma}}\Bigl[[\mathcal Q_0]-\frac{3-\gamma}{2-\gamma}\,\frac{[\mathcal Q_1]}{kr_{\rm sp}}\nn\\
&+\frac{1}{2-\gamma}\,\frac{[\mathcal Q_{3-\gamma}]}{(kr_{\rm sp})^{3-\gamma}}\Bigr]\Bigr\}.
\label{eq:R_spike}
\end{align}
Equation~\eqref{eq:R_spike} makes the dependence on both edges of the spike explicit.
After extracting $M_{\rm sp}/M$, ${\cal R}^{\rm sp}_w$ depends on $w$, $\gamma$, the ratio $r_{\rm in}/r_{\rm sp}$ and the resolution parameter $kr_{\rm sp}=wy\,r_{\rm sp}/\RE$.
When the point-lens delay is switched off, $w\to0$, it reduces to the ordinary free-wave Born Fourier transform of the potential.

\begin{figure}
\centering
\includegraphics[width=\columnwidth]{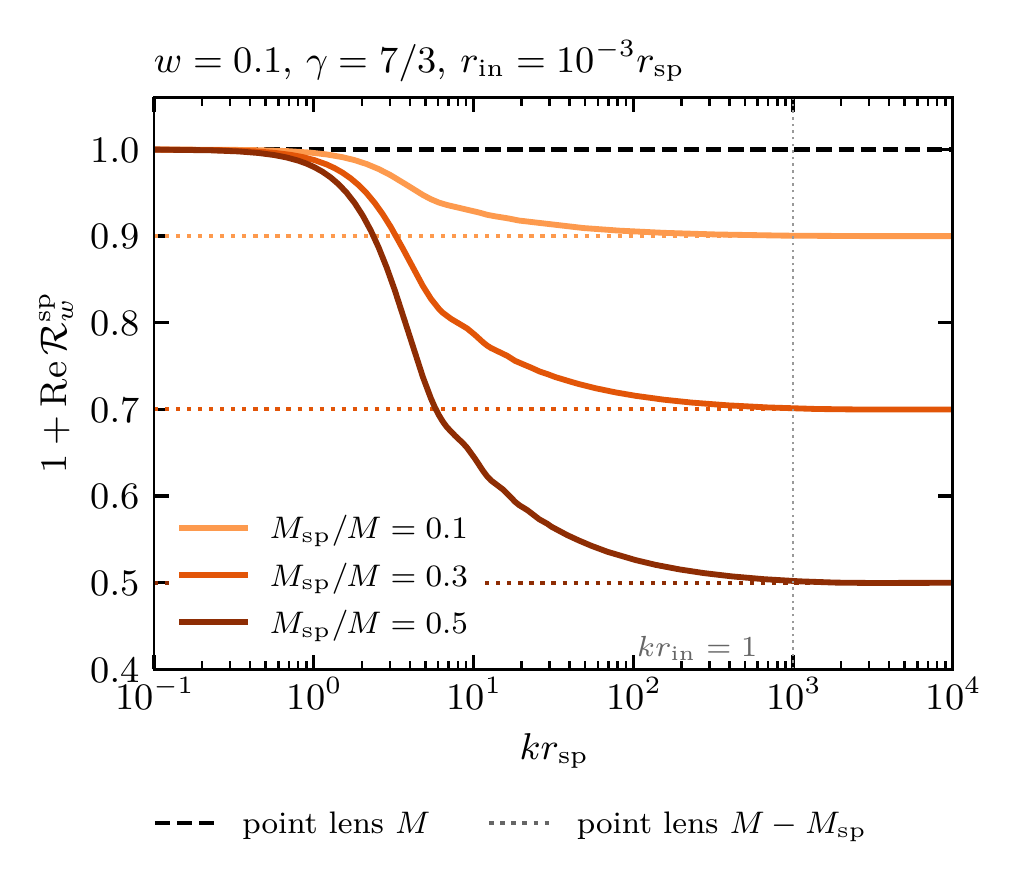}
\caption{Amplitude of the secondary image of a black hole with a spike, $1+{\rm Re}\,{\cal R}^{\rm sp}_w$, relative to the secondary image $B_w(y)$ of the point lens of mass $M$, Eq.~\eqref{eq:B}, as a function of $kr_{\rm sp}$, at $w=0.1$, for $M_{\rm sp}/M=0.1$, $0.3$ and $0.5$, $\gamma=7/3$ and $r_{\rm in}=10^{-3}r_{\rm sp}$, from Eq.~\eqref{eq:R_spike}. The dashed line is the point lens of mass $M$, and the dotted lines the point lenses of mass $M-M_{\rm sp}$, at $1-M_{\rm sp}/M$. The vertical dotted line marks $kr_{\rm in}=1$.}
\label{fig:spikeR}
\end{figure}

Figure~\ref{fig:spikeR} illustrates the crossover between unresolved and resolved matter, using $\gamma=7/3$ and $r_{\rm in}/r_{\rm sp}=10^{-3}$.
For $kr_{\rm sp}\ll1$, the scattered wave cannot resolve the spike, and its response approaches that of a point lens with mass $M$; because the perturbation is compactly supported, the leading effect begins at order $(kr_{\rm sp})^2$.
In the opposite regime, $kr_{\rm sp}\gg1$, the wave probes the reduced central mass and the fractional amplitude approaches $1-M_{\rm sp}/M$, as for a point lens of mass $M-M_{\rm sp}$.
This transition is somewhat slower than for the halo.
For $\gamma=7/3$ the enclosed spike mass grows as $r^{2/3}$, so there is appreciable matter over a broad range inside the outer radius.
The numerical result approaches the inner-mass amplitude to within $5\%$ at $kr_{\rm sp}\simeq100$ and $0.5\%$ at $kr_{\rm sp}\simeq10^3$.
Resolving the inner cavity begins around $kr_{\rm in}\sim1$, although this has little effect on the plotted amplitude because the cavity itself contains no matter.

\paragraph{The logarithm of the size of the spike.}
For $kr_{\rm sp}\gg\max(1,w)$ and $r_{\rm in}\ll r_{\rm sp}$, Eq.~\eqref{eq:R_spike} takes the same form as Eq.~\eqref{eq:R_halo_resolved} for the halo,

\begin{eqnarray}
&&
{\cal R}^{\rm sp}_w(y) \simeq \nonumber\\
&&
-\frac{M_{\rm sp}}{M}\Bigl\{1+\ii w\Bigl[\ln(kr_{\rm sp})-{\rm Re}\,\psi\Bigl(1+\frac{\ii w}{2}\Bigr)-\frac{4-\gamma}{3-\gamma}\Bigr]\Bigr\},
 \nonumber\\
\label{eq:R_spike_resolved}
\end{eqnarray}
with the same constant as the extra phase, Eq.~\eqref{eq:dPhi_spike_inside}. The amplitude of the secondary image is that of a point lens of mass $M-M_{\rm sp}$, and its phase contains the logarithm of the size of the spike, with the same coefficient $-w\,M_{\rm sp}/M$ as for the halo: in both cases it is the Shapiro phase of the mass missing from the centre. The logarithm comes from the $1/r$ part of $\delta U_{\rm sp}$, present both in the cavity and in the spike, through ${\cal Q}_0(v)\simeq(2\ii/\pi)\sinh(\pi w/2)\ln v$ for $v\gg1$. Individually, the functions ${\cal Q}_m$ also contain terms that oscillate in $v$ and are not small; they cancel in the combination of Eq.~\eqref{eq:R_spike} because $\delta U_{\rm sp}$ and its first derivative are continuous at $r_{\rm in}$ and $r_{\rm sp}$. As for the halo, the linearized phase must not be extrapolated once its magnitude becomes of order unity.

\subsubsection{Two-image limit}
\label{subsec:spike_two_image}

For $wy^2\gg1$ and $y^2\gg w$, Eq.~\eqref{eq:F1_two_image} with $\delta\Phi^+=\delta\Phi_{\rm sp}(x_+)$ and ${\cal R}^{\rm sp}_w$ of Eq.~\eqref{eq:R_spike} gives
\begin{align}
\frac{F^{(1)}_w(y)}{F^{(0)}_w(y)}\simeq{}&\ii w\,\delta\Phi^+_{\rm sp}
+\frac{B_w(y)\bigl[{\cal R}^{\rm sp}_w(y)-\ii w\,\delta\Phi^+_{\rm sp}\bigr]}{F^{(0)}_w(y)},
\label{eq:F1_two_image_spike}
\end{align}
at $kr_{\rm sp}=wy\,r_{\rm sp}/\RE$ and $kr_{\rm in}=wy\,r_{\rm in}/\RE$.
As for the halo, the first term is the delay of the primary image due to the
environment; measuring arrival times from the primary image of the black hole with
its spike, rather than from that of the point lens, absorbs it into the arrival time
of the whole signal.  
The second oscillates like $B_w(y)$, with the period $2\pi/T(y)$ of Table~\ref{tab:haloPeriods}, which does not depend on the environment, and an amplitude set by the difference of the corrections to the two images.

What is specific to the spike is its edge: $\delta\Phi_{\rm sp}$ vanishes for $\zeta>r_{\rm sp}$, Eq.~\eqref{eq:deltaPhi_spike}, so that an image whose path passes outside the spike is not delayed.
If $\RE x_+>r_{\rm sp}$, $\delta\Phi^+_{\rm sp}=0$ and only the change of the secondary image is left.
If $r_{\rm in}<\RE x_+<r_{\rm sp}$, the primary image crosses the spike, and from Eq.~\eqref{eq:deltaPhi_spike}
\be
\ii w\,\delta\Phi^+_{\rm sp}
=-\ii w\frac{M_{\rm sp}}{M}\,\Lambda^{(2)}
\Bigl(\sqrt{r_{\rm sp}^2-\RE^2x_+^2},\,\RE x_+\Bigr).
\label{eq:deltaPhi_spike_primary}
\ee
The phase goes to zero continuously at the edge, as $(r_{\rm sp}-\RE x_+)^{5/2}$, so that the edge does not add a contribution of its own.
Since $x_+>1$, the primary image crosses the cavity only if $r_{\rm in}>\RE$, which we do not consider.

When both images pass well inside the spike, $\RE x_+\ll r_{\rm sp}$, the logarithms of its size in the two images cancel in their difference, together with the constant $-(4-\gamma)/(3-\gamma)$ of Eqs.~\eqref{eq:dPhi_spike_inside} and~\eqref{eq:R_spike_resolved}, and the bracket of Eq.~\eqref{eq:F1_two_image_spike} reduces to that of Eq.~\eqref{eq:F1_two_image_halo_inside}. The approach to this limit is slow: the corrections scale as $(\RE x_+/r_{\rm sp})^{3-\gamma}=(\RE x_+/r_{\rm sp})^{2/3}$, and they still shift the phase by about $0.1\,w\,M_{\rm sp}/M$ at $\RE x_+=0.01\,r_{\rm sp}$. A spike whose size is comparable to the separation of the images is far from this regime, and it is seen differently by the two images.

\begin{figure*}
\centering
\includegraphics[width=\textwidth]{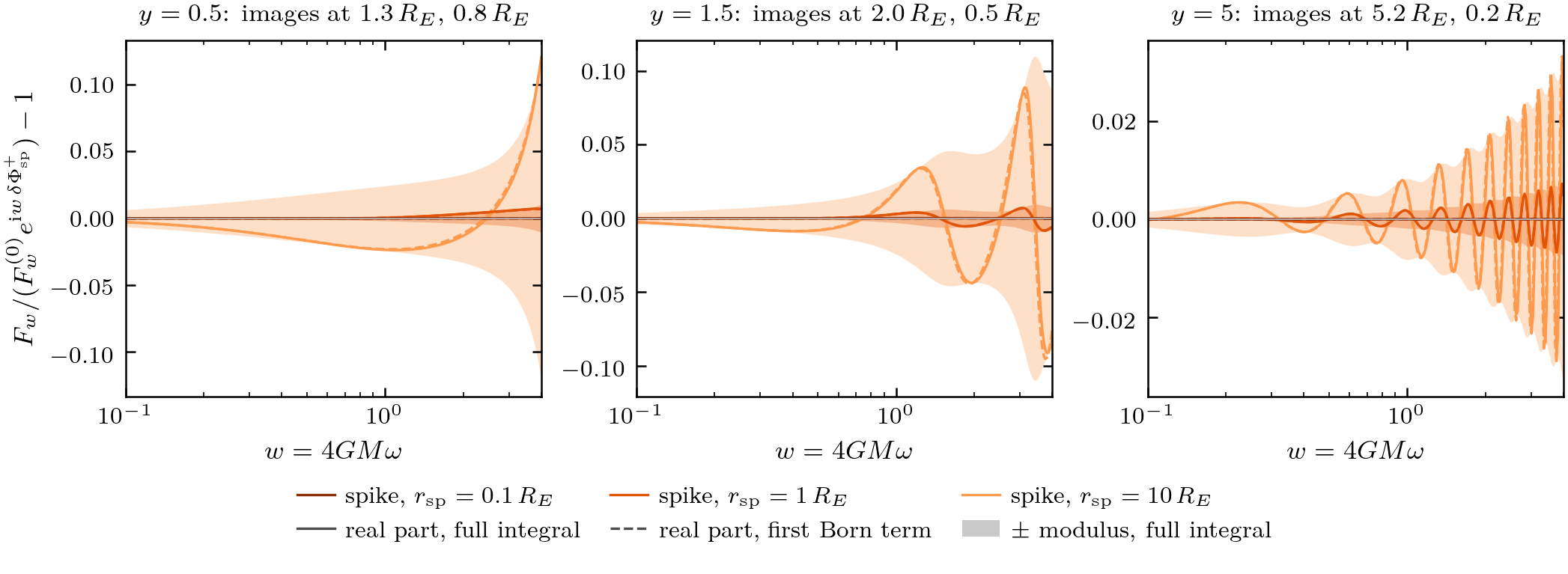}
\caption{Same as Fig.~\ref{fig:haloImages} for a black hole with a spike, $F_w/(F^{(0)}_w e^{\ii w\,\delta\Phi^+_{\rm sp}})-1$, for $M_{\rm sp}/M=0.1$, $\gamma=7/3$, $r_{\rm in}=10^{-3}r_{\rm sp}$ and $r_{\rm sp}=0.1$, $1$ and $10\,\RE$ (dark to light orange). Solid lines and shaded regions: full diffraction integral, Eq.~\eqref{eq:F}; dashed lines: first-order expansion, $F^{(1)}_w/F^{(0)}_w-\ii w\,\delta\Phi^+_{\rm sp}$, Eq.~\eqref{eq:F1_two_image_spike}.
}
\label{fig:spikeImages}
\end{figure*}

Figure~\ref{fig:spikeImages} shows the same combination for the spike, $F_w/(F^{(0)}_w e^{\ii w\,\delta\Phi^+_{\rm sp}})-1$, computed with the full diffraction integral, for the same values of $y$ as Fig.~\ref{fig:haloImages}.
In the Born approximation it is $F^{(1)}_w/F^{(0)}_w-\ii w\,\delta\Phi^+_{\rm sp}$, the oscillating part of the two-image formula, Eq.~\eqref{eq:F1_two_image_spike}, shown with dashed lines; the full and the Born results agree closely.
As for the halo, only in the right panel does Eq.~\eqref{eq:F1_two_image_spike} hold over the whole range of $w$, and there the period of the oscillations is $2\pi/T(5)=0.375$ for all three sizes of the spike, the same as for the halo: for $wy^2\gg1$ the period is set by $B_w(y)$, which does not depend on the environment but only on the point lens. The left and middle panels are discussed in Sec.~\ref{subsec:halo_two_image}.
The amplitude of the oscillations depends on how differently the two images see  the spike.
In the right panel the images cross the lens plane at $5.2\RE$ and $0.2\RE$.
For $r_{\rm sp}=0.1\RE$ both pass outside the spike: neither is delayed, only the diffracted part of the change of the secondary image is left, and the oscillations are below $10^{-4}$.
For $r_{\rm sp}=\RE$ only the secondary image passes inside: $\delta\Phi^+_{\rm sp}=0$, and the amplitude is $|B_w(y)|$ times the change of the secondary image alone, about $7\times10^{-3}$ at $w=4$.
For $r_{\rm sp}=10\RE$ both pass inside, the secondary image deeper than the primary, and the amplitude reaches $3\times10^{-2}$ at $w=4$.

\subsection{Summary}

We have characterized the lensing signal of a dark matter halo and a spike. From the two image approximate results, three behaviors are going to be important to the analysis of the next Sec.~\ref{sec:fisher}. First, the change of the primary image is a pure delay, absorbed by the arrival time; only the difference between the two images is observable. This difference oscillates in frequency with the period $2\pi/T(y)$ set by the scattered component $B_w(y)$, i.e.\ by the time delay between the two images of the point lens, independently of the environment, as Figs.~\ref{fig:haloImages} and~\ref{fig:spikeImages} show. Second, the change of the secondary image is controlled by the resolution of the scattered wave, $kL_{\rm env}$, with $L_{\rm env}=a_0$ or $r_{\rm sp}$. For $kL_{\rm env}\ll1$ the secondary image is that of the point lens of mass $M$, for $kL_{\rm env}\gg1$ that of the black hole alone, of mass $M-M_{\rm env}$. In the resolved regime both images acquire a logarithm of the size of the environment, with the common coefficient $-w\,M_{\rm env}/M$ and a constant that depends on the profile, $0$ for the halo and $-(4-\gamma)/(3-\gamma)$ for the spike, Eqs.~\eqref{eq:deltaPhi_halo_limits}, \eqref{eq:R_halo_resolved}, \eqref{eq:dPhi_spike_inside} and~\eqref{eq:R_spike_resolved}. When both images lie inside the environment, logarithms and constants cancel in their difference, and the first-order signal is that of a point lens of the black-hole mass at every frequency, Eqs.~\eqref{eq:F1_two_image_halo_inside} and~\eqref{eq:F1_two_image_spike}. Third, we stress that what a point lens cannot reproduce is the frequency dependence of the secondary image across the transition $kL_{\rm env}\sim1$: since $|B_w(y)|=1/y^2$ at every frequency, a point lens of different mass and position changes the amplitude of the secondary image by a constant factor, while the environment changes it by a fraction that varies from $0$ to $-M_{\rm env}/M$. 

\section{Can the environment be detected?}
\label{sec:fisher}
We now ask whether the environment leaves a measurable imprint on a lensed signal observed by LISA or by the Einstein Telescope (ET).
We compute the signal with the full diffraction integral, Eq.~\eqref{eq:F}, which holds at all orders in the mass of the environment, and we use the two-image limit of the first Born term, Eq.~\eqref{eq:F1_two_image} of Sec.~\ref{subsec:born_two_image}, to interpret the results.
In general the absolute magnification and arrival time of the signal are not known, since the distance, the coalescence time and the phase of the binary source are not.
Thus, we include parameters that describe these uncertainties, and show the constraints on the environment parameters with and without including them.
We proceed as follows:
\begin{enumerate}[label=(\roman*),leftmargin=*,itemsep=0pt]
	\item We define the signal and its parameters, and compute the corresponding Fisher matrix (Secs.~\ref{sec:signalModel} and~\ref{sec:fisherForecast}).
	\item We develop Fisher forecasts to provide constraints on the two environmental parameters (the mass fraction $m$ and the size $L$
    of Eq.~\eqref{eq:mL}) -- 
    both when all the other parameters are free to vary, and when they are fixed. The
latter is an idealized case: it assumes that the lens and the absolute amplitude,
phase and arrival time of the signal are all known (Sec.~\ref{sec:fisherForecast}).
	\item With the point lens known, we show that there is a degeneracy, and that the data measure the combination $mL^p$ defined in Sec.~\ref{sec:fisherForecast}. With all parameters free, this combination is measured mostly for heavy environments, $m\gtrsim0.1$, and best for a spike of about the Einstein radius, and the information comes from the wave-optics regime (Sec.~\ref{sec:fisherErrors}, Figs.~\ref{fig:fisherErrMLp} and~\ref{fig:cumulative}).
	\item We use the two-image limit to explain these results (Sec.~\ref{sec:degeneracies}): with the point lens known the data measure the delay of the primary image $\delta \Phi^+$. However, if all parameters 
    are free to vary,  a point lens of different mass and position reproduces any change of the arrival times and of the magnifications of the two images, so that geometric optics is not informative   and only wave-optics effects are able to constrain the environment.
	\item We perform a mismatch analysis showing that in some cases the wave-optics effects are large enough to tell the lens with its environment apart from the best point lens (Sec.~\ref{sec:mismatch}, Fig.~\ref{fig:mismatchMap}).
\end{enumerate}

\subsection{Signal model}
\label{sec:signalModel}

The lensed signal in the frequency domain is expressed as
\be
    \tilde h(f)=a\,\eu^{\ii\phi}\,\eu^{\ii w\tau}\,F_w(y,m,L)\,\tilde h_0(f), \label{eq:signal}
\ee
where $\tilde h_0$ is the unlensed waveform and $w=4GM_{Lz}\omega=8\pi GM_{Lz}f$ is the dimensionless frequency of Eq.~\eqref{eq:w}, with $M_{Lz}$ the redshifted total mass of the lens.
The amplification factor is the full diffraction integral, Eq.~\eqref{eq:F}, which here we write with all its dependencies explicit.
Indeed, the environment enters it only through the extra phase $\delta\Phi$, Eqs.~\eqref{eq:deltaPhi_halo} and~\eqref{eq:deltaPhi_spike}, which is proportional to its mass fraction and depends on its size in units of the Einstein radius,
\be
	m\equiv\frac{M_{\rm env}}{M},\qquad L\equiv\frac{L_{\rm env}}{R_E}, \label{eq:mL}
\ee
with $L_{\rm env}=a_0$ for the halo, the scale radius of the Hernquist profile, and $L_{\rm env}=r_{\rm sp}$ for the spike, its outer radius, for which we fix $\gamma=7/3$ and $r_{\rm in}=10^{-3}r_{\rm sp}$.
Since we keep the parameters of the source fixed, the results depend on the waveform only through $|\tilde h_0|^2/S_n$, i.e.\ through the distribution of the signal-to-noise ratio in frequency.

The model thus has seven parameters,
\be
	\bm\theta=(\ln a,\ \phi,\ \tau,\ \ln M_{Lz},\ \ln y,\ \ln m,\ \ln L). \label{eq:theta}
\ee
The amplitude $a$, the phase $\phi$ and the time shift $\tau$ in Eq.~\eqref{eq:signal}, change the signal by a constant factor, a constant phase and a phase linear in $f$, and describe what is not known about the distance, the phase and the arrival time of the signal, while $M_{Lz}$ sets the frequency scale of $F$. 
Without them, the forecast would use the absolute magnification and arrival time of the signal, which cannot be measured unless independent information on the source or on the lens is available. Removing them is equivalent to fixing them, and we call this case the \emph{point lens known} case.

The Fisher forecast needs  the derivatives of the signal at the true values, $a=1$ and $\phi=\tau=0$,
\begin{align}
	\partial_i\tilde h=\tilde h_0\Big(&F_w,\ \ii F_w,\ \ii wF_w,\ \frac{\partial F_w}{\partial\ln w},\ \frac{\partial F_w}{\partial\ln y},\nn\\
	&\frac{\partial F_w}{\partial\ln m},\ \frac{\partial F_w}{\partial\ln L}\Big), \label{eq:derivatives}
\end{align}
in the order of Eq.~\eqref{eq:theta}; the derivative with respect to $\ln M_{Lz}$ at fixed $f$ is that with respect to $\ln w$.
The first three are exact, while we compute numerically the latter four.
We use the noise-weighted inner product
\be
	(a|b)=4\,{\rm Re}\int\dd f\,\frac{a(f)\,b^*(f)\,|\tilde h_0(f)|^2}{S_n(f)}, \label{eq:inner}
\ee
for sky- and polarization-averaged detectors; the unlensed signal-to-noise ratio is $\rho^2=(1|1)$.

\subsubsection{Sources}
We consider massive black-hole binaries of $10^5$--$10^7\,M_\odot$ at $z_s=2$ observed by LISA, and stellar-mass binaries of $1.5$--$50\,M_\odot$\footnote{The $1.5\,M_\odot$ system (components $0.9$ and $0.6\,M_\odot$) is a proxy for a light binary; we neglect tidal effects and use IMRPhenomXHM, since only
the combination $|\tilde h_0|^2/S_n$ enters our formulas.} at $z_s=0.1$ observed by ET \cite{LISA:2024hlh,ET:2025xjr}. 
For each source we choose the mass of the lens such that $w=1$ at the frequency below which half of $\rho^2$ is accumulated, so that the signal is in the wave-optics regime: $2\times10^6$--$2\times10^7\,M_\odot$ for LISA and a few hundred $M_\odot$ for ET (see Table~\ref{tab:sources}).

We select the  (unlensed) waveform IMRPhenomXHM~\cite{Garcia-Quiros:2020qpx}, which we compute with LALSimulation~\cite{lalsuite}, for non-spinning binaries with mass ratio $m_1/m_2=1.5$ and inclination $\pi/3$, at the luminosity distance of $z_s$ in a Planck~2018 cosmology~\cite{Planck:2018vyg}. We do not model the sky position, the polarization angle or the antenna patterns, and use $|\tilde h_0|^2=|\tilde h_+|^2+|\tilde h_\times|^2$ with sky- and polarization-averaged noise.
For LISA we use the sensitivity of Ref.~\cite{Robson:2018ifk}, including the galactic confusion noise for a four-year mission. For ET we use the ET-D sensitivity~\cite{Hild:2010id}, divided by $3\times3/20$ for the sky-averaged response of a triangle of three interferometers with arms at $60^\circ$.
The frequency band starts four years before merger or at $2\times10^{-5}\,$Hz, whichever is later, for LISA, and at $2\,$Hz for ET, and ends with the waveform; we use up to $400$ logarithmically spaced frequencies (see Appendix~\ref{app:forecast} for details on the validations of the Fisher forecasts).

The two detectors are complementary.
The LISA sources are loud, with unlensed signal-to-noise ratio $\rho\simeq400$--$2600$, but their signal-to-noise ratio is concentrated in a narrow range of $w$: $80\%$ of $\rho^2$ lies within a factor of $2$--$4$ in $w$, around the merger.
The ET sources are fainter, $\rho\simeq40$--$600$, but the $10$--$90\%$ range of their $\rho^2$ spans a factor of about twenty in $w$, against $2$--$4$ for LISA.
The wider band helps: for the spike, the errors of ET keep decreasing from $w\simeq1$ to $20$, while those of LISA stop at $w\simeq1.5$, where its signal ends. On their own, these higher frequencies, in geometric optics, cannot tell the environment from a point lens; together with the wave-optics part of the signal, however, they still help, since the same point lens must fit both (Sec.~\ref{sec:fisherErrors}).

\begin{figure*}
\centering
\includegraphics[width=\textwidth]{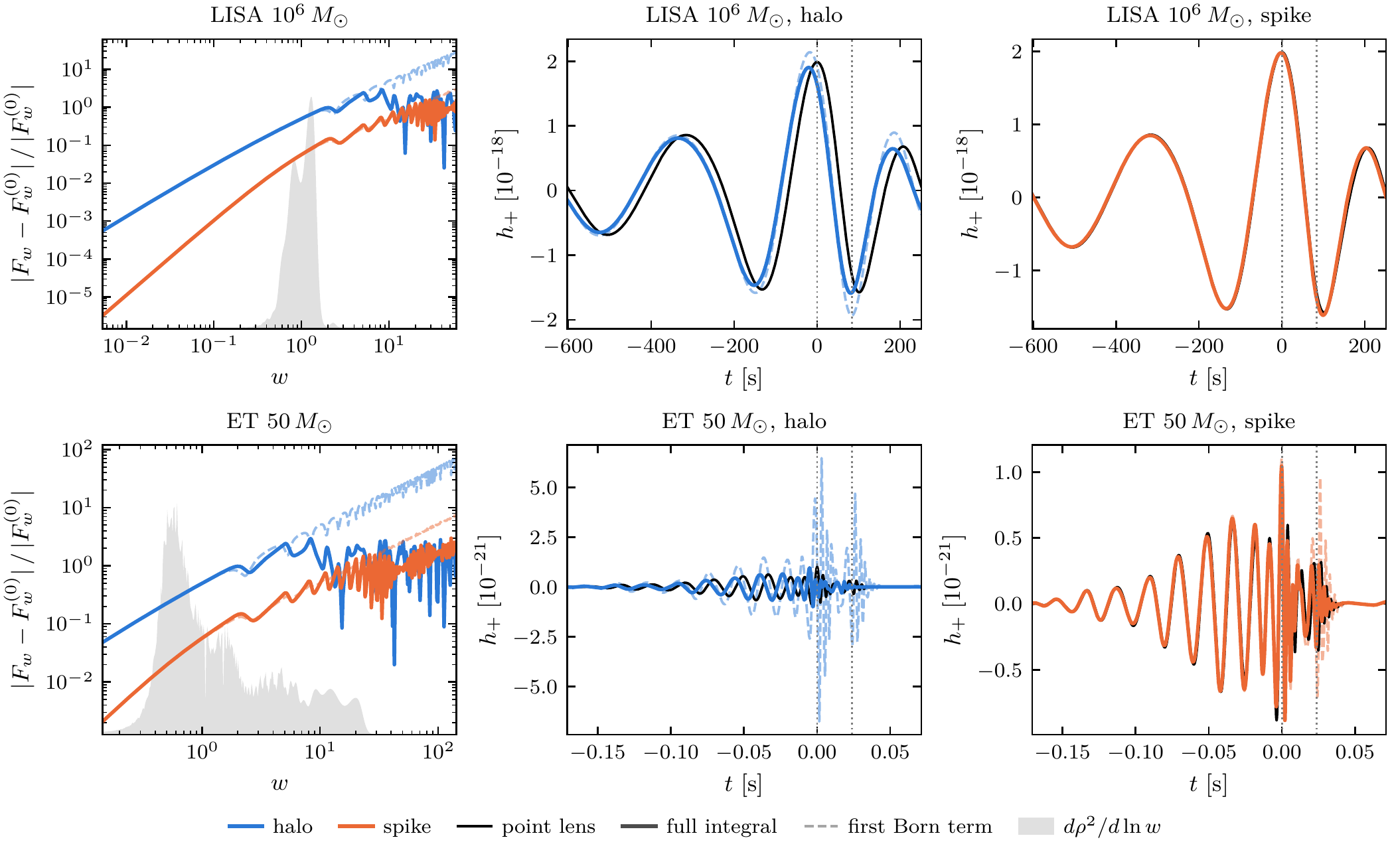}
\caption{Signal with the full integral and with the first Born term, for $y=1$, $L=3$ and $m=0.3$. Top: LISA source of $10^6\,M_\odot$ at $z_s=2$; bottom: ET source of $50\,M_\odot$ at $z_s=0.1$. Left: change of $F$ due to the environment relative to the point lens, from the full integral (solid) and the first Born term (dashed), for the halo (blue) and the spike (orange); grey: $d\rho^2/d\ln w$, in arbitrary units. Middle and right: $h_+(t)$ for the point lens (black), the full integral (solid) and the first Born term (dashed), with $t=0$ at the peak of the point lens; dotted vertical lines: arrival times of the two images of the point lens.}
\label{fig:bornVsFull}
\end{figure*}

\begin{table}
\centering
\small
\setlength{\tabcolsep}{3pt}
\resizebox{\columnwidth}{!}{%
\begin{tabular}{l c c c c c}
\toprule
 & $M_{\rm src}\,[M_\odot]$ & $\rho$ & $M_{Lz}\,[M_\odot]$ & $w$ & $w_{10}$--$w_{90}$ \\
\midrule
LISA, $z_s=2$ & $10^5$ & $440$ & $1.9\times10^6$ & $0.021$--$240$ & $0.56$--$2.4$ \\
 & $10^6$ & $2600$ & $2.0\times10^6$ & $0.005$--$59$ & $0.62$--$1.4$ \\
 & $10^7$ & $890$ & $1.7\times10^7$ & $0.042$--$49$ & $0.67$--$1.4$ \\
\midrule
ET, $z_s=0.1$ & $1.5$ & $36$ & $460$ & $0.11$--$110$ & $0.37$--$7.9$ \\
 & $5$ & $98$ & $480$ & $0.12$--$120$ & $0.39$--$7.6$ \\
 & $50$ & $610$ & $580$ & $0.14$--$140$ & $0.45$--$9.5$ \\
\bottomrule
\end{tabular}}
\caption{Sources: total source-frame mass, unlensed signal-to-noise ratio, redshifted mass of the lens ($w=1$ at the frequency below which half of $\rho^2$ is accumulated), range of $w$ in the band, and range of $w$ that holds $10$--$90\%$ of $\rho^2$.}
\label{tab:sources}
\end{table}

\subsubsection{The signal}

Figure~\ref{fig:bornVsFull} shows the signal of two of the sources at $y=1$, for a heavy environment, $m=0.3$, with $L=3$.
The left panels show the change of the amplification factor due to the environment, $|F-F^{(0)}|/|F^{(0)}|$, together with the distribution of the signal-to-noise ratio, $d\rho^2/d\ln w$.
At small $w$ the change grows as a power of $w$, steeper for the spike, whose mass is concentrated near the black hole, than for the halo; at $w\gtrsim1$ it reaches order one for the halo and oscillates, because the two images of the point lens interfere, as in the two-image limit of the first Born term, Eq.~\eqref{eq:F1_two_image}.
The left panels also compare the full integral (solid lines) with the first Born term, Eq.~\eqref{eq:F1} (dashed lines).
The first Born term agrees with the full integral where the change is small, and fails where it is of order one:  above $w\simeq10$--$15$ it overestimates the change due to the halo by a factor of about ten for the ET source, while for the spike it is still accurate to about $40\%$.
For the LISA source $90\%$ of $\rho^2$ is collected below $w\simeq1.4$ and almost nothing above $w=3$; for the ET source $90\%$ of $\rho^2$ lies below $w\simeq9$, and $10\%$ above it. Thus we expect the Born approximation to be relatively accurate in all the cases considered, except for the ET halo.

The middle and right panels represent
the same information in the time domain, respectively for the halo and the spike.
For LISA $\Delta t$ is comparable to the period of the signal near merger, and the two copies merge into a single distorted waveform; for ET it is a few cycles, and the second copy is visible as a modulation after the peak. Indeed for ET, the lensed signal is a superposition of two copies of the unlensed one, where the second image arrives with $\Delta t \approx 0.024\,$s (bottom row of Figure~\ref{fig:bornVsFull}). 

The dotted vertical lines mark the arrival times of the two images of the point lens. 
  The environment changes the delay of each image, by $4GM\,\delta\Phi^\pm$, and hence
their relative delay. For the halo with $L=3$ and $y=1$, $\delta\Phi^+\simeq-0.44$ and
$\delta\Phi^-\simeq-0.69$: most of the change is common to the two images, and the
relative delay shortens by 12\%, compared to the point lens images. 
With the halo (middle panels) the lensed waveform keeps the shape of that of the point lens, but it arrives earlier.
The reason is that the halo is extended: for $L=3$ only $11\%$ of its mass lies within the Einstein radius in projection, so that both images cross it (at $y=1$, the two images are at $x_+ = 1.62$ and $x_- = 0.62$, see Table~\ref{tab:pPrimary}).
Since the point lens places all this mass at the centre, it overestimates the Shapiro delay of both images, and the halo removes part of it, $\delta\Phi<0$, Eq.~\eqref{eq:dPhiproj}. 
Most of this shift is common to the two images, and moves the whole signal in time.
The spike of the same mass is more compact, with $60\%$ of its mass within the Einstein radius in projection, so that it is closer to a point mass, and its waveform (right panels) is barely distinguishable by eye from that of the point lens.

In both panels the environment does not change the number of images. This is expected for a dilute environment around a black hole.  An environment can add images only where it makes the lens equation non-monotonic.

\subsection{Fisher forecast}
\label{sec:fisherForecast}

The Fisher matrix of the parameters of Eq.~\eqref{eq:theta} is
\be
    \Gamma_{ij}=(\partial_i\tilde h|\partial_j\tilde h), \label{eq:fisherMatrix}
\ee
evaluated at the true values of Table~\ref{tab:grid}.
The errors on the environment follow from the $2\times2$ Fisher matrix of $(\ln m,\ln L)$ marginalized over the other free parameters,
\be
    \Gamma^{\rm env}=\Gamma_{ee}-\Gamma_{en}\Gamma_{nn}^{-1}\Gamma_{ne}, \label{eq:fisherMarginal}
\ee
where $e$ labels $(\ln m,\ln L)$ and $n$ the other free parameters.
We compare two cases: when all the seven parameters are free, or when only the environmental parameters $m$ and $L$ are free.
The second case is optimistic, since it assumes that the point lens, i.e.\ $a$, $\phi$, $\tau$, $M_{Lz}$ and $y$, is known.
Although this case is not realistic, we will show that it isolates the degeneracy between $m$ and $L$ and identifies the combination $mL^p$ that the data measure; we then show the forecasts with all parameters free. 
The exponent $p$ characterizes the local degeneracy between mass fraction and size.
Its magnitude measures the relative sensitivity to the two parameters, while its sign determines the direction of their correlation.

A quantity is deemed {\it measured} if its relative error is below one, i.e.\ at the $1\sigma$ level; since at first order in $m$ the errors scale as $1/m$, a $3\sigma$ requirement corresponds to a mass fraction three times larger.

\begin{table}
\centering
\small
\begin{tabular}{l l}
\toprule
parameter & true values \\
\midrule
$a,\ \phi,\ \tau$ & $1,\ 0,\ 0$ \\
$M_{Lz}$ & Table~\ref{tab:sources} \\
$y$ & $0.1,\ 0.3,\ 1,\ 3,\ 5$ \\
$m$ & $0.01,\ 0.03,\ 0.1,\ 0.3$ \\
$L$ & $0.1,\ 0.3,\ 1,\ 3,\ 10$ \\
\bottomrule
\end{tabular}
\caption{True values of the parameters of the Fisher forecast. We compute one Fisher matrix for each source, environment and combination of $y$, $m$ and $L$.}
\label{tab:grid}
\end{table}

\subsubsection{Point lens known: a degeneracy}
We first fix the point lens, i.e.\ $a$, $\phi$, $\tau$, $M_{Lz}$ and $y$, and leave only $m$ and $L$ free.
As discussed above, this is the most optimistic case, and in most events these parameters are not known; we consider it because it isolates the degeneracy between $m$ and $L$.

\begin{figure}
\centering
\includegraphics[width=\columnwidth]{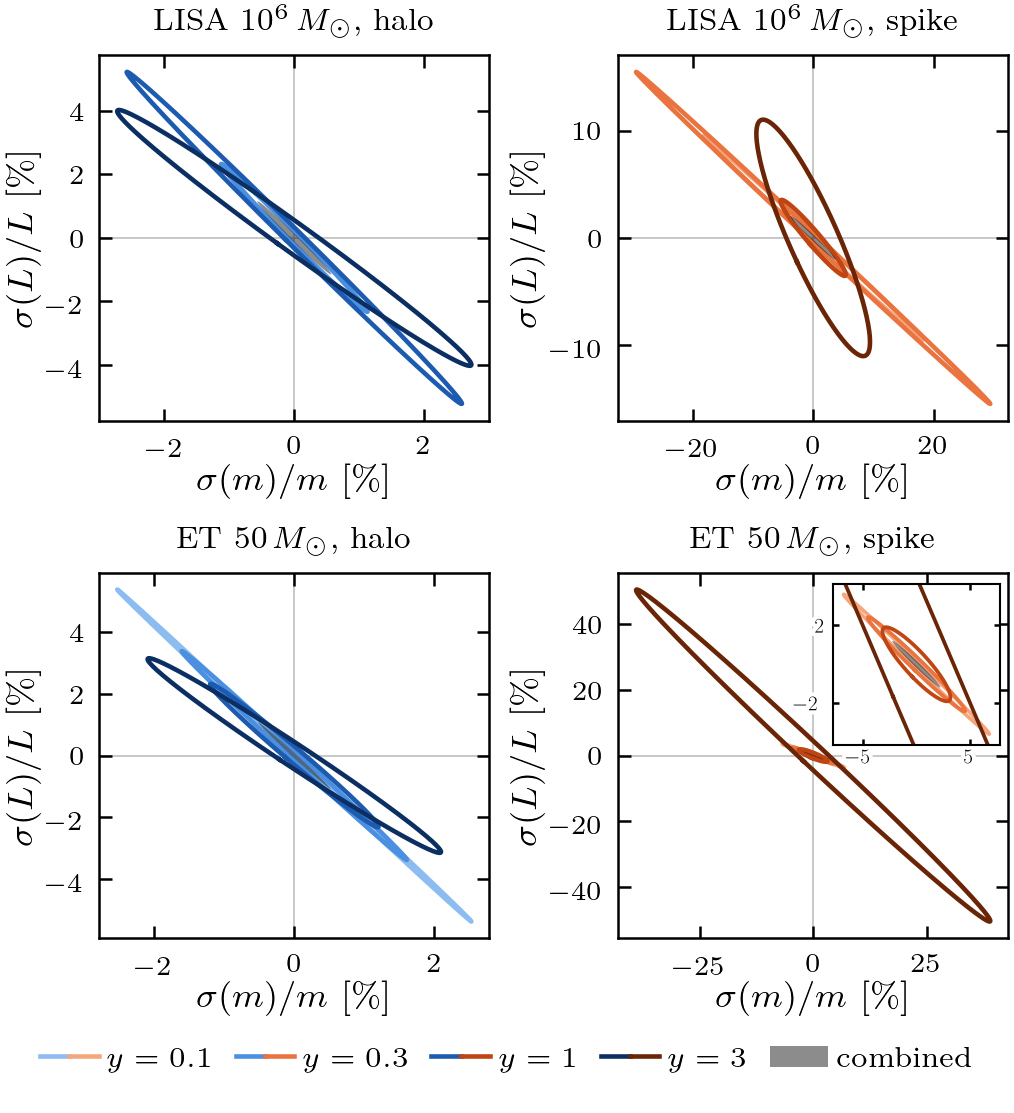}
\caption{Allowed regions ($\Delta\chi^2=1$) of the mass fraction and the size of the environment, as relative changes around the true values $m=0.1$ and $L=3$, with the point lens known (only $m$ and $L$ free). The half-width of each ellipse along an axis is the relative error on that parameter. Top: LISA source of $10^6\,M_\odot$ at $z_s=2$; bottom: ET source of $50\,M_\odot$ at $z_s=0.1$. Left: halo; right: spike. Coloured outlines: single events at $y=0.1$, $0.3$, $1$ and $3$; grey: the four events combined, assuming the same environment. The scales of the axes differ between panels.}
\label{fig:degeneracy}
\end{figure}

Figure~\ref{fig:degeneracy} shows the allowed regions of $m$ and $L$ for $m=0.1$, $L=3$ and four impact parameters, each a single event.
The axes are the relative changes of $m$ and $L$: the half-width of an ellipse along the horizontal (vertical) axis is the relative error on $m$ ($L$), and its width across its long axis sets the error on the best-measured combination.
The figure shows two things.

First, $m$ and $L$ are degenerate.
Each ellipse is thin and oriented from the upper left to the lower right: a heavier and more compact environment changes the signal almost as a lighter and more extended one.
There is a degeneracy: the data measure a combination $mL^p$, with $(1,p)$ the eigenvector of $\Gamma^{\rm env}$ with the largest eigenvalue, and the long axis of the ellipse has slope $-1/p$.
We call best-measured combination $mL^p$ when $|p|\leq1$ and $Lm^{1/p}$, the same combination when $|p|>1$, and we quote its relative error.
We explain the origin of $p$ and this choice in Sec.~\ref{sec:degeneracyKnown}, where Table~\ref{tab:pPrimary} compares these values with those expected from the delay of the primary image.
For the halo $p\simeq0.5$ at $y\leq1$ and $0.7$ at $y=3$; for the spike $p\simeq1.9$ at $y\leq0.3$ and $0.8$ at $y=3$, while at $y=1$ it is $1.5$ for LISA and $1.7$ for ET.
The exponent depends slightly on the source, since $\Gamma^{\rm env}$ weighs each frequency with the signal-to-noise ratio of the source, and the two detectors collect it over different ranges of $w$ (Table~\ref{tab:sources}). 
The constraints on the best-measured combination are presented in more detail in Fig.~\ref{fig:fisherErrMLp} and discussed in Sec.~\ref{sec:fisherErrors}, where we also consider the more realistic case with all the seven parameters free. 

Second, the orientation of the ellipses changes with $y$, so that events at different impact parameters partly break the degeneracy.
For the halo the ellipses are nearly aligned, and the four events together (grey) give $\sigma(m)/m=0.6\%$ and $\sigma(L)/L=1.2\%$ for LISA, $0.5\%$ and $1.1\%$ for ET, about a factor of two better than the best single event.
For the spike, the events at $y\leq0.3$ alone measure $m$ only to $20$--$30\%$ for LISA and $5$--$7\%$ for ET, and the one at $y=1$ to $5\%$ and $3\%$.
For LISA the ellipse at $y=3$ crosses the others, and the four together give $\sigma(m)/m=4\%$ and $\sigma(L)/L=2\%$; for ET they give $2\%$ and $1\%$.
Combining events requires several sources behind the same lens, or lenses that can be assumed to carry the same environment. Alternatively, one could think of considering a hierarchical triple system~\cite{DOrazio:2019fbq,Yu:2021dqx,Seymour:2026txk} where a binary orbits closely behind a lens. In this case, the motion of the binary itself could provide different impact parameters. In such a system, however, the source is close to the lens, and the thin-lens form of the diffraction integral may be inaccurate~\cite{Carrillo-Gonzalez:2026}.

\subsection{Estimating errors on the environment parameters}
\label{sec:fisherErrors}

\subsubsection{Dependence on size, mass fraction and impact parameter}

The violin plot in
 Figure~\ref{fig:fisherErrMLp} shows the relative error on the best-measured combination, $mL^p$ or $Lm^{1/p}$, over the whole grid of Table~\ref{tab:grid}, for the six sources of Table~\ref{tab:sources}.
Each half-violin is the distribution over the impact parameter, weighted with $p(y)\propto y$, the distribution of $y$ for sources uniformly distributed in the plane of the lens; its width shows how much the error changes with $y$.
The violin plots have all seven parameters free.
The arrows go from the median of each violin to the median with the point lens known, i.e.\ with only $m$ and $L$ free, and are drawn whenever the latter is below one.
The combination is measured where the violin, or the head of the arrow, lies below the dashed line at one.
Measuring this combination does not measure $m$ and $L$ separately, but it shows that the lens is not a point lens: we take it as a detection of the environment.

In each case $p$ is computed from the Fisher matrix, as the exponent of the best-measured combination, and it differs between the violins and the arrows: fixing the point lens removes its degeneracies with the environment and changes which combination is best measured. With the point lens known $p$ is always positive (Sec.~\ref{sec:degeneracyKnown}); with all parameters free it takes either sign.

\subsubsection{Point lens known (arrows).}
With the point lens known the environment is detected in most cases.
The error scales as $1/m$, as expected at first order in $m$: from $m=0.01$ to $m=0.3$ the heads of the arrows move down by a factor of $30$.
The halo is detected by every source across LISA and ET, at every size, for $m\geq0.1$, and its error decreases as its size grows.
At $m=0.01$ it is detected for $L\geq1$ by all the sources, and for $L=0.1$ and $0.3$ only by the loudest ones.

The spike is never detected for $L=0.1$.
At $m=0.1$ the spike is detected for $L\geq1$ by all the sources except the faintest, which needs $L\geq3$; at $m=0.01$ it is detected for $L=1$ and $L=3$ by the two loudest sources, and for $L=10$ by all except the faintest.
The length of the arrows is the cost of not knowing the point lens: a factor of $40$ to $3\times10^4$ on the median error for the halo, larger for larger halos, and of $1.5$ to $1200$ for the spike.

\subsubsection{All parameters free (violins).}
With all parameters free the violins lie far above the heads of the arrows, and the environment is detected only in a few cases, all with a heavy environment at $m \geq 0.1$.
The halo is detected mostly at $m=0.3$: by the LISA source of $10^6\,M_\odot$ for $L\leq1$, and up to $L=3$ for part of the impact parameters, and by the ET source of $50\,M_\odot$ for $L=0.3$ and $1$.
The spike is detected at $m=0.1$ only by the loudest LISA and ET sources ($10^6$ and $50\,M_\odot$), at $L=1$--$3$ and for part of the impact parameters. At $m=0.3$ it is detected at $L=1$ by most sources, and for $0.3\leq L\leq10$ by the loudest ones; it is never detected for $L=0.1$.

The dependence on the size is not the same as with the point lens known.
The halos easiest to detect are those with $L\simeq0.3$--$1$, while the largest, $L=10$, the easiest with the point lens known, are the hardest: at $m=0.3$ the error at $L=10$ is $10$--$20$ times larger than at $L=0.3$.
For the spike the best sizes are $L\simeq1$--$3$.
We explain these trends in Sec.~\ref{sec:degeneracyFree}.
The violins are also wide: the error changes with $y$ typically by a factor of four to five, and up to a factor of $40$ for the spike, so that no single impact parameter is representative.
Finally, with all parameters free the loudest LISA source, of $10^6\,M_\odot$, does better than the loudest ET source, of $50\,M_\odot$, in most cases, by up to a factor of $2.5$, thanks to its larger signal-to-noise ratio.

\begin{figure*}
\centering
\includegraphics[width=\textwidth]{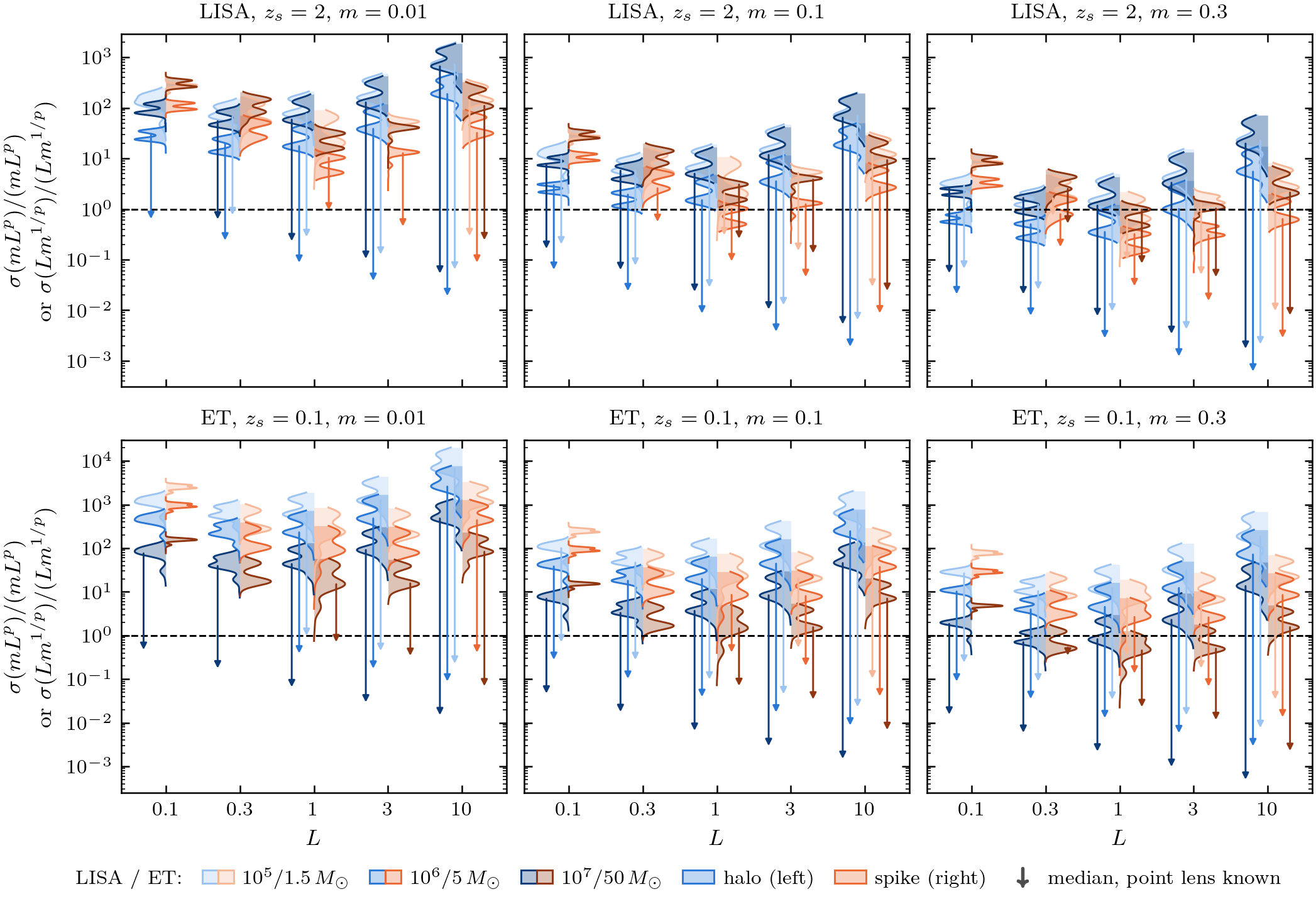}
\caption{Relative Fisher error on the best-measured combination of mass fraction and size, $mL^p$ for $|p|\leq1$ and $Lm^{1/p}$ for $|p|>1$, with all seven parameters free, for $m=0.01$, $0.1$ and $0.3$ (left to right), as a function of the size $L=L_{\rm env}/R_E$. Top: LISA, sources of $10^5$, $10^6$ and $10^7\,M_\odot$ at $z_s=2$; bottom: ET, sources of $1.5$, $5$ and $50\,M_\odot$ at $z_s=0.1$. Each half-violin is the distribution over the impact parameter, $0.1\leq y\leq5$, weighted with $p(y)\propto y$; left (blue) halves are the halo, right (orange) halves the spike, and the shade, from light to dark, gives the source, in order of increasing mass. Arrows, with the colour of their violin: change of the median when the point lens is known (only $m$ and $L$ free), shown whenever this median is below one. Below the dashed line the combination is measured. The exponent $p$ is computed from the Fisher matrix in each case, and differs between violins and arrows, since fixing the point lens changes which combination is best measured.}
\label{fig:fisherErrMLp}
\end{figure*}

\subsubsection{Where the information comes from}
\begin{figure}
\centering
\includegraphics[width=\columnwidth]{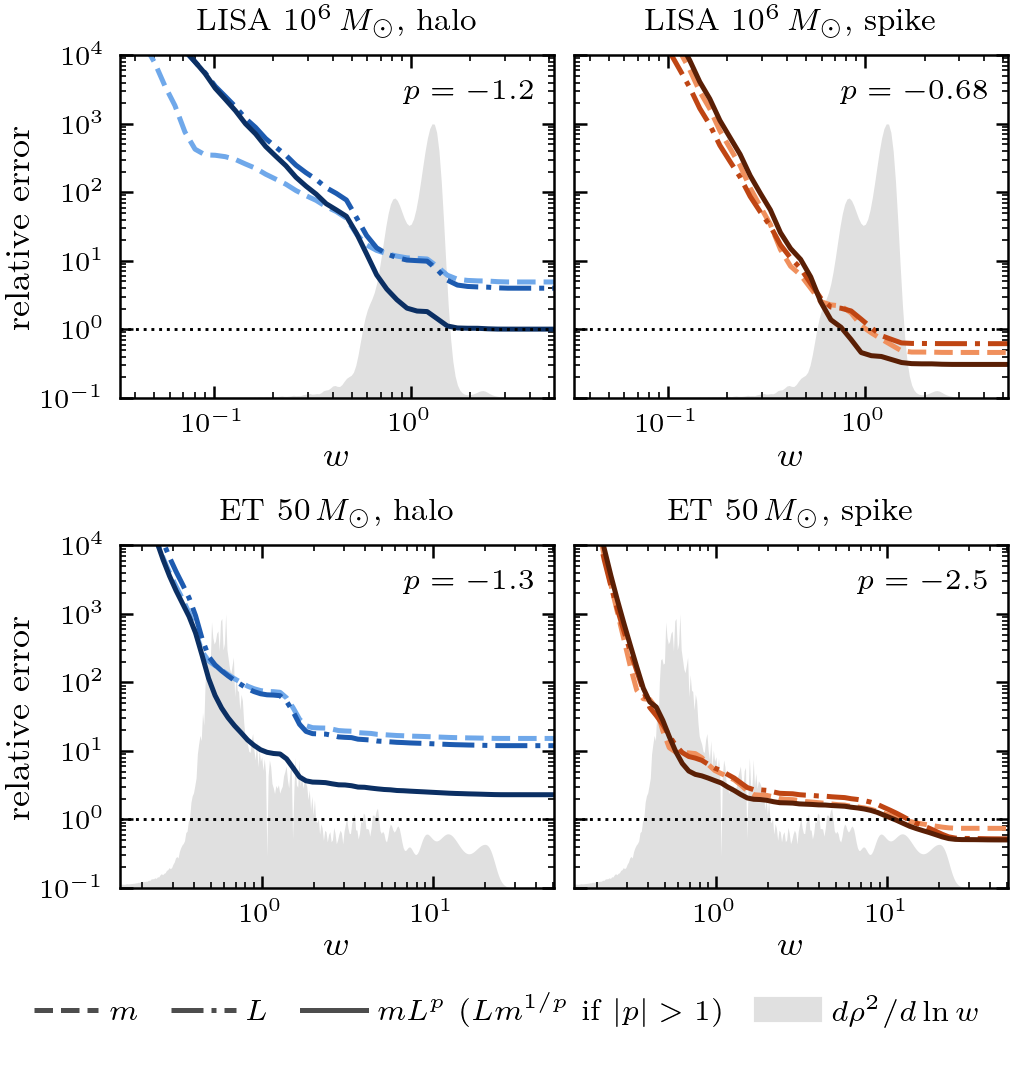}
\caption{Relative errors on $m$ (dashed), $L$ (dash-dotted) and the best-measured combination (solid), $mL^p$ for $|p|\leq1$ and $Lm^{1/p}$ for $|p|>1$, with all seven parameters free, using only the frequencies below $w$, for $L=3$, $y=3$ and $m=0.3$. Top: LISA source of $10^6\,M_\odot$ at $z_s=2$; bottom: ET source of $50\,M_\odot$ at $z_s=0.1$. Left: halo; right: spike. For the combination, $p$ is fixed to its value with the whole band, given in each panel. Grey: $d\rho^2/d\ln w$, in arbitrary units. Dotted: relative error equal to one. 
With all parameters free $p$ is negative in all four panels, unlike in Fig.~\ref{fig:degeneracy}, where only $m$ and $L$ are free: freeing the point lens changes which combination is best measured (Sec.~\ref{sec:degeneracyFree}).  }
\label{fig:cumulative}
\end{figure}

Figure~\ref{fig:cumulative} shows the errors on $m$, $L$ and the best-measured combination with all parameters free, obtained from the frequencies below $w$ only, for a heavy environment, $m=0.3$, with $L=3$ and $y=3$.
For the spike this is one of the best cases of Fig.~\ref{fig:fisherErrMLp}, in which the environment is measured even with all parameters free; the halo of this size is not, since the best halos have $L\simeq0.3$--$1$. The wave starts to see the environment when $\beta = k L_{\rm env} = w y L$ is of order one. For the parameters of this plot, this happens at $w \approx 0.1$.  However, below $w\simeq0.3$ the source has collected less than $10\%$ of its $\rho^2$ (Table~\ref{tab:sources}), and the errors are still large.
They fall steeply where the signal-to-noise ratio is collected (grey), around $w\simeq1$, and the three curves fall together; the error on the best-measured combination is the smallest, as expected from the degeneracy.

For LISA the errors stop decreasing at $w\simeq1.5$, where the signal ends.
The spike reaches $\sigma(mL^p)/(mL^p)=0.31$, $\sigma(m)/m=0.46$ and $\sigma(L)/L=0.62$: this spike is measured, and so are its mass fraction and size separately, even with all parameters free. The halo, with $p=-1.2$, reaches a relative error of $1.0$ on $Lm^{1/p}$, at the threshold of detection.
For ET the errors keep decreasing up to $w\simeq10$ for the halo and $w\simeq20$ for the spike, reaching relative errors on $Lm^{1/p}$ of $2.3$ for the halo, with $p=-1.3$, and $0.50$ for the spike, with $p=-2.5$.
The spike is measured, and so are its mass fraction and size separately, $\sigma(m)/m=0.74$ and $\sigma(L)/L=0.52$.
Most of the decrease of the errors happens below $w\simeq2$: from $w=0.3$ to $w=2$ they fall by two to three orders of magnitude. For LISA this is expected, since $90\%$ of its $\rho^2$ lies below $w\simeq1.4$ (Table~\ref{tab:sources}). For ET it is not obvious, since its $\rho^2$ extends up to $w\simeq10$. There the errors keep decreasing, but much more slowly: between $w=2$ and the end of the band they fall by a factor of about $1.5$ for the halo and $4$ for the spike. At these frequencies the signal approaches geometric optics, where a point lens absorbs the environment (Secs.~\ref{subsec:born_GO} and~\ref{sec:degeneracyFree}); the remaining constraining power comes from the residual dependence of the signal on $w$, and from the fact that a single point lens must fit the whole band.

\subsection{Interpretation of the degeneracy in the two-image limit}
\label{sec:degeneracies}

We now use the two-image limit of Sec.~\ref{subsec:born_two_image} to explain the numerical results: the degeneracy between $m$ and $L$ with the point lens known (Fig.~\ref{fig:degeneracy}), and -- with all parameters free -- which part of the environment the point lens absorbs (Fig.~\ref{fig:fisherErrMLp}).
In particular we use Eq.~\eqref{eq:F1_two_image}, which is only the first Born term and holds only for $wy^2\gg1$ and $y^2\gg w$, i.e.\ for $y\gg1$.
The forecasts of Sec.~\ref{sec:fisher} are computed with the full diffraction integral, and at $y\lesssim1$ they are not described quantitatively by Eq.~\eqref{eq:F1_two_image}.
The two-image limit is nevertheless useful: it shows which parameters are degenerate and why, and, as we show below, with the point lens known it reproduces the exponent $p$ of the halo also at $y\leq1$.

\subsubsection{Point lens known: the delay of the primary image}\label{sec:degeneracyKnown}
In Eq.~\eqref{eq:F1_two_image}, the two images enter with different weight, as the secondary is weaker by a factor $|B_w(y)|=1/y^2$ in amplitude, and by $1/y^4$ in the Fisher matrix. Therefore, the signal is dominated by the first term in Eq.~\eqref{eq:F1_two_image}, which is the time delay of the primary image, and the signal is $F\simeq F^{(0)}_w(1+\ii w\,\delta\Phi^+)$. With $a$, $\phi$, $\tau$, $M_{Lz}$ and $y$ fixed, nothing absorbs the delay of the primary image. 
Since $\delta\Phi^+$ is proportional to $m$, its derivatives are $\partial F/\partial\ln m\simeq\ii w\,\delta\Phi^+F^{(0)}_w$ and $\partial F/\partial\ln L\simeq\ii w\,(\partial\delta\Phi^+/\partial\ln L)\,F^{(0)}_w$.
The two have different sizes but the same dependence on frequency, $\ii wF^{(0)}_w$: their ratio is the constant
\be
p=\frac{\partial\ln|\delta\Phi^+|}{\partial\ln L},
\label{eq:pPrimary}
\ee
evaluated at the true values.
A change of $m$ is then compensated at every frequency by a change of $L$ such that 
\be 
	\delta\ln L= - \frac{\delta\ln m}{p} \,,
\ee  
and the data measure best the combination $mL^p$ or $Lm^{1/p}$ if $|p|>1$, which are on the same degeneracy line. 
The change of the secondary image has a different dependence on frequency and breaks the degeneracy, but weakly, since it enters the Fisher with the weight $1/y^4$. 

Equation~\eqref{eq:pPrimary} can be evaluated from the explicit forms of $\delta\Phi^+$ of the two environments.
For the halo, $\delta\Phi^+=\delta\Phi_{\rm halo}(x_+)$ of Eq.~\eqref{eq:deltaPhi_halo} depends on $L$ only through  $x_+/L$, and Eq.~\eqref{eq:deltaPhi_halo_limits} gives the two limits.
For a halo much smaller than the primary path, $L\ll x_+$, $\delta\Phi^+\simeq-m\pi L/(2x_+)$ and $p=1$: outside the halo its potential differs from that of a point mass by a term proportional to $M_{\rm env}a_0$. 
For a halo much larger than the primary path, $L\gg x_+$, $\delta\Phi^+\simeq-m\ln(2L/x_+)$ and $p=1/\ln(2L/x_+)$ independently of the mass: the primary image lies in the core of the halo, and its delay depends on $L$ only through a logarithm.
For $L=3$, as in Fig.~\ref{fig:degeneracy}, the primary path lies between the two limits, and we evaluate Eq.~\eqref{eq:pPrimary} with the full Eq.~\eqref{eq:deltaPhi_halo}: $p$ grows from $0.48$ at $y=0.1$ to $0.76$ at $y=5$, as $x_+$ grows from $1.05$ to $5.2$ (Table~\ref{tab:pPrimary}).

For the spike the arguments are  the same, but its delay of the primary image is smaller and more sensitive to $L$. Deep inside the spike, $x_+\ll L$, Eq.~\eqref{eq:dPhi_spike_inside} gives $\delta\Phi^+\simeq-m[\ln(2L/x_+)-(4-\gamma)/(3-\gamma)]$: the same logarithm as for the halo, minus a constant set by the profile, $5/2$ for $\gamma=7/3$.
The constant partly cancels the logarithm, so that $\delta\Phi^+$ is small and a small change of $L$ changes it by a large fraction: $p=1/[\ln(2L/x_+)-(4-\gamma)/(3-\gamma)]$ is large.
For $L=3$ the primary path is not deep inside the spike, $x_+/L\simeq0.35$, and we evaluate Eq.~\eqref{eq:pPrimary} with the full $\delta\Phi^+$, Eq.~\eqref{eq:deltaPhi_spike_primary}. 
For $y\geq3$ the primary path passes outside the spike, $x_+>L$, and $\delta\Phi^+=0$: only the secondary image constrains the spike, and Eq.~\eqref{eq:pPrimary} does not apply.

Table~\ref{tab:pPrimary} compares Eq.~\eqref{eq:pPrimary} with the exponents found from the Fisher matrix.
They agree where the approximations behind Eq.~\eqref{eq:pPrimary} hold, i.e.\ where the delay of the primary image dominates the signal: with the point lens known, the forecast is then essentially a measurement of the extra delay of the primary image.
They differ for the spike at $y=1$, where the delay of the primary image is small and Eq.~\eqref{eq:pPrimary} overestimates $p$.

\begin{table}
\centering
\small
\begin{tabular}{l c c c c c}
\toprule
 & & & & \multicolumn{2}{c}{$p$} \\
 & $y$ & $x_+$ & $|x_-|$ & Eq.~\eqref{eq:pPrimary} & Fisher \\
\midrule
halo & $0.1$ & $1.05$ & $0.95$ & $0.48$ & $0.47$--$0.48$ \\
 & $0.3$ & $1.16$ & $0.86$ & $0.50$ & $0.47$--$0.48$ \\
 & $1$ & $1.62$ & $0.62$ & $0.56$ & $0.49$--$0.52$ \\
 & $3$ & $3.30$ & $0.30$ & $0.68$ & $0.66$--$0.67$ \\
 & $5$ & $5.19$ & $0.19$ & $0.76$ & $0.75$ \\
\midrule
spike & $0.1$ & $1.05$ & $0.95$ & $2.03$ & $1.88$--$1.93$ \\
 & $0.3$ & $1.16$ & $0.86$ & $2.28$ & $1.87$--$1.90$ \\
 & $1$ & $1.62$ & $0.62$ & $3.68$ & $1.55$--$1.75$ \\
 & $3$ & $3.30$ & $0.30$ & -- & $0.77$--$0.84$ \\
 & $5$ & $5.19$ & $0.19$ & -- & $0.61$--$0.62$ \\
\bottomrule
\end{tabular}
\caption{Exponent $p$ of the best-measured combination $mL^p$ with the point lens known, for $L=3$ and $m=0.1$: from the delay of the primary image, Eq.~\eqref{eq:pPrimary}, evaluated with the full $\delta\Phi^+$ of Eqs.~\eqref{eq:deltaPhi_halo} and~\eqref{eq:deltaPhi_spike_primary}, not with their limits, and from the Fisher matrix (range over the LISA source of $10^6\,M_\odot$ and the ET source of $50\,M_\odot$). $x_\pm$ are the positions of the two images of the point lens. For the spike at $y\geq3$ the primary path passes outside the spike, $\delta\Phi^+=0$, and Eq.~\eqref{eq:pPrimary} does not apply. The exponents from the Fisher matrix are those of the ellipses of Fig.~\ref{fig:degeneracy}, whose long axes have slope $-1/p$.}
\label{tab:pPrimary}
\end{table}

\subsubsection{Point lens free: what a point lens absorbs}
\label{sec:degeneracyFree}
Freeing the point lens changes the degeneracy: in certain cases the environment can be reproduced by a shift in the parameters of the point lens, which absorb most of its effect.
That a change of the mass of a lens and of the dimensionless position of the source can mimic a different lens is known~\cite{Chen:2024xal,Meena:2024glj,Cremonese:2021puh,Poon:2024zxn}.
In Eq.~\eqref{eq:F0_direct_scattered} the primary image is the direct component, $1-\ii w/(2y^2)$, and the secondary image is $B_w(y)$.
As previously mentioned, the arrival time $\tau$ can absorb the total delay of the primary image, i.e.\ the sum of the delays of the point lens and of the environment on the primary image. Since it delays the whole signal, it delays the secondary image by the same amount. What is left is the change of the secondary image relative to the primary: for the environment it is the bracket of Eq.~\eqref{eq:F1_two_image}, ${\cal R}_w(y)-\ii w\,\delta\Phi^+$, and for the point lens it is the change of $\ln B_w(y)$, minus the change of the delay of the primary image.
The point-lens delay of the primary image, $-w/(2y^2)$ in Eq.~\eqref{eq:F0_direct_scattered}, also changes with $M_{Lz}$ and $y$, but by a fraction of order $1/y^4$ of the change of $\ln B_w(y)$, and we neglect it.
At fixed frequency of the source a change of $M_{Lz}$ is a change of $w$, and from Eq.~\eqref{eq:B}
\begin{align}
	\frac{\partial\ln B_w(y)}{\partial\ln w}&=\ii w\Bigl[\frac{y^2}{2}+\ln \frac{w y^2}{2}+1-{\rm Re}\,\psi\lp1+\frac{\ii w}{2}\rp\Bigr],\nn\\
	\frac{\partial\ln B_w(y)}{\partial\ln y}&=-2+\ii w\,(y^2+2).
\label{eq:dlnB}
\end{align}
The environment is then absorbed if and only if
\begin{align}
{\cal R}_w(y)-\ii w\,\delta\Phi^+={}&\delta\ln M_{Lz}\,\frac{\partial\ln B_w(y)}{\partial\ln w}\nn\\
&+\delta\ln y\,\frac{\partial\ln B_w(y)}{\partial\ln y}
\label{eq:absorption}
\end{align}
for some real $\delta\ln M_{Lz}$ and $\delta\ln y$, at every $w$ in the band. 
In other words, with the point lens free, the environment can be told apart only if it changes the secondary image with a frequency dependence that a point lens cannot reproduce.

\paragraph{Geometric optics is fully degenerate.}
This holds at any $y$, from the stationary-phase result of Sec.~\ref{subsec:born_GO}; here we recover it from Eq.~\eqref{eq:absorption}, for $1\ll w\ll y^2$.
In geometric optics, $w\gg1$, the change of the secondary image is its extra delay, ${\cal R}_w(y)\to\ii w\,\delta\Phi^-$, 
Eq.~\eqref{eq:F1_GO}.
The left-hand side of Eq.~\eqref{eq:absorption} then becomes $\ii w(\delta\Phi^--\delta\Phi^+)$.
On the other hand, since ${\rm Re}\,\psi(1+\ii w/2)\to\ln(w/2)$,
\be
	\frac{\partial\ln B_w(y)}{\partial\ln w}\to\ii w\Bigl(\frac{y^2}{2}+\ln y^2+1\Bigr)\simeq\ii w\,T(y),
\ee
where $T(y)$ is the time delay between the two images of the point lens, Eq.~\eqref{eq:time_delay}, for $y\gg1$: in geometric optics a change of mass changes only the relative delay of the two images.
Equation~\eqref{eq:absorption} then becomes
\begin{align}
	\ii w\,\bigl(\delta\Phi^--\delta\Phi^+\bigr)={}& \ii w\,\bigl[T(y)\,\delta\ln M_{Lz}+(y^2+2)\,\delta\ln y\bigr]  \nn \\
	&-2\,\delta\ln y.
	\label{eq:absorptionGO}
\end{align}
Its imaginary part is the change of the relative delay of the two images, linear in $w$ on both sides; its real part is the change of the amplitude of the secondary image, independent of $w$ on both sides.
At this order the environment does not change the amplitude, so that $\delta\ln y=0$ and $\delta\ln M_{Lz}=(\delta\Phi^--\delta\Phi^+)/T(y)$, the change of mass found in Sec.~\ref{subsec:born_GO}.
At the next order in $1/w$ the environment also changes the magnification of the secondary image by a factor independent of $w$, through the curvature of $\delta\Phi$ at the images (Sec.~\ref{subsec:born_GO}; see Ref.~\cite{Takahashi:2004mc} for the corrections of order $1/w$ to geometric optics).
This adds a real constant to the left-hand side of Eq.~\eqref{eq:absorptionGO}, which is absorbed by $-2\,\delta\ln y$, and the change of delay that comes with it, $(y^2+2)\,\delta\ln y$, is compensated by $\delta\ln M_{Lz}$.
Two numbers are absorbed by two parameters, for any environment: with the point lens free, geometric optics measures nothing.
We have checked this for the ET source of $50\,M_\odot$ with a lens one hundred times heavier than in Table~\ref{tab:sources}, so that the band covers $14\leq w\leq1.4\times10^4$ and the two images are resolved, at $y=1$, $L=3$ and $m=0.01$.
With all parameters free the two images of the full Fermat potential give a singular Fisher matrix, while the full integral gives a finite but large error on the best-measured combination, $2\times10^3$ for the halo and $350$ for the spike, from the small wave-optics corrections that survive at these frequencies.
With the point lens known, instead, the two give the same errors, $1.5\times10^{-4}$ for the halo and $9\times10^{-4}$ for the spike, about a hundred times smaller than for the lenses of Table~\ref{tab:sources}, since the delay of the primary image grows with $w$.
Large $w$ is therefore the best regime with the point lens known and the worst with the point lens free; this is why we choose the sources with $w=1$ in the middle of the band.

\paragraph{Only wave-optics effects at $w\sim1$ are left.}
Outside geometric optics, the environment can be told apart in two ways, both at $w\sim1$.

The first is the amplitude, which a point lens can change only by a constant factor (the only real term of Eq.~\eqref{eq:dlnB} is the $-2$ of $\partial\ln B_w/\partial\ln y$, which does not depend on frequency). The environment, instead, changes it with frequency while the scattered wave resolves it: ${\rm Re}\,{\cal R}_w(y)$ goes from $0$ for $kL_{\rm env}\ll1$, where the secondary image sees the point mass, to $-m$ for $kL_{\rm env}\gg1$, where it sees the black hole alone (Sec.~\ref{sec:environments}).
In between, the amplitude changes with frequency, and the point lens cannot absorb it.
Since $kL_{\rm env}=wyL$, this transition lies in the band at $w\sim1$ when $L\sim1/y$; for the halo this selects $L\simeq0.3$--$1$, the sizes best measured with all parameters free (Fig.~\ref{fig:fisherErrMLp}).

The second is the phase.
Besides a delay, linear in $w$, a change of mass adds to the phase of the secondary image the term $\delta\ln M_{Lz}\,w[\ln(w/2)-{\rm Re}\,\psi(1+\ii w/2)]$, from Eq.~\eqref{eq:dlnB}.
Its coefficient is the same $\delta\ln M_{Lz}$ as that of the change of the delay, so a point lens can change the delay of the secondary image only together with this particular non-linear term, and an environment that changes the phase of the secondary image with a different dependence on $w$ cannot be absorbed. This matters only where the term is not small: $w[\ln(w/2)-{\rm Re}\,\psi(1+\ii w/2)]\simeq-0.4$ for $w\simeq0.3$--$1$, and it vanishes as $-1/(3w)$ in geometric optics.

Both effects act at $w\sim1$, where most of the signal of LISA lies.
The two-image formula requires $y^2\gg w$, and does not describe the higher frequencies, $w\gtrsim y^2$, where the signal of ET is in geometric optics. These frequencies alone cannot distinguish the environment, but they still help together with those at $w\sim1$, since the same point lens must fit both (Fig.~\ref{fig:cumulative}).

\subsection{Environment or point lens of a different mass?}
\label{sec:mismatch}
The Fisher forecast tells how well $m$ and $L$ are measured, even when accounting for the degeneracy among the model parameters.
Here we ask a different question: whether the signal of a black hole with its environment can be told apart from that of the point lens, of any mass and impact parameter, that fits it best.
The signal is Eq.~\eqref{eq:signal}, which we can write with $a=1$ and $\phi=\tau=0$, since the template below has these parameters free,
\be
\tilde h=F_w(y,m,L)\,\tilde h_0, \label{eq:mismatchSignal}
\ee
with $F_w(y,m,L)$ the full diffraction integral, Eq.~\eqref{eq:F}.
The template is a point lens of mass $qM$ at impact parameter $y'$,
\be
\tilde h_{\rm pl}=a\,\eu^{\ii\phi}\,\eu^{\ii w\tau}\,F^{(0)}_{w'}(y')\,\tilde h_0,\qquad w'=qw, \label{eq:pointLensTemplate}
\ee
with free amplitude $a$, phase $\phi$ and time shift $\tau$, as in Eq.~\eqref{eq:signal}.
Following \cite{Cutler:2007mi},
 we quantify the difference between the signal and the template by the mismatch
\be
\mathcal M=1-\max_{\phi,\tau,q,y'}\frac{(\tilde h|\tilde h_{\rm pl})}{\sqrt{(\tilde h|\tilde h)(\tilde h_{\rm pl}|\tilde h_{\rm pl})}}. \label{eq:mismatch}
\ee
The normalized overlap does not depend on the amplitude $a$ of the template, which cancels between the numerator and the denominator, so that the maximum is taken over the other four parameters.
The two lenses are distinguishable if
\be
\mathcal M\,\rho_L^2\geq1,\qquad \rho_L^2=(\tilde h|\tilde h), \label{eq:lindblom}
\ee
i.e.\ if the residual of the best-fitting template, $\tilde h-\tilde h_{\rm pl}$, normalized to the same $\rho_L$, has a squared signal-to-noise ratio $(\tilde h-\tilde h_{\rm pl}|\tilde h-\tilde h_{\rm pl})\simeq2\mathcal M\rho_L^2\geq2$, for small mismatch~\cite{Blinov:2026bxj}.
This threshold is twice that of the criterion of \cite{Lindblom:2008cm}, and corresponds roughly to a $1\sigma$ preference for the environment.
Since $\mathcal M\rho_L^2\propto m^2$ at small $m$, requiring $\mathcal M\rho_L^2\geq X$ raises the thresholds on $m$ quoted below by about $\sqrt X$.
We consider the LISA source of $10^6\,M_\odot$ and the ET source of $50\,M_\odot$, the best cases in Fig.~\ref{fig:fisherErrMLp}, at $y=0.3$ and $y=1$, on a grid of ten sizes and ten mass fractions.

\subsubsection{Results}
\begin{figure*}
\centering
\includegraphics[width=\textwidth]{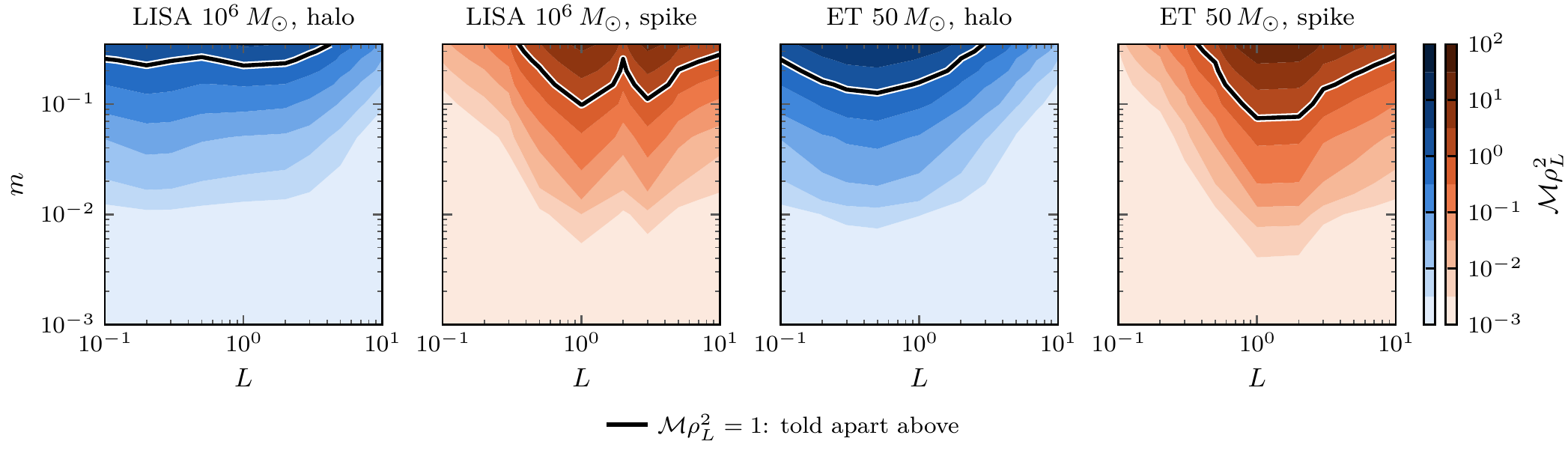}\\[1ex]
\includegraphics[width=\textwidth]{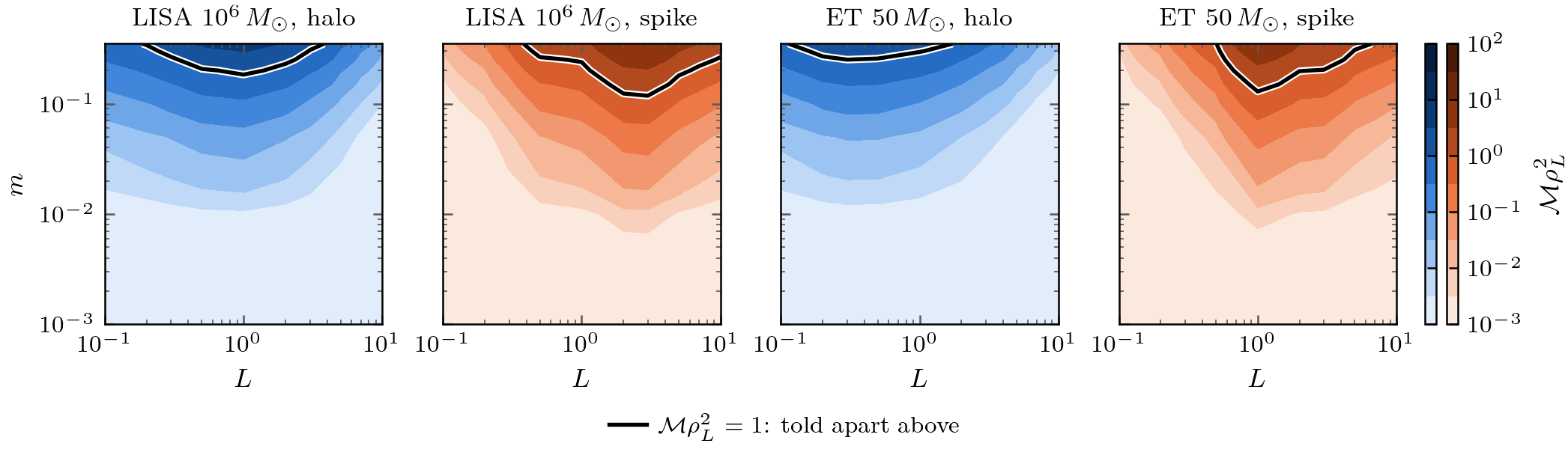}
\caption{$\mathcal M\rho_L^2$, in logarithmic colour scale, between the signal of a black hole with its environment (full diffraction integral) and that of the best point lens, maximized over its mass, impact parameter, amplitude, time and phase, in the plane of size and mass fraction of the environment, at $y=0.3$ (top row) and $y=1$ (bottom row). From left to right: halo and spike for the LISA source of $10^6\,M_\odot$ at $z_s=2$, and for the ET source of $50\,M_\odot$ at $z_s=0.1$. Above the black line, $\mathcal M\rho_L^2=1$, the two lenses can be told apart.}
\label{fig:mismatchMap}
\end{figure*}

Figure~\ref{fig:mismatchMap} shows $\mathcal M\rho_L^2$ of the best point lens in the plane $(L,m)$, at $y=0.3$ (top) and $y=1$ (bottom).
The halo is distinguished, by both sources, for $m\gtrsim0.15$--$0.3$ and $L\lesssim2$--$3$: a larger halo is absorbed by a point lens of smaller mass (Sec.~\ref{sec:degeneracyFree}). Going from $y=0.3$ to $y=1$ mostly narrows the range of sizes: the smallest halos, $L\simeq0.1$, are no longer distinguished. The spike follows the opposite trend: it is never distinguished for $L\lesssim0.3$, where it acts as a point mass, and it is distinguished for $m\gtrsim0.1$--$0.15$ at its best size, $L\simeq1$--$3$, over a range of sizes that depends on $y$.
Although its $\rho_L^2$ is twenty times smaller, ET does better than LISA at $y=0.3$, thanks to its wider band; at $y=1$, LISA does better for the halo.


\subsection{Summary}
\label{sec:fisherSummary}

With the point lens known, the loudest sources of LISA and ET measure a halo of one per cent of the mass of the lens at any size, and a spike as large as the Einstein radius or larger, through a combination $mL^p$ (or $Lm^{1/p}$) of its mass fraction and size; events at different impact parameters break the degeneracy for the spike.
With all parameters free, the environment is almost entirely absorbed by a point lens of different mass and impact parameter, and in geometric optics it is absorbed exactly; what is left is a wave-optics effect, which the Fisher forecast measures mostly for $m\gtrsim0.1$. The two-image limit explains both results: with the point lens known the data measure the delay of the primary image, while with all parameters free only a frequency dependence of the secondary image that a point lens cannot reproduce survives.
The mismatch analysis confirms this: at $y=0.3$ and $1$, a spike of one to a few Einstein radii with $m\gtrsim0.1$--$0.15$, and a halo with $m\gtrsim0.15$--$0.3$, can be told apart from the best point lens.
The forecast is optimistic in keeping the source parameters fixed and in neglecting the spin and the population of lenses, and conservative in its use of a single event.

\section{Conclusions}
\label{sec:conclusions}
We have computed the wave-optics amplification factor of a black hole in a dark-matter environment, keeping exactly the point lens of the total mass and describing the environment through the redistribution of that mass. For a dilute halo and a dark-matter spike, we have given the first Born term in closed form, in terms of generalized hypergeometric functions, Eqs.~\eqref{eq:R_halo} and~\eqref{eq:R_spike}, and a two-image formula, Eq.~\eqref{eq:F1_two_image}, in which the environment shifts the phase of the primary image by the additional delay along its path and changes the secondary image.

We have then asked whether the environment can be detected by LISA and ET, for lenses whose mass places the signal in the wave-optics regime, with a Fisher-matrix forecast in which the signal is computed from the full diffraction integral. If everything but the environment is known, the data do not measure the mass fraction and the size separately, but a combination $mL^p$, or $Lm^{1/p}$ when $|p|>1$. The loudest sources then measure a halo of one per cent of the mass of the lens at every size, and a spike as large as the Einstein radius or larger. Since $p$ depends on the impact parameter, events at different $y$ behind the same environment break the degeneracy between $m$ and $L$, which makes hierarchical triples, where the impact parameter changes along the orbit, an interesting target.

This case is idealized, since in an observation the point lens is not known, nor the arrival time and distance of the GW source. With all parameters free, the errors on the best-measured combination grow by a factor of $40$ to $3\times10^4$ for the halo and up to $1200$ for the spike, and the environment is measured mostly when it is heavy, $m\gtrsim0.1$, and best for a spike of about the Einstein radius. A mismatch analysis, which compares the signal with the best-fitting point lens of any mass and impact parameter, confirms this: at $y=0.3$ and $1$, a spike of one to a few Einstein radii with $m\gtrsim0.1$--$0.15$, and a halo with $m\gtrsim0.15$--$0.3$, can be told apart from the best point lens, an order of magnitude above the mass fractions measured with the point lens known.

The two-image formula explains these results where it holds. With the point lens known, the signal is dominated by the delay of the primary image, which is proportional to $m$ and depends on $L$ through the exponent $p$ of Eq.~\eqref{eq:pPrimary}, a function of the impact parameter. With the point lens free, a point lens of different mass and impact parameter reproduces any change of the arrival times and of the magnifications of the two images, so that in geometric optics the environment cannot be distinguished from a point lens, at any $y$. In wave optics, a halo that encloses both images is still absorbed, by a point lens of the mass of the black hole alone, and what is left is the change with frequency of the secondary image at $w\sim1$, Eq.~\eqref{eq:absorption}, which is where most of the information on the environment comes from.

Our results point to a few directions.
What distinguishes an environment from a point lens is how the signal changes across the wave-optics regime, so detectors that follow a lensed signal over a wide range of frequencies are the most sensitive: this is why ET does nearly as well as LISA, with a signal-to-noise ratio four times smaller, and it makes broadband detectors natural targets.
The degeneracy with a point lens is the main limitation, and any independent information on the lens, such as the mass of a black hole measured in its host galaxy, or several events at different impact parameters, as in hierarchical triples, would reduce it.
Finally, a realistic assessment requires a joint analysis of the source, the lens and the environment beyond the Fisher matrix, and denser or more compact environments, which can add images, would require going beyond the weak-field description used here.


\acknowledgments
GT is partially supported by the STFC grant [UKRI4243], by the Royal Society grant IES R3 43186, and by the Leverhulme Trust grant RF-2026-166 9. Standard AI models  assisted us in brainstorming, improving the presentation,  and developing some of our technical   results, which we then  checked numerically and analytically.

\appendix

\section{From areal to isotropic radius, and the weak-field potential}
\label{app:isotropic}

In this appendix we express the effective potential of Eq.~(4) in terms of the areal radius, in which the metrics of the environments are most simply stated, and show that at first order in $G$ it reduces to the Newtonian potential, Eq.~\eqref{eq:Uweak}.

We write the metric in areal form,
\begin{equation}
ds^2=-f(R)\,dt^2+\frac{dR^2}{g(R)}+R^2d\Omega^2 .
\label{eq:arealmetric}
\end{equation}
Imposing equality of the radial and angular parts with those of Eq.~(1) implies
\begin{equation}
\frac{dr}{r}=\frac{dR}{R\sqrt{g(R)}},\qquad
A(r)=f\big(R(r)\big),\qquad
D(r)=\frac{R(r)^2}{r^2}.
\end{equation}
Choosing the constant of integration so that $r/R\to1$ at infinity gives
\begin{equation}
\ln\frac rR=-\int_R^\infty\frac{dR'}{R'}\left[\frac{1}{\sqrt{g(R')}}-1\right].
\label{eq:rR}
\end{equation}
The non-derivative contribution to the effective potential is then $1-D/A=1-R^2/[f(R)\,r^2]$. To rewrite the derivative contribution, note that $d/dr=(R\sqrt g/r)\,d/dR$ and $\ln(AD)=\ln f+2\ln R-2\ln r$. Defining $H$ through $h(r)=H(R)/r$,
\begin{equation}
H(R)\equiv\frac12\left[\frac{R\sqrt{g(R)}}{f(R)}\frac{df}{dR}+2\big(\sqrt{g(R)}-1\big)\right],
\end{equation}
we can evaluate Eq.~(4) without inverting $r(R)$:
\begin{equation}
4U_{\rm eff}=1-\frac{R^2}{f(R)\,r^2}+\frac{1}{\omega^2r^2}\left[\frac{R\sqrt{g(R)}}{2}\frac{dH}{dR}+\frac H2+\frac{H^2}{4}\right],
\label{eq:UeffR}
\end{equation}
where $R$ and $r=r(R)$ are related by Eq.~\eqref{eq:rR}.

\paragraph{Weak field.} For a non-relativistic environment with negligible pressure we keep only the terms of first order in $G$. The metric then has the form
\begin{equation}
g(R)=1-\frac{2G\,m(R)}{R},\qquad f(R)=1+2U(R),
\end{equation}
with $m(R)$ the enclosed mass, black hole included, and $U$ the Newtonian potential of Eq.~\eqref{eq:Uweak}; for zero radial pressure the exterior boundary condition $f=g=1-2GM/R$ fixes the shell term of $U$. Equation~\eqref{eq:rR} gives $\ln(r/R)=U(R)$ at this order. Since $r=R+O(G)$, the distinction between the two radii is of higher order inside terms already linear in $G$. Moreover, $f=1+2U$ and $R^2/r^2=1-2U$, so that the first term of Eq.~\eqref{eq:UeffR} gives $4U$, while in $H$ the two contributions cancel, $Rf'/f=2Gm/R$ and $2(\sqrt g-1)=-2Gm/R$. The derivative terms, which are the frequency-independent terms discussed in Sec.~II\,B, are therefore of order $G^2$, and $U_{\rm eff}=U+O(G^2)$, Eq.~\eqref{eq:Uweak}. We set aside the post-Minkowskian terms, such as the Schwarzschild corrections of the point lens and mixed effects of order $G^2MM_{\rm env}$; they can be treated separately, as in Ref.~\cite{Garoffolo:2026tqm}.

\section{Fraunhofer transforms of the halo and the spike}
\label{app:fraun}

In this appendix we compute the Fraunhofer transform ${\cal I}^{\delta\Phi}_{w,{\rm Fraun}}(y)$, Eq.~\eqref{eq:I_fraunhofer}, for the halo and the spike, and insert it in Eq.~\eqref{eq:R} to obtain Eqs.~\eqref{eq:R_halo} and~\eqref{eq:R_spike}.

For both environments it is simpler to start from the potential than from the extra phase.
Inserting Eq.~\eqref{eq:deltaPhi} in Eq.~\eqref{eq:I_fraunhofer} gives
\begin{align}
	{\cal I}^{\delta\Phi}_{w,{\rm Fraun}}(y)={}&-\frac{1}{2GM}\int_0^\infty\dd x\int_{-\infty}^{\infty}\dd\ell\,x^{1-\ii w}J_0(wxy)\nn\\
	&\times\delta U\Bigl(\sqrt{\RE^2x^2+\ell^2}\Bigr).
\label{eq:app_I_xl}
\end{align}
The integral runs over the half-plane $x>0$ that contains the line of sight.
We change to polar coordinates in this half-plane, $x=u\sin\theta$ and $\ell=\RE\,u\cos\theta$, with $0<u<\infty$ and $0<\theta<\pi$, so that $u$ is the distance from the lens in units of $\RE$, $\sqrt{\RE^2x^2+\ell^2}=\RE\,u$, and $\dd x\,\dd\ell=\RE\,u\,\dd u\,\dd\theta$.
Since $\delta U$ depends only on the distance from the lens, it comes out of the integral over $\theta$, and
\begin{align}
	{\cal I}^{\delta\Phi}_{w,{\rm Fraun}}(y)={}&-\frac{\RE}{2GM}\int_0^\infty\dd u\,u^{2-\ii w}\,\delta U(\RE u)\nn\\
	&\times\int_0^\pi\dd\theta\,(\sin\theta)^{1-\ii w}J_0(wyu\sin\theta).
\label{eq:app_I_radial}
\end{align}
The environment enters only through $\delta U$, while the angular integral is the same for any spherical environment, and it can be done analytically
\begin{align}
&\int_0^\pi\dd\theta\,(\sin\theta)^{1-\ii w}J_0(wyu\sin\theta) = \nn\\
&=\frac{2^{1-\ii w}\,\Gamma(1-\frac{\ii w}{2})^2}{\Gamma(2-\ii w)} {}_1F_2\Bigl(1-\tfrac{\ii w}{2};1,\tfrac{3-\ii w}{2};-\frac{w^2y^2u^2}{4}\Bigr).
\label{eq:app_K}
\end{align}

\subsubsection{The halo.}
For the halo, Eqs.~\eqref{eq:deltaU_halo} and~\eqref{eq:alpha} give $\RE\,\delta U_{\rm halo}(\RE u)=GM_h\,L/[u(u+L)]$.
Inserting it and Eq.~\eqref{eq:app_K} in Eq.~\eqref{eq:app_I_radial}, we have
\begin{align}
&{\cal I}^{\delta\Phi_{\rm halo}}_{w,{\rm Fraun}}(y)=-\frac{M_h}{M}\,\frac{2^{-\ii w}\,\Gamma(1-\frac{\ii w}{2})^2\,L}{\Gamma(2-\ii w)}\nn\\
&\times\int_0^\infty\dd u\,\frac{u^{1-\ii w}}{u+L}\,{}_1F_2 \lp 1-\frac{\ii w}{2};1,\frac{3-\ii w}{2};-\frac{w^2y^2u^2}{4} \rp .
\label{eq:app_I_halo_r}
\end{align}
The integral over $u$ can be done in closed form, e.g.\ with \textsc{Mathematica}, and gives
\begin{align}
{\cal I}^{\delta\Phi_{\rm halo}}_{w,{\rm Fraun}}(y)={}&-\frac{M_h}{M}\,\frac{2^{-\ii w}\,\Gamma(1-\frac{\ii w}{2})}{\Gamma(1+\frac{\ii w}{2})}\,(wy)^{\ii w-2}\nn\\
&\times\Biggl[\frac{\beta^2}{\ii w}\,{}_2F_3\lp1,1;\tfrac32,1+\tfrac{\ii w}{2},1+\tfrac{\ii w}{2};-\tfrac{\beta^2}{4}\rp\nn\\
&+\frac{\pi w\,\Gamma(\ii w-1)\,\beta^{2-\ii w}}{2\sinh(\pi w/2)}\nn\\
&\times{}_1F_2\lp1-\tfrac{\ii w}{2};1,\tfrac{3-\ii w}{2};-\tfrac{\beta^2}{4}\rp\nn\\
&+\frac{\pi\beta\,\Gamma\lp1+\tfrac{\ii w}{2}\rp\Gamma\lp\tfrac{1-\ii w}{2}\rp}{2\,\Gamma\lp1-\tfrac{\ii w}{2}\rp\Gamma\lp\tfrac{1+\ii w}{2}\rp}\nn\\
&\times{}_1F_2\lp\tfrac12;\tfrac{1+\ii w}{2},\tfrac{1+\ii w}{2};-\tfrac{\beta^2}{4}\rp\Biggr],
\label{eq:app_halo_r_integral}
\end{align}
with $\beta=wyL$, Eq.~\eqref{eq:beta}.
Dividing by $B_w(y)$ of Eq.~\eqref{eq:B}, i.e.\ inserting Eq.~\eqref{eq:app_halo_r_integral} in Eq.~\eqref{eq:R}, the prefactor cancels, and we obtain Eq.~\eqref{eq:R_halo}.

\subsubsection{The spike.}
For the spike, Eq.~\eqref{eq:deltaU_spike_regions} gives $\delta U_{\rm sp}$ in the cavity, $u<r_{\rm in}/\RE$, and in the spike, $r_{\rm in}/\RE<u<r_{\rm sp}/\RE$, while $\delta U_{\rm sp}=0$ for $u>r_{\rm sp}/\RE$.
Inserting it and Eq.~\eqref{eq:app_K} in Eq.~\eqref{eq:app_I_radial}, the integral over $u$ is the sum of the two regions,
\begin{align}
&{\cal I}^{\delta\Phi_{\rm sp}}_{w,{\rm Fraun}}(y)=-\frac{M_{\rm sp}}{M}\,\frac{2^{-\ii w}\,\Gamma(1-\frac{\ii w}{2})^2}{\Gamma(2-\ii w)}\nn\\
&\times\Biggl\{\int_0^{r_{\rm in}/\RE}\dd u\,u^{1-\ii w}\,{}_1F_2\nn\\
&\times\Bigl[1-\frac{3-\gamma}{2-\gamma}\,\frac{1-(r_{\rm in}/r_{\rm sp})^{2-\gamma}}{1-(r_{\rm in}/r_{\rm sp})^{3-\gamma}}\,\frac{\RE u}{r_{\rm sp}}\Bigr]\nn\\
&+\frac{1}{1-(r_{\rm in}/r_{\rm sp})^{3-\gamma}}\int_{r_{\rm in}/\RE}^{r_{\rm sp}/\RE}\dd u\,u^{1-\ii w}\nn\\
&\times\Bigl[1-\frac{3-\gamma}{2-\gamma}\,\frac{\RE u}{r_{\rm sp}}+\frac{1}{2-\gamma}\Bigl(\frac{\RE u}{r_{\rm sp}}\Bigr)^{3-\gamma}\Bigr]\,{}_1F_2\Biggr\},
\label{eq:app_I_spike_u}
\end{align}
where ${}_1F_2$ stands for the function of Eq.~\eqref{eq:app_K}.
In each region the integrand is a sum of three powers, $u^{m+1-\ii w}(\RE/r_{\rm sp})^m$ with $m=0$, $1$ and $3-\gamma$, times the ${}_1F_2$.
Integrating the series of the ${}_1F_2$ term by term,
\begin{align}
&\frac{1}{\Gamma(2-\ii w)}\int_0^{u}\dd u'\,u'^{m+1-\ii w}\nn\\
&\times{}_1F_2\Bigl(1-\frac{\ii w}{2};1,\frac{3-\ii w}{2};-\frac{w^2y^2u'^2}{4}\Bigr)\nn\\
&=(wy)^{\ii w-m-2}\,\mathcal Q_m(wyu),
\label{eq:app_Q_integral}
\end{align}
with $\mathcal Q_m$ of Eq.~\eqref{eq:Q_m}.
At the edges of the regions, $wyu=kr_{\rm in}$ and $kr_{\rm sp}$, and $(\RE/r_{\rm sp})^m(wy)^{\ii w-m-2}=(wy)^{\ii w-2}(kr_{\rm sp})^{-m}$, so that
\begin{align}
&{\cal I}^{\delta\Phi_{\rm sp}}_{w,{\rm Fraun}}(y)=-\frac{M_{\rm sp}}{M}\,2^{-\ii w}\,\Gamma\Bigl(1-\frac{\ii w}{2}\Bigr)^2(wy)^{\ii w-2}\nn\\
&\times\Bigl\{\mathcal Q_0(kr_{\rm in})-\frac{3-\gamma}{2-\gamma}\,\frac{\mathcal Q_1(kr_{\rm in})}{kr_{\rm sp}}\,\frac{1-(r_{\rm in}/r_{\rm sp})^{2-\gamma}}{1-(r_{\rm in}/r_{\rm sp})^{3-\gamma}}\nn \\
&+\frac{1}{1-(r_{\rm in}/r_{\rm sp})^{3-\gamma}}\Bigl[[\mathcal Q_0]-\frac{3-\gamma}{2-\gamma}\,\frac{[\mathcal Q_1]}{kr_{\rm sp}}\nn\\
&+\frac{1}{2-\gamma}\,\frac{[\mathcal Q_{3-\gamma}]}{(kr_{\rm sp})^{3-\gamma}}\Bigr]\Bigr\},
\label{eq:app_I_spike}
\end{align}
with $[\mathcal Q_m]=\mathcal Q_m(kr_{\rm sp})-\mathcal Q_m(kr_{\rm in})$.
Dividing by $B_w(y)$, i.e.\ inserting Eq.~\eqref{eq:app_I_spike} in Eq.~\eqref{eq:R}, gives Eq.~\eqref{eq:R_spike}.

\section{Numerical checks of the Fisher forecast}
\label{app:forecast}

\begin{figure*}
\centering
\includegraphics[width=\textwidth]{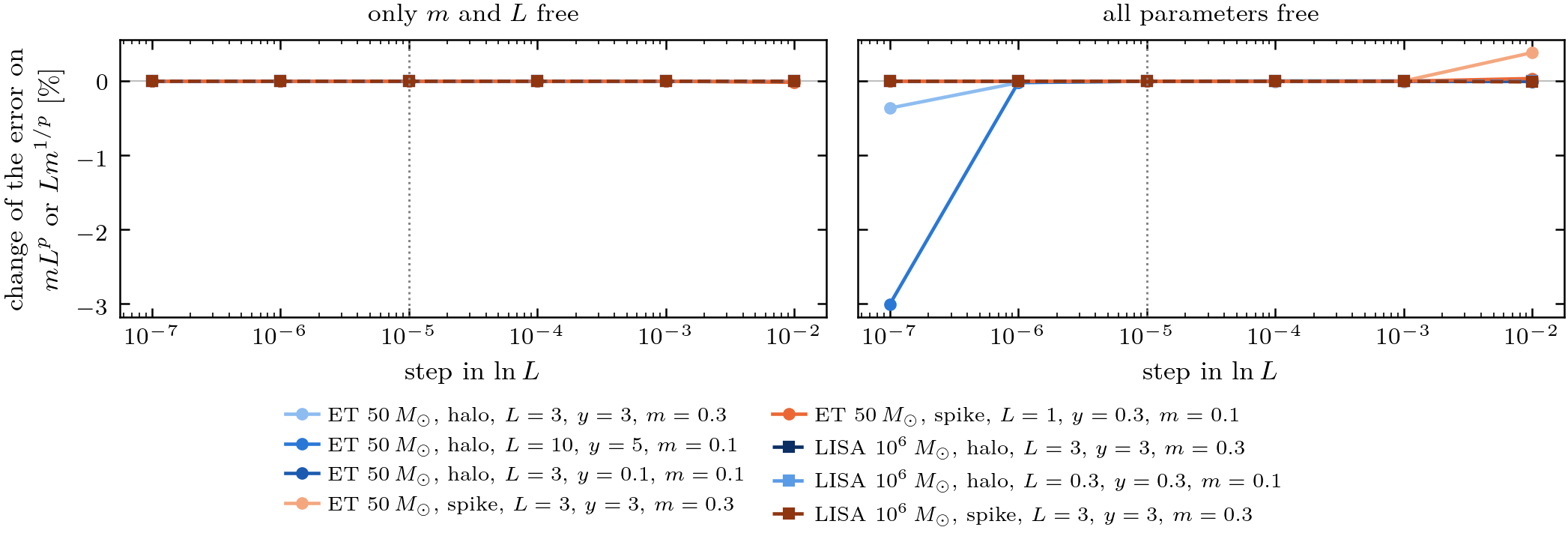}
\caption{Change of the relative error on the best-measured combination, $mL^p$ for $|p|\leq1$ and $Lm^{1/p}$ for $|p|>1$, when the step of the finite difference in $\ln L$ is varied, relative to the step $10^{-5}$ used in the paper (dotted line), with only $m$ and $L$ free (left) and with all parameters free (right), for eight cases: ET source of $50\,M_\odot$ (solid, circles) and LISA source of $10^6\,M_\odot$ (dashed, squares), halo (blue) and spike (orange).}
\label{fig:checkStep}
\end{figure*}

The derivatives of Eq.~\eqref{eq:derivatives} with respect to $\ln w$, $\ln y$ and $\ln m$ are obtained by differentiating the integrand of the diffraction integral, Eq.~\eqref{eq:F}, and integrating with the same quadrature as $F_w$, so that they involve no step.
We have checked them against fourth-order finite differences of $F_w$, which agree to a relative accuracy of $10^{-6}$ or better.
The derivative with respect to $\ln L$ acts only on $\delta\Phi$, which we differentiate by central differences with a step of $10^{-5}$ in $\ln L$.
We test the stability of the forecast in this step and in the sampling of the frequencies on eight cases, listed in Fig.~\ref{fig:checkStep}, which cover the two detectors and the two environments, with $0.1\leq y\leq5$, $0.3\leq L\leq10$ and $0.1\leq m\leq0.3$.

Figure~\ref{fig:checkStep} shows the change of the error on the best-measured combination, $mL^p$ or $Lm^{1/p}$, when the step in $\ln L$ varies from $10^{-2}$ to $10^{-7}$.
For steps between $10^{-6}$ and $10^{-3}$ it is below $0.1\%$ in all cases, both with only $m$ and $L$ free and with all parameters free.
It reaches $0.4\%$ for a step of $10^{-2}$, from the truncation error of the finite difference, and $3\%$ for a step of $10^{-7}$, from round-off, in a case with all parameters free in which the environment is not measured, with a relative error of $96$ on $Lm^{1/p}$.

\begin{figure*}
\centering
\includegraphics[width=\textwidth]{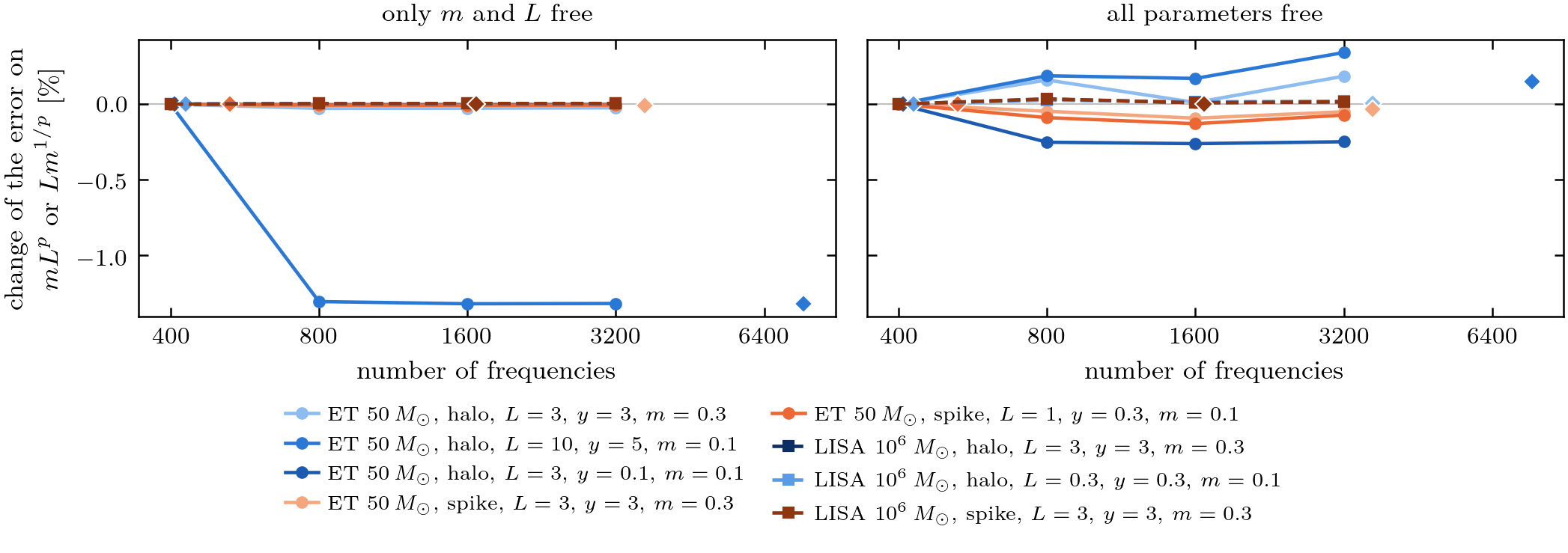}
\caption{Change of the relative error on the best-measured combination with the number of logarithmically spaced frequencies, relative to the $400$ used in the paper (circles), and with a grid of at least twenty points per period $2\pi/T(y)$ (diamonds), for the cases of Fig.~\ref{fig:checkStep}, with only $m$ and $L$ free (left) and with all parameters free (right).}
\label{fig:checkGrid}
\end{figure*}

The Fisher matrix is a sum over $400$ logarithmically spaced frequencies.
For $y\gtrsim3$ and $w\gtrsim10$ this samples the oscillation of period $2\pi/T(y)$ due to the interference of the two images, Eq.~\eqref{eq:time_delay}, with fewer than two points per period.
Figure~\ref{fig:checkGrid} shows the change of the same error with $800$, $1600$ and $3200$ logarithmically spaced frequencies, and with a grid of at least twenty points per period $2\pi/T(y)$ at every $w$.
The change is below $0.4\%$ with all parameters free and below $1.3\%$ with only $m$ and $L$ free.

\bibliographystyle{apsrev4-2}
\bibliography{bibliography}

\end{document}